%% file: manuscript.tex
\documentclass[reprint,amsmath,amssymb,aps,prx,floatfix,superscriptaddress]{revtex4-2}
\usepackage{graphicx,bm,hyperref,booktabs}
\newcommand{\ket}[1]{\lvert #1\rangle}
\newcommand{\bra}[1]{\langle #1\rvert}

\newcommand{\Tr}{\operatorname{Tr}}
\input{numbers}

\begin{document}
\raggedbottom
\title{Parity-protected integer-fluxonium surface code with \texorpdfstring{$Z$}{Z}-biased leakage reduction and parked transmon couplers}
\author{Chih-Hsun Chien}
\email{zx123c123@gapp.nthu.edu.tw}
\author{Chiang-Yuan Hu}
\author{Yu-Chi Chang}
\author{Sheng-Chieh Chiu}
\author{Ting-Ching Huang}
\affiliation{Department of Physics, National Tsing Hua University, Hsinchu 30013, Taiwan}
\author{Yen-Hsiang Lin}
\affiliation{Department of Physics, National Tsing Hua University, Hsinchu 30013, Taiwan}
\affiliation{Center for Quantum Technology, National Tsing Hua University, Hsinchu 30013, Taiwan}
\date{December 29, 2026}

\begin{abstract}
Integer fluxonium at zero external flux encodes a qubit in its even-parity states $\ket{g}$ and $\ket{f}$, forbidding single-photon capacitive relaxation and leaving thermally saturated $f\to e$ decay into the odd-parity leakage state $\ket{e}$ (13~MHz below $\ket{f}$) as the dominant relaxation channel. We use the same parity selection rule to convert this leakage into $Z$-biased phase errors without extra check hardware. Applied during ancilla readout, a 420~ns two-drive, resonator-assisted leakage reduction unit (LRU) leaves $\{\ket{g},\ket{f}\}$ dark and pumps $98.8\%$ of $\ket{e}$ back to $\ket{f}$, turning each restored decay into a pure-$Z$ error of probability $p_Z\approx p/4$ (leakage-channel $Z/X$ bias $\sim 10^3$). We embed this LRU in a rotated surface code of static zero-flux fluxonia and asymmetric-SQUID transmon couplers that park below the plasmon band between gates and pulse to their upper sweet spots for 95~ns FAST DRAG CZ gates, with excited couplers reset parametrically through the existing resonators without coupler readout. Combining published fluxonium coherence and single-qubit errors with assumed coupler and readout parameters, coupler-trajectory simulations with correlated MWPM give an XZZX logical error of $\epsilon_7=\epsResetXZZXCorr$ per 1796~ns cycle ($\Lambda_{5/7}=\LamResetXZZXCorrFiveSeven$, $\ResetXZZXCorrVsTransmon\times$ below a matched transmon simulation) and $\Lambda_{7/9}=5.8$ at $d=9$ ($\epsilon_9=\epsResetNineXZZXCorr$, or $\epsNineXZZXCorr$ with ideal coupler reset). Without the LRU, leakage accumulates across rounds, whereas replacing $\ket{e}\to\ket{f}$ pumping with an equally efficient depolarizing unit raises XZZX $\epsilon_7$ by $\LRUDepolXZZXCorrFold\times$, isolating the logical gain from preserving $Z$ bias.
\end{abstract}
\maketitle

\section{Introduction}\label{sec:intro}

Building on foundational surface-code theory~\cite{kitaev2003,fowler2012} and repeated-syndrome milestones~\cite{krinner2022,zhao2022,google2023}, superconducting quantum error correction (QEC) has crossed below threshold on transmon processors, reaching an error-suppression factor $\Lambda=2.14$ per distance step and $\epsilon_7=1.43\times 10^{-3}$ per $1.1\,\mu\mathrm{s}$ cycle~\cite{google2025}. Lowering the physical qubit overhead now depends on qubits with longer relaxation times and biased error channels. The fluxonium qubit~\cite{manucharyan2009} offers strong anharmonicity and noise protection~\cite{pop2014,lin2018,earnest2018,nguyen2019,gyenis2021}; integer fluxonium biased at zero external flux ($\Phi_{\mathrm{ext}}=0$) is one such single-mode qubit: its symmetric potential forbids single-photon capacitive relaxation between the even-parity levels $\{\ket{g},\ket{f}\}$ ($\bra{g}\hat{n}\ket{f}=0$)~\cite{mencia2024,wang2026}. Experiments report direct $f\to g$ lifetimes of $4\text{--}6$~ms, $f\to e$ lifetimes of $400\text{--}600\,\mu\mathrm{s}$ ($132\,\mu\mathrm{s}$ on a second device~\cite{liu2026}), and a Hahn-echo time of $450\pm 10\,\mu\mathrm{s}$ ($620\,\mu\mathrm{s}$ when $\ket{e}$ events are post-selected out~\cite{an2026}). Because the $\ket{f}\leftrightarrow\ket{e}$ doublet splitting is only $13\text{--}15$~MHz, $f\to e$ decay is thermally saturated at dilution-refrigerator temperatures and cannot be designed away (Sec.~\ref{sec:fluxonium}). A two-dimensional (2D) fluxonium surface code must therefore handle this leakage without adding extra check hardware, readout ports, or longer cycles.

The same parity rule that forbids single-photon $f\to g$ decay also lets us recover $\ket{e}$ as a pure phase error. Earlier work treats $f\to e$ events through erasure flagging~\cite{wang2026,an2026,liu2026,chang2024}, extending erasure-conversion concepts developed for neutral atoms~\cite{wu2022,sahay2023} and dual-rail superconducting qubits~\cite{kubica2023,levine2024,teoh2023,chou2024}; we instead use passive recovery with no extra check elements. Following fault-tolerant leakage-reduction protocols~\cite{aliferis2007}, transmon leakage reduction units (LRUs) already return $\ket{2}$ to $\ket{1}$~\cite{battistel2021,marques2023,lacroix2025lru}. In the $g$--$f$ encoding, pumping $\ket{e}$ back to $\ket{f}$ rather than resetting it to $\ket{g}$ works well because $\{\ket{g},\ket{f}\}$ stay dark and each restored $f\to e$ decay becomes a pure $Z$ error with probability $p/4$ ($2\times$ less Pauli weight than resetting to $\ket{g}$ and $4\times$ less than depolarizing noise; leakage-channel $Z/X$ bias $\sim 1100$).

\begin{figure*}[t]
\includegraphics[width=\textwidth]{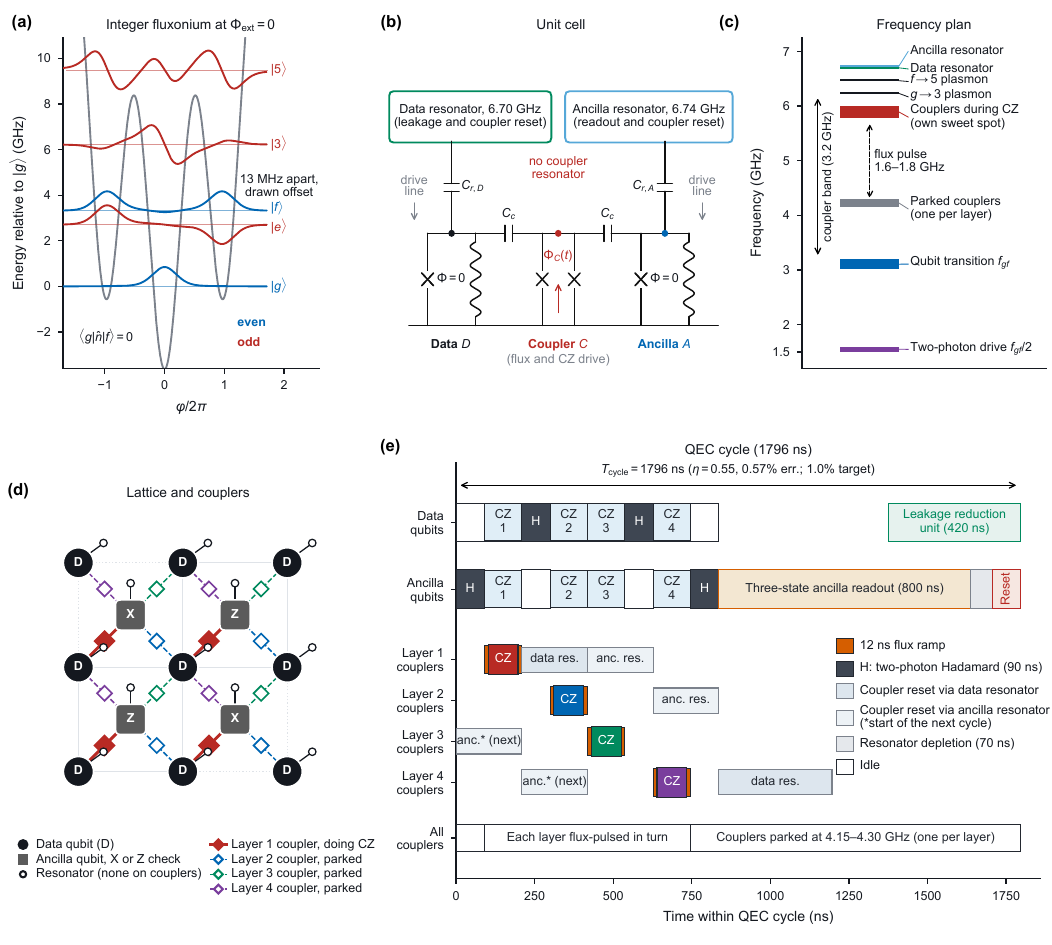}
\caption{Architecture overview. (a) Integer fluxonium at $\Phi_{\mathrm{ext}}=0$ ($E_J,E_C,E_L=5.60,1.40,0.160$~GHz): potential, levels, and wavefunctions plotted relative to the ground-state energy $E_g=0$. Even states ($\ket{g}$, $\ket{f}$; blue) and odd states ($\ket{e}$, $\ket{3}$, $\ket{5}$; red) are decoupled under $\hat{n}$ within a parity class, so $\bra{g}\hat{n}\ket{f}=0$; $\ket{e}$ and $\ket{f}$, 13~MHz apart, are drawn with an exaggerated offset. (b) Unit cell: data and ancilla fluxonia, an asymmetric-SQUID transmon coupler with flux bias $\Phi_C(t)$, coupling capacitors $C_c=1.50$~fF, readout resonators ($C_{r,D}=0.60$~fF, $C_{r,A}=0.90$~fF; shared 100~MHz bandpass Purcell filter centered at 6.720~GHz omitted for clarity, see Sec.~\ref{sec:readout}), and microwave drive lines. Couplers have no resonator of their own and no direct capacitance to the resonators, and are reset through the ancilla and data resonators via the fluxonia. (c) Frequency plan (data/ancilla values where they differ): two-photon single-qubit drive at $f_{gf}/2$, qubit transition $f_{gf}$, parked (4.15--4.30~GHz, one frequency per layer) and active ($5.78\text{--}6.00$~GHz) couplers inside the 3.2~GHz band below the $g\to 3$ plasmon, the $g\to 3$ and $f\to 5$ plasmons, and the data ($6.700$~GHz) and ancilla ($6.739$~GHz) resonators. (d) Rotated surface code of data ($D$) and ancilla ($A_X,A_Z$) fluxonia. Edge colors mark the four CZ layers L1--L4; in the layer shown, one coupler per fluxonium is active at its upper flux sweet spot (filled) and the other three are parked (open). (e) Schedule of the $1796$~ns cycle at readout quantum efficiency $\eta=0.55$ ($1996$~ns at $\eta=0.35$): four 90~ns two-photon Hadamard slots (charcoal), four 119~ns CZ layers (12~ns ramp, 95~ns plateau with microwave CZ drive, 12~ns ramp), 800~ns three-state ancilla readout, 70~ns active resonator depletion, and 90~ns conditional reset. Dedicated tracks show each coupler layer's reset via the data resonator (dark blue) and ancilla resonator (light blue; asterisk indicates L3 and L4 slots executing at the start of the next cycle). The 420~ns two-drive data LRU executes at the end of the readout window (1376--1796~ns) while all couplers are parked more than 2.4~GHz below the resonators; the compiled gate circuit is shown in Fig.~\ref{fig:qeccirc}.}\label{fig:arch}
\end{figure*}

We embed this two-drive LRU in a rotated~\cite{horsman2012,tomita2014} fluxonium--transmon--fluxonium (F--T--F) lattice~\cite{ding2023,singh2025,wangduan2025,zwanenburg2026} (Fig.~\ref{fig:arch}) with static zero-flux qubits, dynamically parked sweet-spot couplers, and unconditional parametric coupler reset. Under standard MWPM and the hardware assumptions detailed in Sec.~\ref{sec:disc_resources}, the extrapolated patch size for $\epsilon_L\le 10^{-6}$ per cycle drops from $d=\ResDTransmon$ ($\ResElTransmon$ elements, matched transmon) to $d=\ResDResetB$ ($\ResElResetB$ elements, anchored at $d=9$) for CSS with simulated coupler reset, and to $d=\ResDBase$ ($\ResElBase$ elements) with ideal reset. Under matched correlated MWPM, the same threshold falls from $d=\ResDTransmonCorr$ ($\ResElTransmonCorr$ elements, transmon) to $d=\ResDSimXZZXCorr$ ($\ResElSimXZZXCorr$ elements) for XZZX~\cite{bonilla2021,darmawan2021} with simulated reset, and is reached directly at $d=\ResDIdealXZZXCorr$ ($\ResElIdealXZZXCorr$ elements) with ideal reset.

Previous fluxonium surface-code studies have considered multipath couplers with half-flux qubits~\cite{nguyen2022}, transmon ancillas paired with fluxonium data qubits~\cite{heunisch2026}, transmon-coupler gates in the $\ket{0}$--$\ket{1}$ encoding~\cite{wangduan2025}, and direct capacitive $g$--$f$ CZ gates~\cite{wang2026}. Beyond surface-code proposals, two-qubit fluxonium gates have progressed rapidly via direct capacitive, inductive, and tunable-coupler schemes~\cite{nesterov2018,ficheux2021,bao2022,moskalenko2022,dogan2023,zhang2024coupler}. To our knowledge, a coupler-mediated CZ gate in the $g$--$f$ encoding---where $\ket{e}$ sits just $13\text{--}15$~MHz below $\ket{f}$ and must remain a spectator---has not previously been analyzed. Our main contributions are:
\begin{enumerate}
\item \emph{Plasmon-splitting design rule} (Sec.~\ref{sec:fluxonium}): enforcing $\Delta_{\mathrm{plasmon}}=f_{f\to 5}-f_{g\to 3}>200$~MHz widens the coupler band by $840$~MHz and shifts readout ionization onset to $n_{\mathrm{hyb}}\ge 11$ photons.
\item \emph{Dynamically parked sweet-spot CZ gate} (Sec.~\ref{sec:cz}): parking couplers at layer-specific frequencies ($4.15\text{--}4.30$~GHz) and pulsing to $\Phi_C=0$ for a $95$~ns microwave-activated CZ achieves $\pCZ$ simulated infidelity at $20$~mK, cuts next-nearest-neighbor spectator shifts $69\text{--}76\times$, and reaches $100\%$ $d=7$ yield at $0.5\%$ annealing.
\item \emph{Zero-extra-hardware recovery} (Sec.~\ref{sec:lru}): a $420$~ns two-drive LRU executed concurrently with ancilla readout restores $98.8\%$ of $\ket{e}$ to $\ket{f}$ without lengthening the $1796$~ns cycle, while five-mode time-domain parametric reset clears couplers through all four layers to $p_c=\pcReset$ with no coupler readout or added capacitor.
\item \emph{Circuit-level audit and zero-hardware decoders} (Sec.~\ref{sec:qec}): CSS and XZZX simulations across $d=3,5,7$ (with $d=9$ checks) map explicit coupler trajectories, thermal limits ($\sim 40$~mK), and readout sensitivity; correlated MWPM reduces $\epsilon_7$ by $26$--$33\%$ on identical shots, whereas local data-leakage reweighting degrades performance.
\end{enumerate}
Section~\ref{sec:overview} sets out the architecture and frequency plan; Secs.~\ref{sec:fluxonium}--\ref{sec:qec} develop each building block and its circuit-level performance; Sec.~\ref{sec:discussion} covers device variation, benchmarks, resource estimates, and experimental priorities; and Sec.~\ref{sec:conclusion} concludes.

\section{Architecture overview}\label{sec:overview}

Figure~\ref{fig:arch} summarizes the architecture. Every data ($D$) and ancilla ($A_X$, $A_Z$) qubit of a rotated surface code is an integer fluxonium held statically at $\Phi_{\mathrm{ext}}=0$ and encoded in $\{\ket{g},\ket{f}\}$ (Fig.~\ref{fig:arch}d). Neighboring data--ancilla pairs are joined by flux-tunable transmon couplers~\cite{koch2007,yan2018,sung2021}, giving each fluxonium four coupler connections organized into four edge layers L1--L4. Within each layer, every fluxonium participates in at most one CZ gate, so the four layers together realize a complete round of stabilizer checks. Each fluxonium carries its own resonator, whereas the couplers have none.

\begin{table*}[t]
\caption{Design parameters and key assumptions of the F--T--F architecture. The fluxonium lifetime $T_1$ is $T_{1,f\to e}$ (chosen within the 400--$600\,\mu\mathrm{s}$ range measured in Ref.~\cite{an2026} on a device with different circuit parameters; CZ master-equation simulations use $450\,\mu\mathrm{s}$ and QEC uses $456\,\mu\mathrm{s}$ for both fluxonia); $T_\phi$ lists the gate-simulation value with the conservative circuit-level value ($470\,\mu\mathrm{s}$) in parentheses. The coupler lifetime spans the hybridized to single-mode dielectric-loss models (Sec.~\ref{sec:czpulse}). $\chi_{gf}$ is the low-photon dispersive shift; at $\bar{n}=5.0$ self-Kerr compression lowers the ancilla shift to $1.27$~MHz. $J_{ij}$ are the $\hat{n}_i\hat{n}_j$ prefactors in Eq.~\eqref{eq:Jij}, $J_{\mathrm{PF}}$ is the resonator--Purcell-filter coupling (for a shared 100~MHz bandpass filter centered at 6.720~GHz per data--ancilla pair, maintaining $\kappa_A/2\pi=3.5$ and $\kappa_D/2\pi=5.5$~MHz; for an individual ancilla-centered filter $J_{\mathrm{PF},A}/2\pi=9.35$~MHz), and $\eta$ is the measurement-chain quantum efficiency. Superscripts mark values chosen within a published measured range (r) and assumed values (a); unmarked values are design parameters. Pairs separated by a slash refer to the ancilla and data elements in the order given in the header.}\label{tab:devparams}
\begin{ruledtabular}
\footnotesize
\setlength{\tabcolsep}{1.7pt}
\begin{tabular}{@{}lcccccccccc@{}}
Element & $E_C$ & $E_L$ & $E_J$ & $f_{gf}/f_{01}$ & $f_{g\to 3}/f_{f\to 5}$ & $f_r$ & $\kappa/2\pi$ & $\chi_{gf}/2\pi$ & $T_1$ & $T_\phi$ \\
 & (GHz) & (GHz) & (GHz) & (GHz) & (GHz) & (GHz) & (MHz) & (MHz) & ($\mu$s) & ($\mu$s) \\
\hline
Data fluxonium ($D$) & 1.40 & 0.160 & 5.60 & 3.019 & 6.220 / 6.470 & 6.700 & 5.5 & +1.10 & 456$^{\mathrm{r}}$ & 700 (470$^{\mathrm{r}}$) \\
Ancilla fluxonium ($A$) & 1.40 & 0.170 & 5.60 & 3.198 & 6.243 / 6.460 & 6.739 & 3.5 & +1.58 & 456$^{\mathrm{r}}$ & 700 (470$^{\mathrm{r}}$) \\
Transmon coupler ($C$) & 0.245 & -- & 19.46 & 4.15--5.92 & -- & -- & -- & -- & 37--54$^{\mathrm{a}}$ & 100$^{\mathrm{a}}$ \\
\hline\hline
 & \multicolumn{2}{c}{$C_c$ (fF)} & \multicolumn{2}{c}{$C_{r,A/D}$ (fF)} & \multicolumn{2}{c}{$C_{\mathrm{self},A/D}$ (fF)} & \multicolumn{2}{c}{$J_{Dc,Ac}/2\pi$ (MHz)} & \multicolumn{2}{c}{$J_{DA}/2\pi$ (MHz)} \\
\hline
Coupling & \multicolumn{2}{c}{1.50} & \multicolumn{2}{c}{0.90 / 0.60} & \multicolumn{2}{c}{6.84 / 7.14} & \multicolumn{2}{c}{212.5, 212.5} & \multicolumn{2}{c}{47.2} \\
\hline
 & \multicolumn{2}{c}{$f_{ef}$, data / ancilla (MHz)} & \multicolumn{2}{c}{$g_{r,A}/2\pi$ (MHz)} & \multicolumn{2}{c}{$J_{\mathrm{PF},A/D}/2\pi$ (MHz)} & \multicolumn{2}{c}{$\bar{n}$ (photons)} & \multicolumn{2}{c}{$\eta$ (high / low)} \\
\hline
Splitting and readout & \multicolumn{2}{c}{13.1 / 14.5} & \multicolumn{2}{c}{74.2} & \multicolumn{2}{c}{10.0 / 12.6} & \multicolumn{2}{c}{5.0} & \multicolumn{2}{c}{0.55 / 0.35} \\
\hline
 & \multicolumn{2}{c}{SQUID asymmetry / $C_{\mathrm{FF}}$ (fF)} & \multicolumn{2}{c}{$Q_C$ / $Q_F$} & \multicolumn{2}{c}{$A_\Phi$ ($\mu\Phi_0/\sqrt{\mathrm{Hz}}$)} & \multicolumn{2}{c}{$f_{C,\mathrm{park}}$ (GHz)} & \multicolumn{2}{c}{$T_{\mathrm{cycle}}$ (ns)} \\
\hline
Assumptions$^{\mathrm{a}}$ and timing & \multicolumn{2}{c}{0.30 / $\le 0.03$} & \multicolumn{2}{c}{$3.1\times 10^6$ / $5\times 10^5$} & \multicolumn{2}{c}{2.0} & \multicolumn{2}{c}{4.15--4.30} & \multicolumn{2}{c}{1796 / 1996} \\
\end{tabular}
\end{ruledtabular}
\end{table*}

The frequency plan (Fig.~\ref{fig:arch}c) follows directly from the fluxonium level structure (Sec.~\ref{sec:fluxonium}). Because single-photon transitions across $f_{gf}\approx 3.0\text{--}3.2$~GHz are parity-forbidden, single-qubit rotations rely on two-photon drives at $f_{gf}/2$. Above the qubit line, every capacitive interaction is governed by the plasmon transitions $g\to 3$ and $f\to 5$ near 6.2--6.5~GHz. The couplers sit in the window between $f_{gf}$ and $g\to 3$: idle couplers park at layer-specific frequencies between 4.15 and 4.30~GHz, and each coupler is flux-pulsed to its upper sweet spot near 5.9~GHz only during its active CZ layer (Sec.~\ref{sec:cz}). Above $f\to 5$ lie the data ($6.70$~GHz) and ancilla ($6.74$~GHz) resonators (Sec.~\ref{sec:readout}). The data resonator is never read out during QEC; coupled weakly to suppress thermal-photon dephasing, it acts simply as the dissipative sink that returns leaked population to the code space (Sec.~\ref{sec:lru}).

Each QEC cycle (Fig.~\ref{fig:arch}e; Sec.~\ref{sec:qec}) comprises two-photon Hadamard gates, the four CZ layers, a three-state ($g$, $e$, $f$) ancilla readout, active depletion of the ancilla resonator, and a conditional ancilla reset. Because the data LRU overlaps the ancilla readout window and parked couplers are parametrically reset into the idle resonators (interleaved through the data and ancilla resonators across all four layers), neither step lengthens the 1796~ns cycle. Table~\ref{tab:devparams} collects the device parameters used throughout.

Fluxonium coherence follows Ref.~\cite{an2026}: $T_{1,f\to e}\approx 450\,\mu\mathrm{s}$ (within the measured 400--$600\,\mu\mathrm{s}$), $T_{1,e\to g}=250\,\mu\mathrm{s}$, $T_{1,f\to g}=5$~ms, and pure dephasing $T_\phi=700\,\mu\mathrm{s}$ in gate simulations ($470\,\mu\mathrm{s}$ in circuit-level QEC simulations). All other hardware parameters are explicit modeling assumptions. For dielectric loss, we assume $Q_F=5\times 10^5$ on the fluxonium plasmons (consistent with high-coherence fluxonia~\cite{somoroff2021}, though not directly measured on plasmon transitions there) and $Q_C=3.1\times 10^6$ on the couplers (bare $T_1\approx 83\,\mu\mathrm{s}$ at 5.9~GHz, comparable to leading transmons~\cite{place2021,google2025} but above current F--T--F coupler devices~\cite{singh2025}). The asymmetric coupler SQUIDs ($d=0.30$) take a sweet-spot $T_{\phi,C}=100\,\mu\mathrm{s}$, $1/f$ flux noise of $2\,\mu\Phi_0/\sqrt{\mathrm{Hz}}$~\cite{yoshihara2006,braumuller2020}, and a flux-line mutual inductance of 1.0~pH. We also assume next-nearest-neighbor capacitance $C_{\mathrm{FF}}\le 0.03$~fF, a shared 100~MHz bandpass Purcell filter~\cite{jeffrey2014,sete2015} per data--ancilla resonator pair (centered at 6.720~GHz, with 70~ns active depletion~\cite{mcclure2016,bultink2016,walter2017} on ancillas), and post-fabrication laser annealing to $0.5\%$ junction spread~\cite{kreikebaum2020,hertzberg2021}.

Four design rules guide the layout: (i) every fluxonium stays statically biased at $\Phi_{\mathrm{ext}}=0$ with no fast qubit flux lines; (ii) couplers have no readout resonators and no direct capacitance to the fluxonium resonators; (iii) all hardware stays within standard microwave drives, static integer fluxonia ($E_{C,F}/h<1.6$~GHz), tunable transmon couplers ($f_{01}<8$~GHz), and 4--8~GHz resonators; and (iv) measured inputs are kept distinct from assumptions and design targets, with every unmeasured quantity swept explicitly. Appendix~\ref{sec:audit} diagnoses why static frequency-multiplexed couplers fail, and Appendices~\ref{app:resonators}--\ref{app:readout} detail resonator placement and measurement-induced state-transition (MIST) branch analysis. Circuit spectra are computed with \texttt{scqubits}~\cite{scqubits}, open-system dynamics with \texttt{QuTiP}~\cite{qutip}, and memory experiments with \texttt{Stim}~\cite{gidney2021} and \texttt{PyMatching}~\cite{higgott2022,higgott2025}.

\section{Integer fluxonium as a parity-protected $g$--$f$ qubit}\label{sec:fluxonium}

\subsection{Levels and selection rules}
At $\Phi_{\mathrm{ext}}=0$ the fluxonium potential is symmetric under $\varphi\to-\varphi$, so every eigenstate has definite parity. The ground state $\ket{g}$ and the second excited state $\ket{f}$ are even; the first excited state $\ket{e}$ and the plasmon states $\ket{3}$ and $\ket{5}$ are odd. Because the charge operator $\hat{n}$ is odd, $\bra{g}\hat{n}\ket{f}=0$: a $g$--$f$ qubit cannot relax by emitting a single photon through any capacitive channel, and single-qubit gates within $\{\ket{g},\ket{f}\}$ need two-photon drives (Sec.~\ref{sec:onequbit}). Apart from weak, low-frequency transitions to $\ket{e}$, $\hat{n}$ connects $\ket{g}$ mainly to $\ket{3}$ and $\ket{f}$ mainly to $\ket{5}$. Every element that couples capacitively to the fluxonium, whether a coupler or a resonator, therefore sees the qubit state through the two plasmon transitions $g\to 3$ and $f\to 5$.

The main limitation is $\ket{e}$, which forms a tunnel-split doublet with $\ket{f}$ separated by only $f_{ef}\approx 13\text{--}15$~MHz. Because $hf_{ef}/k_{\mathrm{B}}\approx 0.6\text{--}0.7$~mK, the $f\leftrightarrow e$ transition is thermally saturated even at 20~mK ($\bar{n}_{\mathrm{th}}\approx 30$). Bringing $\bar{n}_{\mathrm{th}}$ below unity at the effective temperatures of 50--130~mK typically reported in superconducting circuits~\cite{jin2015thermal,serniak2018} would require $f_{ef}\gtrsim 0.7\text{--}1.9$~GHz, leaving the weak-coupling regime altogether. Nor would a larger $f_{ef}$ slow the decay: in the saturated regime $\Gamma_{f\to e}\approx\Gamma_0\,k_{\mathrm{B}}T/hf_{ef}$, and for dielectric loss $\Gamma_0\propto|\bra{e}\hat{\varphi}\ket{f}|^2\omega_{ef}^2$, so $\Gamma_{f\to e}\propto f_{ef}T$. Increasing $f_{ef}$ therefore shortens rather than lengthens $T_{1,f\to e}$ (Fig.~\ref{fig:opt1}). We therefore take $T_{1,f\to e}$ from experiment and treat population in $\ket{e}$ as leakage outside the code space.

\subsection{Circuit model}
A unit F--T--F cell consists of two integer fluxonia (data $D$ and ancilla $A$, both at $\Phi_{\mathrm{ext}}=0$) capacitively coupled through $C_c$ to a central flux-tunable transmon coupler ($C$). The subsystem Hamiltonians~\cite{manucharyan2009,koch2007,blais2021} are
\begin{align}
\hat{H}_{F,i} &= 4E_{C,i}\hat{n}_i^2 - E_{J,i}\cos\hat{\varphi}_i + \tfrac{1}{2}E_{L,i}\hat{\varphi}_i^2, \\
\hat{H}_C(\Phi_C) &= 4E_{C,C}\hat{n}_C^2 - E_{J,\mathrm{eff}}(\Phi_C)\cos\hat{\varphi}_C,
\end{align}
where
\begin{equation}
E_{J,\mathrm{eff}}(\Phi_C) = E_{J,\Sigma}\sqrt{\cos^2(\pi\Phi_C/\Phi_0)+d^2\sin^2(\pi\Phi_C/\Phi_0)},
\end{equation}
and $d=(E_{J1}-E_{J2})/(E_{J1}+E_{J2})$ is the junction asymmetry. Inverting the node capacitance matrix $\mathbf{C}$ gives the loaded charging energies $E_{C,i}=K_C(\mathbf{C}^{-1})_{ii}$ and the charge--charge couplings
\begin{equation}\label{eq:Jij}
\hat{H}_{\mathrm{int}} = \sum_{i<j} J_{ij}\,\hat{n}_i\hat{n}_j, \qquad J_{ij} = 8 K_C (\mathbf{C}^{-1})_{ij},
\end{equation}
with $K_C = e^2/(2h)\approx 19.3702\;\text{GHz}\cdot\text{fF}$.

Embedding this three-node cell into a periodic 2D lattice of degree 4 (four couplers and one resonator per fluxonium) tightens the capacitance budget: maintaining a target loaded charging energy $E_{C,F}=K_C(\mathbf{C}^{-1})_{FF}=1.40$~GHz (effective capacitance $K_C/E_{C,F}=13.84$~fF after matrix inversion; App.~\ref{app:cap}) lowers the available fluxonium self-capacitance from $4.988$~fF in the isolated cell to $4.845$~fF, while introducing a parasitic coupler--coupler coupling $J_{C1,C2}\approx 7.1$~MHz mediated by every shared fluxonium node.

\subsection{Design rule: the plasmon splitting $\Delta_{\mathrm{plasmon}}$}
A mode coupled to the fluxonium through $\hat{n}$ acquires a dispersive shift that depends on the qubit state: virtual transitions through $g\to 3$ dominate when the qubit is in $\ket{g}$, and through $f\to 5$ when it is in $\ket{f}$. The difference between the two shifts is what lets a coupler perform a conditional gate and a resonator read out the qubit, and it vanishes when the two plasmon lines coincide. We therefore use their splitting as the central design parameter,
\begin{equation}\label{eq:dplasmon}
\Delta_{\mathrm{plasmon}} \equiv f_{f\to 5} - f_{g\to 3}.
\end{equation}
It controls three quantities: the CZ selectivity $S$, which scales with the difference $\chi_{ff}-\chi_{gg}$ between the coupler dispersive shifts for $\ket{ff}$ and $\ket{gg}$ (Sec.~\ref{sec:cz}); the readout contrast $\chi_{gf}=\chi_f-\chi_g$ (Sec.~\ref{sec:readout}); and, through $f_{g\to 3}$, the upper edge of the coupler band $f_{gf}<f_C<f_{g\to 3}$.

As a reference we adopt a fluxonium close to the device of Ref.~\cite{an2026} ($E_J=5.00$, $E_C=1.40$, $E_{L,D}/E_{L,A}=0.190/0.200$~GHz), termed the static four-class reference and analyzed in App.~\ref{sec:audit}. Its plasmon lines lie at $f_{g\to 3}=5.882/5.910$~GHz and $f_{f\to 5}=6.100/6.085$~GHz, yielding $\Delta_{\mathrm{plasmon}}=+218/+175$~MHz and a 2.36~GHz coupler band ($f_{g\to 3}-f_{gf}$). A natural strategy for lengthening $T_{1,f\to e}$---raising $E_J$ to 5.6~GHz while lowering $E_C$ to 1.30~GHz---compresses $\Delta_{\mathrm{plasmon}}$ to $+44$~MHz (the vanishing-splitting regime near $\Delta_{\mathrm{plasmon}}=0$ at $E_C\approx 1.24$~GHz; Fig.~\ref{fig:opt1}b) and degrades both CZ selectivity and readout contrast. Raising $E_J$ and lowering $E_L$ at fixed $E_C=1.40$~GHz while enforcing $\Delta_{\mathrm{plasmon}}>+200$~MHz avoids this crossing: both plasmon lines shift upward, the coupler band widens by 840~MHz, resonators placed above $f\to 5$ retain a large $\chi_{gf}$, and the tunnel splitting $f_{ef}$ decreases.

\subsection{Fluxonium parameters}
Two two-dimensional sweeps locate a good compromise between a long $T_{1,f\to e}$ and a large $\Delta_{\mathrm{plasmon}}$ at $(E_J,E_C,E_{L,D}/E_{L,A})=(5.60,1.40,0.160/0.170)$~GHz (Fig.~\ref{fig:opt1}, App.~\ref{app:optmaps}). We scanned $(E_J,E_C)\in[4.0,6.8]\times[0.95,1.55]$~GHz at $E_L=0.19$~GHz and $(E_L,E_C)\in[0.14,0.28]\times[0.95,1.55]$~GHz at $E_J=5.60$~GHz. Because it is not known whether dielectric loss ($1/T_1\propto |\bra{e}\hat{\varphi}\ket{f}|^2 \omega_{fe}^2$) or $1/f$ flux noise dominates the $10\text{--}40$~MHz $f\to e$ transition~\cite{pop2014,nguyen2019,yoshihara2006,wang2026}, we evaluated both a pure dielectric scaling anchored to Ref.~\cite{an2026} ($T_{1,f\to e}^{20\,\mathrm{mK}}=500\,\mu\mathrm{s}$ at the baseline) and a conservative 50/50 mixed scaling.

We bound the search by $f_{ef}\ge 10$~MHz, to limit thermal hybridization and slow sidebands, and by $f_{f\to 5}<6.8$~GHz, so that resonators placed above it stay below 7.2~GHz. At the chosen operating point $f_{gf}=3.019/3.198$~GHz ($D/A$) and $f_{ef}=13.1/14.5$~MHz. The plasmon lines sit at $f_{g\to 3}=6.220/6.243$~GHz and $f_{f\to 5}=6.470/6.460$~GHz, so $\Delta_{\mathrm{plasmon}}=+250/+216$~MHz, and the coupler band between $f_{gf}$ and $f_{g\to 3}$ is $3.20$~GHz wide, $840$~MHz wider than in the static reference. The simulated 20~mK lifetime is $T_{1,f\to e}=1138/1035\,\mu\mathrm{s}$ with dielectric scaling or $680/663\,\mu\mathrm{s}$ with mixed scaling, compared with $500\,\mu\mathrm{s}$ for the device of Ref.~\cite{an2026}; the gate and QEC simulations conservatively use $T_{1,f\to e}=450\text{--}456\,\mu\mathrm{s}$, inside the measured range of 400--$600\,\mu\mathrm{s}$.

\subsection{Single-qubit gates}\label{sec:onequbit}
Because $\bra{g}\hat{n}\ket{f}=0$, single-qubit rotations within $\{\ket{g},\ket{f}\}$ use two-photon microwave drives near $f_d\approx f_{gf}/2=1.508/1.597$~GHz ($D/A$), more than 2.6~GHz below the parked couplers and 4.6~GHz below the plasmons. We simulated a 90~ns two-harmonic $\sin^2$ pulse ($\varepsilon\approx 1.15\text{--}1.19$~GHz) with a ten-level lab-frame master equation at 20~mK without the rotating-wave approximation (RWA). The coherent infidelity is below $10^{-5}$ (averaged over input states), and the total infidelity is $1.73\times 10^{-4}$ (data) and $1.64\times 10^{-4}$ (ancilla): $8.6\text{--}8.8\times 10^{-5}$ Pauli error and $1.06\text{--}1.15\times 10^{-4}$ thermal $f\to e$ leakage. The circuit-level simulations of Sec.~\ref{sec:qec} instead use the single-qubit error measured in Ref.~\cite{an2026}: an average infidelity of $2.8\times 10^{-4}$ without leakage, i.e., a total Pauli probability of $\tfrac32\times 2.8\times 10^{-4}=4.2\times 10^{-4}$, plus $2.2\times 10^{-4}$ leakage per gate, several times larger than simulated. Appendix~\ref{app:timedomain} shows the populations, Bloch vector and leakage during the gate.

All data fluxonia share one drive frequency, so an idle data qubit sees an attenuated copy of a neighbor's drive at its own two-photon resonance. The two-photon Rabi rate scales as $\varepsilon^2$, so the resulting error scales as the fourth power of the crosstalk amplitude ratio: after virtual-$Z$ correction of the Stark phase~\cite{mckay2017}, lab-frame simulations give $4.3\times 10^{-5}$ at $-20$~dB and $4.3\times 10^{-7}$ at $-30$~dB. The ancilla drive, 180~MHz off the data two-photon resonance, produces only a calibratable Stark phase.

\subsection{Readout and resonator placement}\label{sec:readout}
Each fluxonium is coupled through $C_r$ to its own readout resonator. A resonator close to a plasmon line gives a large dispersive contrast, but its photons also drive measurement-induced state transitions (MIST)~\cite{sank2016,shillito2022,cohen2023,khezri2023,dumas2024} that excite the qubit out of the code space above a critical photon number. In the static reference, a resonator at 6.30~GHz, only 200~MHz above $f\to 5$, hybridizes $\ket{f}$ with plasmon states at 6 photons (App.~\ref{sec:audit}). We place the ancilla resonator at $\Delta_{r,f5,A}=+280$~MHz above $f\to 5$ (and the unmeasured data resonator at $\Delta_{r,f5,D}=+230$~MHz), where a branch analysis without the rotating-wave approximation (App.~\ref{app:mist}) shifts the ancilla hybridization onset to $n_{\mathrm{hyb}}\ge 11$ photons.

The ancilla resonator ($f_{r,A}=6.739$~GHz, $C_{r,A}=0.90$~fF, $\kappa/2\pi=3.5$~MHz, bare $\chi_{gf}/2\pi=1.58$~MHz) performs a $\tau_{\mathrm{ro}}=800$~ns three-state readout at $\bar{n}=5.0$ photons that distinguishes $\ket{g}$, $\ket{e}$, and $\ket{f}$, allowing ancilla leakage to be detected and reset every cycle (cf.\ dispersive fluxonium readout~\cite{gusenkova2021}). Our readout model (App.~\ref{app:readout}) predicts assignment errors of $0.57\%$ at measurement-chain quantum efficiency $\eta=0.55$ ($1.50\%$ at $\eta=0.35$, $\bar{n}=5.5$; or $0.41\%$/$0.87\%$ in $1.0\,\mu\mathrm{s}$), motivating a $1\%$ design target for the QEC baseline. Because hardware has not yet reached this mark---Ref.~\cite{an2026} measures assignment errors of $2.6\%$ for $\ket{g}$ and $4.8\%$ for $\ket{f}$ (mean $3.7\%$, including state preparation, using mapping pulses rather than direct $g$--$f$ discrimination)---Sec.~\ref{sec:readouterr} also reports QEC performance at $3.7\%$. Following integration, a 100~MHz bandpass Purcell filter~\cite{jeffrey2014,sete2015} and 70~ns of active depletion~\cite{mcclure2016,bultink2016,walter2017} empty the resonator ($\bar{n}<10^{-3}$; simulated $68.2$~ns) before the next cycle begins.

The data resonator ($f_{r,D}=6.700$~GHz, $\Delta_{r,f5,D}=+230$~MHz) is not measured during QEC; it provides the dissipation for the LRU (Sec.~\ref{sec:lru}) and an enhanced mediated path for coupler reset. Coupling it weakly ($C_{r,D}=0.60$~fF, $\kappa_D/2\pi=5.5$~MHz, $\chi_{gf}/2\pi=1.10$~MHz) still lets it tolerate $3.4\times$ more thermal photons than a $C_{r,D}=0.90$~fF resonator ($\bar{n}_{\mathrm{th},r}<1.49\times 10^{-3}$ for a thermal dephasing time above $500\,\mu\mathrm{s}$; Fig.~\ref{fig:opt3}b) and, together with the smaller coupler capacitance $C_c$ of Sec.~\ref{sec:cz}, raises the data self-capacitance by $47\%$ over the static reference ($C_{\mathrm{self},D}=7.14$~fF; $C_{r,D}$ itself contributes 0.30~fF).

Because $f_{r,D}=6.700$~GHz and $f_{r,A}=6.739$~GHz sit only $39$~MHz apart---smaller than the 50~MHz half-bandwidth of a 100~MHz Purcell filter---an individual data filter centered at $f_{r,D}$ would attenuate the $6.739$~GHz ancilla readout tone by only $2.1$~dB ($T=0.62$) on a shared feedline (20~dB rejection would require a 7.8~MHz filter, incompatible with $\kappa_D/2\pi=5.5$~MHz). Each data--ancilla pair therefore shares a single 100~MHz bandpass Purcell filter centered at $6.720$~GHz ($\pm 19.5$~MHz detuning, passband transmission $T=0.868$ or $-0.61$~dB), reducing the filter count on a distance-$d$ patch from $2d^2-1$ to $d^2$ ($d^2-1$ shared pairs plus one unpaired data qubit). Raising the couplings to $J_{\mathrm{PF},A}/2\pi=10.0$~MHz and $J_{\mathrm{PF},D}/2\pi=12.6$~MHz preserves $\kappa_A/2\pi=3.5$ and $\kappa_D/2\pi=5.5$~MHz while suppressing the $f\to 5$ plasmons by $14.1$--$14.5$~dB and the $5.92$~GHz active coupler by $24.1$~dB, matching individual filters. The residual ancilla-readout drive ($\bar{n}_A=5.0$, 800~ns) populates the nearby data resonator to $\bar{n}_D\approx 0.016$ photons (versus $0.010$ with an individual 100~MHz filter), causing $p_Z\approx 8.7\times 10^{-5}$ measurement-induced dephasing per cycle (small compared with the $1.9\times 10^{-3}$ idle pure dephasing) and a calibratable $17.9$~kHz ($5.2^\circ$) Stark shift; the filter mediates a weak $J_{\mathrm{eff}}\approx 1.23$~MHz coupling between the two resonators ($38.5$~kHz frequency pull, $\sim 10^{-3}$ hybridization). Alternatively, terminating the data resonators on a separate dissipative line outside the amplifier chain eliminates this leakage and saves amplifier bandwidth. Appendices~\ref{app:resonators}--\ref{app:readout} give the full resonator optimization.

\section{Microwave-activated CZ gate through a parked transmon coupler}\label{sec:cz}

\subsection{Gate principle in the $g$--$f$ encoding}
\begin{figure*}[t]
\includegraphics[width=\textwidth]{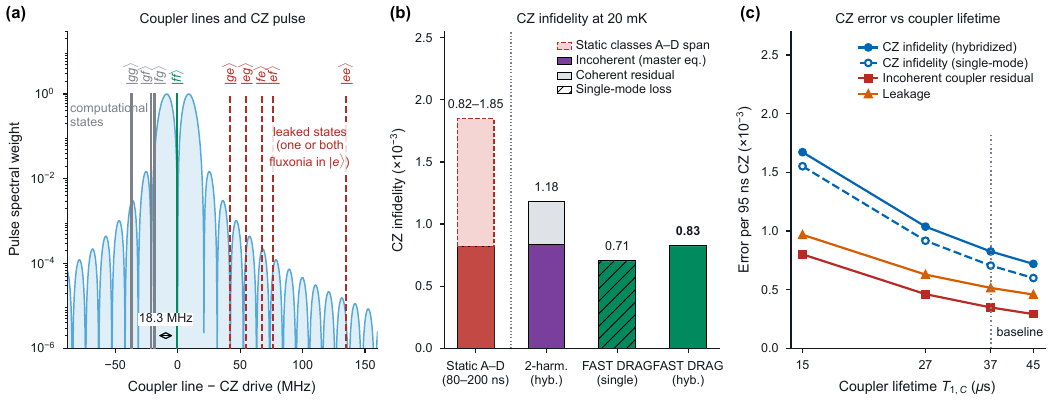}
\caption{CZ gate through a parked coupler at 20~mK. (a) Coupler transition conditioned on each two-fluxonium state, relative to the drive (solid: computational states; dashed: one or both fluxonia in $\ket{e}$), and the spectral weight of the 95~ns $K=4$ FAST DRAG pulse. The nearest competing computational line lies 18.3~MHz away ($S=19.5$~MHz); leaked-state transitions lie 42--135~MHz above the drive, where the pulse spectrum vanishes. (b) Master-equation average gate infidelity spanning static classes A--D (80--200~ns, $0.82\text{--}1.85\times 10^{-3}$; App.~\ref{sec:audit}) versus 95~ns parked CZ gates using the two-harmonic envelope ($1.18\times 10^{-3}$, hybridized model) and the FAST DRAG waveform ($0.71\times 10^{-3}$ single-mode, $0.83\times 10^{-3}$ hybridized; coherent error $8.2\times 10^{-8}$). (c) Error per FAST DRAG CZ gate versus coupler lifetime $T_{1,C}$: total infidelity in the hybridized and single-mode loss models, incoherent coupler residual, and leakage (hybridized); dotted line, baseline ($Q_C=3.1\times 10^6$).}\label{fig:czgate}
\end{figure*}

The CZ gate is a conditional $2\pi$ rotation on the coupler transition $\ket{f0f}\leftrightarrow\ket{f1f}$, driven through the coupler at a frequency resonant only when both fluxonia occupy $\ket{f}$. Completing the rotation returns the coupler to its ground state and imparts a $\pi$ phase on $\ket{ff}$ while leaving the other three computational states nearly unchanged. Although this mechanism has been demonstrated for half-flux-biased fluxonia~\cite{nesterov2018,ficheux2021,moskalenko2022,ding2023,zhang2024coupler,singh2025} and proposed for the $\ket{0}$--$\ket{1}$ encoding of integer fluxonium~\cite{wangduan2025}, the $g$--$f$ encoding adds two constraints. First, the selectivity $S=\nu_{\mathrm{ff}}-(\nu_{\mathrm{gf}}+\nu_{\mathrm{fg}})/2$---the separation of the $\ket{f0f}\leftrightarrow\ket{f1f}$ line from those conditioned on $\ket{gf}$ and $\ket{fg}$ (Fig.~\ref{fig:czgate}a)---must be large enough to support gate durations near 100~ns; it scales with $\chi_{ff}-\chi_{gg}$, and thus with the coupler detuning from the $g\to 3$ and $f\to 5$ plasmons.

Second, leaked population must remain spectrally isolated from the computational manifold. When either fluxonium occupies $\ket{e}$, the coupler transition shifts 42--135~MHz away from the $\ket{f0f}\leftrightarrow\ket{f1f}$ drive (with the $\ket{ef}$ and $\ket{fe}$ lines separated by $9.4$~MHz), so the CZ pulse leaves the pair largely unperturbed (return probability $\ge 98.4\%$, App.~\ref{app:timedomain}): the partner receives no $\pi$ phase, and the associated stabilizer check no longer measures the leaked data qubit. Because an unremoved leaked data qubit would remain in $\ket{e}$ for roughly 90 cycles, leakage must be reduced every cycle (Sec.~\ref{sec:lru}); Sec.~\ref{sec:qec} models this explicitly.

\subsection{Static couplers and dynamic parking}
\begin{figure*}[t]
\includegraphics[width=\textwidth]{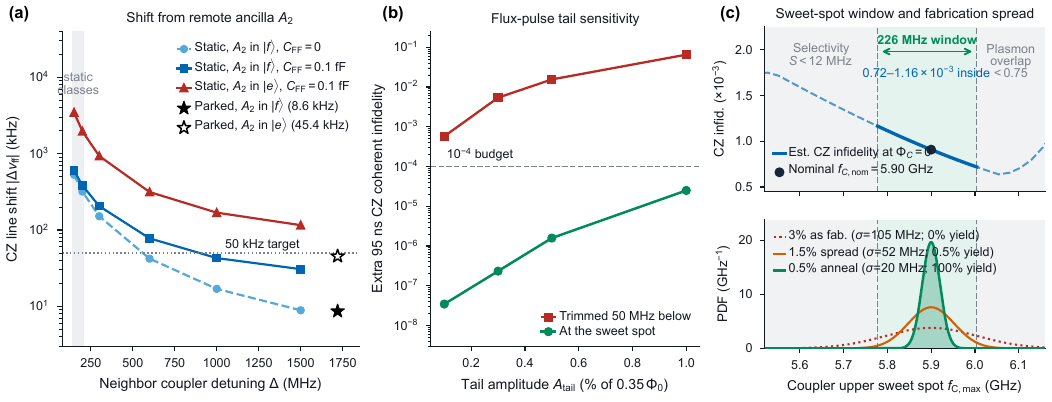}
\caption{Robustness, sweet-spot window, and fabrication yield of the parked CZ gate. (a) Shift $|\Delta\nu_{\mathrm{ff}}|$ of a CZ line when the next-nearest-neighbor ancilla $A_2$ is flipped to $\ket{f}$ or leaks to $\ket{e}$, versus detuning $\Delta$ between neighboring couplers (five-mode chain $A_1$--$C_1$--$D$--$C_2$--$A_2$); shaded band, static-class spacing ($\Delta=150$--$200$~MHz); stars, parked design ($\Delta=1.72$~GHz). (b) Extra CZ infidelity caused by exponential flux-pulse tails ($\tau=100$~ns) at the sweet spot and for a coupler trimmed 50~MHz below it (values below $10^{-8}$ clipped at $10^{-8}$). (c) Sweet-spot window and fabrication spread versus upper sweet-spot frequency $f_{C,\max}$. Top: estimated sweet-spot CZ infidelity (solid inside, dashed outside the 226~MHz safe window $[5.778,6.004]$~GHz; dot marks $f_{C,\mathrm{nom}}=5.90$~GHz); shaded gray regions lie outside the selectivity ($S<12$~MHz) and plasmon-overlap ($<0.75$) bounds. Bottom: normalized Gaussian distributions of $f_{C,\max}$ for $3\%$ as-fabricated ($\sigma=105$~MHz, 0\% $d=7$ pure sweet-spot yield), $1.5\%$ ($\sigma=52$~MHz, 0.5\% yield), and $0.5\%$ laser-annealed ($\sigma=20$~MHz, 100\% yield) disorder across 168 couplers.}\label{fig:czrobust}
\end{figure*}

The CZ gates of one layer must not perturb couplers in the other three layers. A straightforward baseline approach assigns each layer a distinct static coupler frequency---four classes A--D spaced by 150--200~MHz below the $g\to 3$ line, with fabrication spread trimmed by DC flux. Appendix~\ref{sec:audit} analyzes this static lattice for the reference fluxonium parameters~\cite{an2026} and identifies two coupler limitations. First, couplers separated by only 150--200~MHz interact via the plasmon transitions of their shared fluxonium, so flipping a next-nearest-neighbor (NNN) ancilla shifts a CZ line by 0.6~MHz, or by 3.5~MHz if that ancilla leaks to $\ket{e}$ (Fig.~\ref{fig:czrobust}a). Such state-dependent shifts cannot be calibrated within a cycle and induce coherent CZ errors exceeding $10^{-3}$. Second, DC flux can only lower a coupler frequency from its upper sweet spot, so a high-yield lattice must be fabricated high and trimmed far off the sweet spot, where $1/f$ flux noise~\cite{yoshihara2006,braumuller2020} limits coupler coherence to $T_{\phi,C}\approx 5\text{--}11\,\mu\mathrm{s}$ (App.~\ref{sec:audit}). Crowding four classes below $g\to 3$ also lengthens gate durations to 160--200~ns for classes C and D.

Dynamic parking removes these limits while every fluxonium stays at $\Phi_{\mathrm{ext}}=0$. Each coupler is an asymmetric SQUID ($d=0.30$) with its upper sweet spot ($\Phi_C=0$) near $5.90\text{--}5.92$~GHz. Between gates it is parked 1.6--1.8~GHz lower, at a frequency set by its layer: $f_{C,\mathrm{park}}=4.15$, 4.20, 4.25 and 4.30~GHz for L1--L4 ($\Phi_{\mathrm{park}}=0.358$--$0.342\,\Phi_0$), more than 2.4~GHz below the readout resonators. The four couplers of a fluxonium must not share one parking frequency. Through the fluxonium they share, parked couplers exchange excitations with an effective coupling of $\gParkMHz$~MHz when the fluxonium is in $\ket{g}$ (0.2~MHz in $\ket{f}$; App.~\ref{app:reset}); at a common 4.20~GHz, an excitation left in one coupler after a CZ gate would spread over its three neighbors within about 50~ns, before its own reset, and reach couplers that are about to perform a gate. Staggering the four layers by 50~MHz limits the largest coherent transfer to $\PtransferStag\%$. In its own CZ layer each coupler receives one flux pulse: a 12~ns adiabatic ramp to its upper sweet spot, a 95~ns plateau during which the microwave CZ drive is applied, and a 12~ns ramp back to its parking point.

Figure~\ref{fig:opt2} (App.~\ref{app:optmaps}) maps the CZ infidelity across $(C_c, f_{C,\mathrm{op}})$ under dynamic parking for the optimized fluxonia. Lowering $f_{gf}$ from $3.52/3.70$ to $3.02/3.20$~GHz and raising $f_{g\to 3}$ from $5.88/5.91$ to $6.22/6.24$~GHz improves coupler operation in five respects:
\begin{enumerate}
\item \emph{Parking bandwidth.} The window $f_{g\to 3}-f_{gf}$ widens from 2.36 to 3.20~GHz, allowing idle couplers to park at 4.15--4.30~GHz, at least 0.95~GHz above $f_{gf}$ and $\Delta\approx 1.62$--1.77~GHz below the active couplers.
\item \emph{Layer uniformity.} In the static reference, the $g\to 3$ line at 5.88~GHz confined classes A--D to 5.00--5.45~GHz with selectivity 9--12~MHz and gate durations of 160--200~ns for classes C and D. With $g\to 3$ at 6.22~GHz, every layer operates near $f_{C,\mathrm{op}}\approx 5.90\text{--}5.92$~GHz, 350~MHz below $g\to 3$ ($E_{J,\Sigma}\approx 19.5$~GHz, $E_{C,C}=0.245$~GHz, dressed $\nu_{\mathrm{ff}}=5.868$~GHz at 5.920~GHz), achieving $S=19.5$~MHz and a uniform 95~ns gate duration.
\item \emph{Spectator suppression.} A parking detuning of 1.6--1.8~GHz combined with the reduced $C_c$ lowers the NNN spectator shifts by $69\text{--}76\times$ (Sec.~\ref{sec:czrobust}) and static $ZZ$ by $41\times$, to $-13.3$~Hz (active) and $-26.8$~Hz (parked).
\item \emph{Capacitance margin.} Operating closer to the high-selectivity dispersive regime requires only $C_c=1.50$~fF rather than 2.0~fF, freeing 2.0~fF across the four couplers of each fluxonium and increasing the 2D self-capacitance from 4.845~fF to $C_{\mathrm{self},A}=6.84$~fF ($+41\%$) and $C_{\mathrm{self},D}=7.14$~fF ($+47\%$, App.~\ref{app:resonators}).
\item \emph{Readout isolation.} With the resonators at 6.70--6.74~GHz, parked couplers remain more than 2.4~GHz detuned during readout and the data LRU, suppressing coupler Purcell loss and maintaining LRU-to-coupler crosstalk below $10^{-6}$.
\end{enumerate}

\subsection{Pulse shape and gate error}\label{sec:czpulse}
We compute coherent gate errors in the lab frame without the RWA, keeping all dressed states below 20.5~GHz (App.~\ref{app:open}). A simple two-harmonic envelope leaves $3.43\times 10^{-4}$ coherent error, a peak coupler residual of $7.63\times 10^{-4}$ and $1.18\times 10^{-3}$ total error at 20~mK. Building on derivative-removal-by-adiabatic-gate (DRAG) shaping~\cite{motzoi2009,gambetta2011,chen2016,werninghaus2021}, we replace it by a smooth $C^1$ Fourier-ansatz spectrum-tailored (FAST) DRAG pulse~\cite{hyyppa2024} that vanishes at the endpoints using only six optimization parameters (four in-phase cosine harmonics $d_k$, a single first-derivative quadrature coefficient $\beta_1$, and carrier detuning $\Delta$):
\begin{align}
I(t)&=\sum_{k=1}^4 d_k\left[1-\cos(2\pi k t/T_{\mathrm{CZ}})\right],\\
Q(t)&=\beta_1 I'(t),\label{eq:czpulse}
\end{align}
with $T_{\mathrm{CZ}}=95$~ns, $d=(5.395,-0.377,0.266,0.145)$~MHz, $\beta_1=-21.45$~ns, peak $|Q/I|=0.73$, and carrier $f_d=5.8682$~GHz ($\Delta=+0.394$~MHz). This six-parameter FAST DRAG pulse keeps the quadrature amplitude modest while suppressing coherent infidelity to $8.2\times 10^{-8}$ and the coherent coupler residual to $4.5\times 10^{-9}$. Instrument imperfections then dominate the coherent error: a 1\% I/Q imbalance gives $6.20\times 10^{-5}$ and a $1^\circ$ quadrature skew $8.22\times 10^{-5}$. Appendix~\ref{app:timedomain} shows the coupler population and conditional phase during the gate.

Coupler relaxation is dominated by dielectric loss, which we evaluate in two models (App.~\ref{sec:audit}). A single-mode model assigns the loss to the coupler mode alone and bounds $T_{1,C}$ from above; a hybridized model also includes the loss of the fluxonium-attached capacitances that hybridize with the coupler and is conservative. Unless stated otherwise, coupler lifetimes and CZ errors refer to the hybridized model. At the 20~mK baseline with $Q_C=3.1\times 10^6$ ($T_{1,C}=37\,\mu\mathrm{s}$ hybridized, $54\,\mu\mathrm{s}$ single-mode), process tomography with a 32-level rotating-frame master equation (both models using $T_{1,f\to e}=450\,\mu\mathrm{s}$ and bare-state identification of all $f\leftrightarrow e$ doublets, including those shifted above 50~MHz in the $\ket{1_C}$ manifold) gives average gate infidelities of $8.26\times 10^{-4}$ (hybridized) and $7.05\times 10^{-4}$ (single-mode).

Table~\ref{tab:czbudget} (App.~\ref{app:open}) partitions the hybridized channel into mutually exclusive components and identifies the corresponding circuit-level error channel. For a two-qubit channel with leakage, the average infidelity is $\tfrac45 p_{\mathrm{Pauli}}+p_{\mathrm{leak}}$, which is reproduced exactly: $\tfrac45(3.88\times 10^{-4})+5.15\times 10^{-4}=8.26\times 10^{-4}$.

The leakage comprises the residual coupler excitation ($3.49\times 10^{-4}$) and thermal $f\to e$ decay of the two fluxonia during the gate ($1.67\times 10^{-4}$, counted with the coupler in $\ket{0}$). The idle estimate for this term is $95~\mathrm{ns}/450\,\mu\mathrm{s}=2.11\times 10^{-4}$; the $4.5\times 10^{-5}$ deficit consists of decay events that also leave the coupler excited (because the drive no longer returns it after the jump, counting them in the coupler residual) together with the smaller dressed $f$--$e$ matrix elements while the coupler is excited. Return transitions $e\to f$ within one gate are negligible. In the circuit-level model, the $f\to e$ term is already accounted for, slightly conservatively, in the per-slot thermal leakage channel, while the explicit coupler-trajectory simulations (Sec.~\ref{sec:qec}) retain the $3.49\times 10^{-4}$ $Z$-type term inside the CZ Pauli channel as a conservative upper bound on the in-gate phase error of the excitation-creating gate.

Figure~\ref{fig:czgate}b compares these errors with those of the static classes, and Fig.~\ref{fig:czgate}c shows their dependence on coupler lifetime: $1.67$, $1.04$, $0.83$, and $0.72\times 10^{-3}$ for $T_{1,C}=15$, 27, 37, and $45\,\mu\mathrm{s}$ ($Q_C=0.6$, 1.5, 3.1, and $6.1\times 10^6$). The infidelity saturates for two reasons: the hybridized lifetime levels off near $60\,\mu\mathrm{s}$ because dielectric loss in the fluxonium-attached capacitances ($Q_F$) does not improve with $Q_C$, and fluxonium $f\to e$ decay establishes a floor near $7.2\times 10^{-4}$.

\subsection{Fabrication spread and calibration}\label{sec:czyield}
Fabrication disorder spreads the coupler sweet spots by $\sigma_{\mathrm{ff}}\approx 83$~MHz for a $3\%$ junction spread. A 168-coupler distance-7 Monte Carlo of the parked lattice compares two calibration strategies.

In \emph{common-frequency trimming}, each coupler's flux-pulse plateau is trimmed to reach $5.920$~GHz. This absorbs $\sigma_{\mathrm{ff}}$ but shifts every coupler off its upper sweet spot during the 95~ns CZ gate, reproducing the one-sided yield penalty of the static reference: a 90\% $d=7$ chip yield requires a $+268$~MHz upward offset at $3\%$ $E_{J,C}$ spread (median active $T_{\phi,C}=5.2\,\mu\mathrm{s}$) or $+52$~MHz with $0.5\%$ laser annealing ($T_{\phi,C}=11.0\,\mu\mathrm{s}$; Table~\ref{tab:v1v2}), while sensitivity to flux-pulse tails increases by $10^4\times$ (Sec.~\ref{sec:czrobust}).

In \emph{sweet-spot operation}, used throughout this work, each coupler's plateau stays at its own upper sweet spot $\Phi_C=0$, and an individually calibrated microwave carrier $f_d^{(i)}$ absorbs the frequency spread. Active couplers need not share a frequency because idle neighbors are detuned by at least 1.6~GHz, preserving $T_{\phi,C}=100\,\mu\mathrm{s}$. Mapping CZ fidelity, selectivity ($S\ge 12$~MHz), and plasmon overlap ($\ge 0.75$) versus $f_{C,\max}$ defines a 226~MHz-wide safe window, $[5.778, 6.004]$~GHz, with $p_{\mathrm{CZ}}\le 1.5\times 10^{-3}$ (Fig.~\ref{fig:czrobust}c). Away from the simulated design point, the CZ error in this map is a perturbative estimate scaled to the master-equation result on an approximately 25~MHz grid, so the window boundaries carry an uncertainty of that order. Including correlated fluxonium $g\to 3$ disorder ($\sigma_{E_{J,F}}$), the 168-coupler Monte Carlo gives $0\%$ sweet-spot $d=7$ yield at the as-fabricated $3.0\%/2.0\%$ disorder ($\sigma_{\mathrm{rel}}=104.7$~MHz), and $96.9\%$ single-coupler yield ($7.6\%$ for all 168 couplers, even if couplers above the window are trimmed downward) at $1.5\%/1.0\%$ ($\sigma_{\mathrm{rel}}=52.4$~MHz). With $0.5\%$ laser annealing~\cite{hertzberg2021} ($\sigma_{\mathrm{rel}}=20.3$~MHz, $f_{C,\mathrm{nom}}=5.900$~GHz), all 168 couplers remain at their sweet spots without trimming: the $d=7$ yield is 100\%, the mean $p_{\mathrm{CZ}}=0.91\times 10^{-3}$ (95th percentile $0.97\times 10^{-3}$), and every coupler retains $T_{\phi,C}=100\,\mu\mathrm{s}$.

\subsection{Spectator shifts, flux distortion, and crosstalk}\label{sec:czrobust}
Ideal 12~ns $\sin^2$ flux ramps between each parking point (4.15--4.30~GHz) and 5.92~GHz yield a round-trip infidelity of at most $1.8\times 10^{-11}$, maximum leakage of $1.9\times 10^{-11}$, and a residual $ZZ$ phase of $4.3\times 10^{-4}$~deg. Parking also suppresses the five-mode NNN spectator shifts 69--76-fold, from $+600$~kHz and $+3.47$~MHz in the static lattice to $+8.64$~kHz ($A_2=f$) and $+45.4$~kHz ($A_2=e$; Fig.~\ref{fig:czrobust}a).

To assess cryogenic flux distortion~\cite{rol2020}, we add exponential flux-pulse tails $\delta\Phi_C(t)=A_{\mathrm{tail}}(0.352\,\Phi_0)e^{-t/\tau}$ ($\tau=100$~ns) to the lab-frame 95~ns CZ propagator (Fig.~\ref{fig:czrobust}b). At the sweet spot ($\Phi_C=0$), $df_C/d\Phi_C=0$, so a $0.5\%$ tail shifts the coupler initially by only $-43$~kHz and adds $1.58\times 10^{-6}$ CZ infidelity ($2.49\times 10^{-5}$ for a $1.0\%$ tail). With a 50~MHz trim, the linear flux slope converts the same tail into a $-2.98$~MHz shift and $1.54\times 10^{-2}$ CZ infidelity ($5.74\times 10^{-4}$ for a $0.1\%$ tail), a $10^4\times$ penalty that makes common-frequency trimming impractical under realistic flux-line distortion.

Flux crosstalk onto the static fluxonia remains a primary hardware constraint. A residual $|\delta\Phi_F|=10^{-4}\,\Phi_0$ (compensated mutual-inductance ratio $M_{CF}/M_{CC}=2.8\times 10^{-4}$ for a $0.35\,\Phi_0$ flux pulse) breaks parity only weakly, $|\bra{g}\hat{n}\ket{f}|=2.78\times 10^{-3}$ ($T_{1,fg}=230$~ms), while $\Delta f_{gf}=+27.5$~kHz adds $5.38\times 10^{-5}$ uncalibrated $Z$ error over 95~ns. At $|\delta\Phi_F|=10^{-3}\,\Phi_0$ ($M_{CF}/M_{CC}=2.8\times 10^{-3}$), $T_{1,fg}=3.6$~ms remains negligible over 95~ns, yet $\Delta f_{gf}$ grows quadratically to $+2.34$~MHz ($33\%$ uncalibrated $Z$ error). We therefore adopt a calibration target of $M_{CF}/M_{CC}\lesssim 3\times 10^{-4}$, combined with deterministic virtual-$Z$ tracking~\cite{mckay2017}.

Simultaneous CZ gates add a microwave constraint. All active couplers in a layer sit inside the 226~MHz sweet-spot window and are driven concurrently at distinct carriers $f_d^{(i)}$. Because they share no fluxonium, their static coupling passes through a coupler parked at least 1.6~GHz away and is bounded by the 8.6~kHz NNN shift ($\sim 5\times 10^{-3}$~rad per gate). Drive crosstalk is therefore the relevant error: coupler $i$ sees an attenuated copy, with amplitude ratio $\varepsilon$, of a neighbor's pulse at offset $\delta=f_d^{(j)}-f_d^{(i)}$. In lab-frame CZ simulations (App.~\ref{app:xtalk}), the response is strongly one-sided. A neighbor carrier 15--40~MHz below $f_d^{(i)}$ hits the $\ket{gg}$, $\ket{gf}$, and $\ket{fg}$ coupler lines ($-37$, $-21$, and $-18$~MHz), leaving up to $2.7\times 10^{-4}$ population error at $-40$~dB ($\varepsilon=0.01$) and $2.4\times 10^{-3}$ at $-30$~dB. A carrier more than 30~MHz above $f_d^{(i)}$, by contrast, costs at most $\sim 10^{-5}$ even at $-30$~dB. Averaging over the annealed spread ($\sigma=14.8$~MHz per carrier) yields a mean extra error per neighbor of $8.1\times 10^{-5}$ at $-40$~dB and $7.3\times 10^{-4}$ at $-30$~dB (scaling as $\varepsilon^2$). Including four simultaneously active nearest neighbors as two-qubit depolarizing noise lowers the CSS $\Lambda_{\mathrm{fit}}$ from $\LamCSS$ to $\LamXtalkForty$ at $-40$~dB and $\LamXtalkThirty$ at $-30$~dB.

Two options suppress this crosstalk: roughly $-40$~dB drive-line isolation between same-layer neighbors, or annealing neighboring couplers in the same layer into two carrier groups separated by about 80~MHz. Grouping lowers the mean extra error per neighbor to $2.3\times 10^{-5}$ at $-30$~dB (about $9\times 10^{-5}$ per CZ, comparable to $p_c=10^{-4}$ in Table~\ref{tab:qec_sweeps}) and $2.6\times 10^{-6}$ at $-40$~dB. Because the two groups span most of the safe window, their yield versus fidelity remains to be tuned.

\section{Leakage reduction and coupler reset}\label{sec:lru}

\subsection{Parity selection rules and conversion to pure $Z$ error}
Resonator-assisted $\Lambda$ pumping converts odd-parity data leakage into a pure $Z$ error without disturbing the even-parity code space. Thermal $f\to e$ transitions create leakage from $\ket{f}$ at $2.2\times 10^{-3}/\mu\mathrm{s}$ for the $T_{1,f\to e}=456\,\mu\mathrm{s}$ used here ($0.9\text{--}1.5\times 10^{-3}/\mu\mathrm{s}$ for the simulated lifetimes). The plasmon states $\ket{3}$ and $\ket{5}$ are reached far more rarely: the simulated CZ gate leaks less than $10^{-7}$ into them, a data qubit is never read out, and they decay back within about $13\,\mu\mathrm{s}$ ($Q_F=5\times 10^5$). Unless removed, leaked qubits persist for $T_{1,e\to g}\approx 250\,\mu\mathrm{s}$ ($\sim 120$ QEC cycles) and corrupt neighboring stabilizers~\cite{ghosh2013,mcewen2021,miao2023}. Ancillas are measured and conditionally reset every cycle; data qubits instead need an unconditional LRU that preserves coherence.

\begin{figure*}[t]
\includegraphics[width=\textwidth]{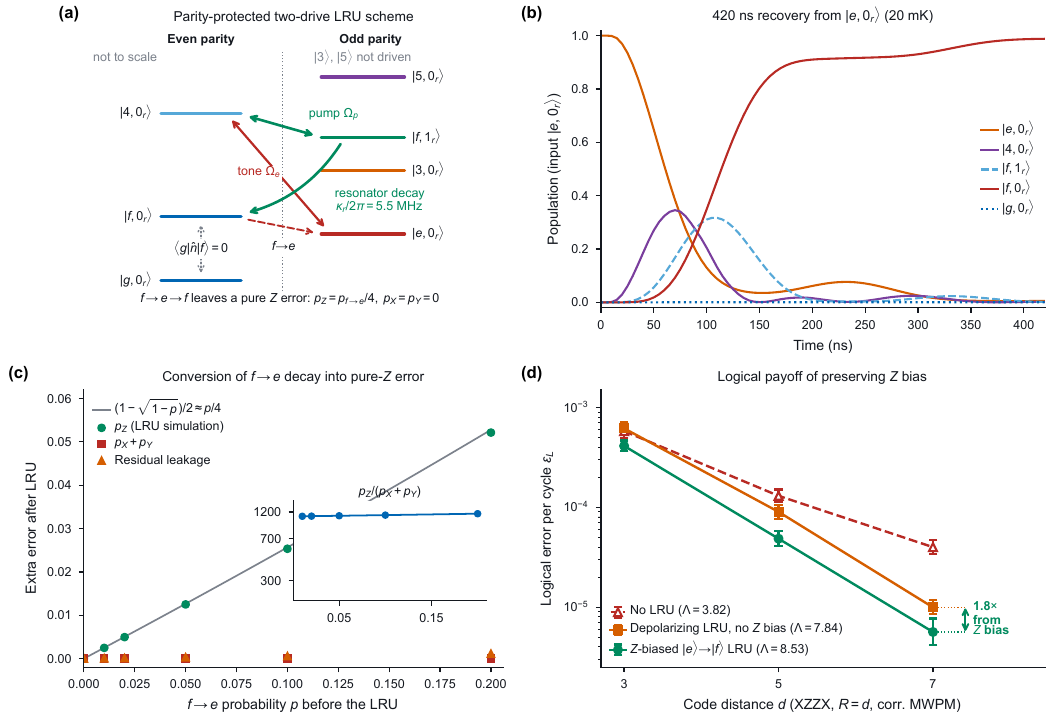}
\caption{Parity-protected $Z$-biased data LRU. (a) Level scheme (not to scale). The tone $\Omega_e$ couples $\ket{e,0_r}\leftrightarrow\ket{4,0_r}$, the pump $\Omega_p$ couples $\ket{4,0_r}\leftrightarrow\ket{f,1_r}$, and data-resonator decay ($\kappa_r/2\pi=5.5$~MHz) drains population into $\ket{f,0_r}$ while leaving $\{\ket{g},\ket{f}\}$ dark, converting each restored $f\to e$ jump into a pure-$Z$ phase error ($p_Z\approx p/4$, $p_X=p_Y=0$). Plasmon states $\ket{3}$ and $\ket{5}$ are not driven. (b) Open-system 20~mK time-domain recovery starting from $\ket{e,0_r}$ (24 dressed states): at 420~ns, $98.8\%$ reaches $\ket{f,0_r}$ and only $0.05\%$ branches to $\ket{g,0_r}$ ($C_{r,D}=0.60$~fF, $\Delta_{r,f5,D}=+230$~MHz). (c) Pauli-twirled extra error and residual leakage after an $f\to e$ jump of probability $p$ followed by the simulated 420~ns LRU, matching the analytic pure-$Z$ curve $p_Z=(1-\sqrt{1-p})/2$; inset, leakage-channel noise bias $p_Z/(p_X+p_Y)\approx 1100$. (d) Circuit-level XZZX logical error per cycle $\epsilon_L$ ($R=d$, correlated MWPM, $p_c=0$) without an LRU, with an equally efficient depolarizing LRU (no $Z$ bias), and with the parity-protected $\ket{e}\to\ket{f}$ LRU ($1.8\times$ lower $\epsilon_7$ from preserving $Z$ bias alone).}\label{fig:lru}
\end{figure*}

Leakage could in principle be cooled through the coupler, but with $T_{1,C}\approx 37\text{--}54\,\mu\mathrm{s}$ this is too slow for a $1\,\mu\mathrm{s}$ window, and dedicated lossy dissipators add footprint and wiring. We therefore pump leakage through the weakly coupled data resonator of Sec.~\ref{sec:readout} ($C_{r,D}=0.60$~fF, $f_{r,D}=6.700$~GHz, $\Delta_{r,f5,D}=+230$~MHz, $\kappa_r/2\pi=5.5$~MHz; Fig.~\ref{fig:lru}a). Using the readout resonator as the leakage sink follows unconditional resonator-assisted reset~\cite{magnard2018}, the all-microwave transmon LRU that drives $\ket{2,0_r}\to\ket{1,1_r}$~\cite{aliferis2007,battistel2021,marques2023}, and the flux-activated LRU that couples the leakage transition to the resonator--Purcell-filter system~\cite{lacroix2025lru}; both return leakage to a computational state instead of resetting the qubit, and both have been operated in repeated weight-two parity checks. To our knowledge, no such LRU has yet been demonstrated on a fluxonium.

The pumping scheme follows directly from total parity. Because $\hat{n}$ flips the fluxonium parity and $(\hat{a}+\hat{a}^\dagger)$ flips the photon parity, the dressed states split into even ($\ket{g,0_r},\ket{f,0_r},\ket{4,0_r}$) and odd ($\ket{e,0_r},\ket{3,0_r},\ket{5,0_r},\ket{f,1_r}$) manifolds. Since $\ket{e,0_r}$ and $\ket{f,1_r}$ share the same total parity, no single charge drive connects them; the shortest path therefore uses two simultaneous drives---resembling $\Lambda$-system driving in heavy fluxonium~\cite{earnest2018}---an AC-Stark-compensated single-photon tone $\Omega_e$ on $\ket{e,0_r}\leftrightarrow\ket{4,0_r}$ and a continuous pump $\Omega_p$ on $\ket{4,0_r}\leftrightarrow\ket{f,1_r}$ ($|\bra{4,0_r}\hat{n}\ket{f,1_r}|=0.0306$). Together they irreversibly drain $\ket{e}$ into $\ket{f,0_r}$ via $\kappa_r$, leaving the code states $\{\ket{g,0_r},\ket{f,0_r}\}$ dark up to a calibrated virtual-$Z$ phase. Adding two more tones to clear $\ket{5}$ and $\ket{3}$ through $\ket{4}$ would also recover plasmon leakage, but lengthens the LRU for states that are seldom populated.

Because the sink is $\ket{f,0_r}$ ($P(e\to g)\approx 0.05\%$), an $f\to e$ decay (probability $p$) followed by restoration $\ket{e}\to\ket{f}$ has diagonal Kraus operators (App.~\ref{app:kraus}),
\begin{equation}\label{eq:lru_kraus}
K_0 = \ket{g}\bra{g} + \sqrt{1-p}\,\ket{f}\bra{f}, \qquad K_1 = \sqrt{p}\,\ket{f}\bra{f},
\end{equation}
whose Pauli twirl has no bit-flip component:
\begin{equation}\label{eq:lru_pauli}
p_X = p_Y = 0, \qquad p_Z = \frac{1 - \sqrt{1-p}}{2} \approx \frac{p}{4} + \mathcal{O}(p^2).
\end{equation}
Returning $\ket{e}$ to $\ket{f}$ reduces the total Pauli error weight $4\times$ relative to an unconditional depolarizing error of probability $p$ (total weight $p$), $2\times$ relative to amplitude-damping reset to $\ket{g}$ ($p_X=p_Y=p/4$, total $p/2$), and $1.5\times$ relative to a mixed reset to $I/2$ ($3p/8$), while keeping the noise $Z$-biased---a regime well suited to biased-noise surface codes~\cite{tuckett2018,tuckett2019,puri2020,bonilla2021,darmawan2021}---during the readout and LRU window, which occupies $>55\%$ of each cycle.

\subsection{420~ns two-drive LRU}
All LRU results below come from one model: a dressed-basis master equation at 20~mK with eight fluxonium levels and three resonator levels, smooth 18~ns ramps, AC-Stark-compensated tones and all off-resonant couplings through $\hat{n}_F$ (Table~\ref{tab:lru}, App.~\ref{app:kraus}, and Fig.~\ref{fig:lru}b,c). The pump and the $\ket{e}$ tone run together for 420~ns at the end of the 960~ns readout window (1376--1796~ns; Fig.~\ref{fig:arch}e). With $C_{r,D}=0.60$~fF, $\Delta_{r,f5,D}=+230$~MHz, and $\kappa_r/2\pi=5.5$~MHz, the LRU returns $98.8\%$ of $\ket{e}$ to $\ket{f}$ and $0.05\%$ to $\ket{g}$, while $0.51\%$ remains in $\ket{e}$ ($1.15\%$ total non-computational). Longer drives remove even more ($92.9\%$, $98.8\%$, $99.3\%$, and $99.6\%$ for 300, 420, 550, and 650~ns); 420~ns leaves a 180~ns free buffer after the L4 data-resonator coupler-reset slot (836--1196~ns). A sequential three-tone LRU that first addresses $\ket{5}$ and $\ket{3}$ (200 and 230~ns) and then $\ket{e}$ (420~ns) returns $93.3\%$ of $\ket{3}$, $96.4\%$ of $\ket{5}$, and $98.9\%$ of $\ket{e}$ ($98.6\%$ for leakage injected at the start of readout) in 850~ns. The computational-subspace infidelity of the two-drive LRU ($4.68\times 10^{-4}$) is lower than that of 420~ns of idling ($6.72\times 10^{-4}$; net extra error $-2.04\times 10^{-4}$), because the drives also return thermal $f\to e$ jumps that occur within the window. All couplers remain parked more than $2.4$~GHz away (crosstalk $\ll 10^{-6}$).

The removal probability depends on when the leakage occurs. Leakage created in the readout window before the LRU starts is removed with the full $98.8\%$, and leakage created during the LRU with a probability that falls to zero at its end, so leakage created anywhere in the 960~ns window is removed in the same cycle with probability $0.865$. The circuit-level model of Sec.~\ref{sec:qec} uses $R_{\mathrm{LRU}}=0.988$ and $R_{\mathrm{RO}}=0.865$, recomputed with the same model at each effective temperature; a three-tone LRU at the same position gives $\Lambda_{\mathrm{fit}}=\LamLRUthree$ (CSS), which agrees with the baseline value $\LamCSS$ within the confidence intervals (Table~\ref{tab:qec_sweeps}), so the simpler two-drive LRU incurs no statistically significant logical penalty.

\emph{Drive amplitude.} With $C_{r,D}=0.60$~fF and $\Delta_{r,f5,D}=+230$~MHz ($|\bra{4,0_r}\hat{n}\ket{f,1_r}|=0.0306$, $1.75\times$ larger than at $+400$~MHz), critical damping ($\Omega_p\sim\kappa_r$) requires a continuous charge-drive amplitude $\varepsilon_p\approx 260$~MHz on the data line ($\varepsilon_e\approx 11.8$~MHz on $\ket{e}\leftrightarrow\ket{4}$). This induces second-order AC-Stark shifts of $+10.9$~MHz on $\ket{4,0_r}$ and $-13.0$~MHz on $\ket{5,0_r}$ ($f_p=975.0$~MHz vs.\ $f_{45}=752.9$~MHz), along with $3.5\%$ off-resonant $\ket{4,0_r}\leftrightarrow\ket{5,0_r}$ mixing. Under the coupling $h\varepsilon_p=4E_{C,F}(C_d/e)V_0$ to a $50\,\Omega$ line, reaching $\varepsilon_p=260$~MHz requires peak on-chip powers of $-66.5$, $-58.6$, and $-52.6$~dBm for drive-line capacitances $C_d=0.05$, $0.02$, and $0.01$~fF. At a $23.4\%$ duty cycle ($420/1796$~ns) behind a 20~dB mixing-chamber (MXC) attenuator~\cite{yeh2017}, this dissipates $0.005$, $0.032$, and $0.128\,\mu$W per line: $0.3$, $1.6$, and $6.3\,\mu$W across a $d=7$ patch (49 data qubits) and $0.9$, $5.4$, and $21.6\,\mu$W at $d=13$ (169 data qubits). Thus $C_d=0.02$--$0.05$~fF stays well inside typical 20~mK MXC cooling budgets ($10$--$20\,\mu$W)~\cite{krinner2019}, though larger $C_d$ increases $g\to 3$ Purcell loss unless filtered. Scaling beyond $d=13$ calls for reactive or cold attenuation, modest chirping, or a longer LRU pulse, and cryogenic heating and crosstalk must be verified experimentally.

\emph{Warm resonators.} At $f_{r,D}=6.700$~GHz and $\kappa_r/2\pi=5.5$~MHz, thermal resonator photons drive weak reverse LRU pumping ($\ket{f,0_r}\to\ket{f,1_r}\to\ket{4,0_r}\to\ket{e,0_r}$) above 30~mK: at 40~mK, residual leakage and extra dephasing are $4.47\times 10^{-4}$ and $4.76\times 10^{-4}$ per cycle (versus zero at 20~mK), turning the net extra error positive above $\sim 35$~mK (Sec.~\ref{sec:qec}).

\subsection{Coupler re-excitation during CZ gates and parametric reset}
Open-system CZ simulations show a floor of incoherent coupler excitation that must be reset every cycle. Multi-harmonic FAST DRAG shaping cuts the coherent coupler residual by $1.7\times 10^5\times$, from $7.63\times 10^{-4}$ for the two-harmonic envelope to $4.5\times 10^{-9}$ (Sec.~\ref{sec:czpulse}), yet the master equation still gives an incoherent coupler population of $3.49\times 10^{-4}$ per CZ at the baseline. If the coupler decays ($\ket{f1f}\to\ket{f0f}$) after a rotation angle $\theta$, the remainder of the drive re-excites it with probability $\sin^2(\theta/2)$---completely for a midpoint jump. Averaging over the instantaneous $\ket{1_C}$ population gives $\overline{p}_{\mathrm{cpl,incoh}}\approx\frac{3}{32}\Gamma_{1,C}T_{\mathrm{CZ}}\approx 2.4\times 10^{-4}$ over the four computational states for a square pulse at $T_{1,C}=37\,\mu\mathrm{s}$ (higher at $3.49\times 10^{-4}$ for the FAST DRAG waveform).

Without reset, parked couplers ($T_{1,C}^{\mathrm{park}}\approx 45\,\mu\mathrm{s}$, i.e., $3.9\%$ decay per $1.80\,\mu\mathrm{s}$ cycle) accumulate a steady-state excitation $p_c=\pcNoReset$ at the start of each CZ, roughly ten times the CZ Pauli error itself. Each excited coupler shifts both attached fluxonia in every time slot for about 20 cycles on average, raising the distance-7 logical error rate to $\epsNoReset$ per cycle (CSS), $\NoResetVsTransmon$ times the transmon benchmark.

Unconditional parametric flux modulation~\cite{reagor2018,zhou2021reset} of a parked coupler removes this excitation without coupler readout. Modulating at $f_{\mathrm{mod}}\approx f_r-f_{C,\mathrm{park}}$ swaps $\ket{1_C,0_r}\to\ket{0_C,1_r}$ into a resonator, which decays at rate $\kappa$; both the data resonator ($f_{\mathrm{mod}}\approx 2.4$--2.55~GHz, $\kappa_D/2\pi=5.5$~MHz) and the ancilla resonator (2.44--2.59~GHz, $\kappa_A/2\pi=3.5$~MHz) act as sinks. We simulated this reset in the time domain (App.~\ref{app:reset}, Fig.~\ref{fig:reset}). Without a dedicated capacitor, the coupler couples to a resonator only virtually through the shared fluxonium. The ancilla resonator, coupled strongly to its fluxonium ($C_{r,A}=0.9$~fF, $\chi_{gf}/2\pi=1.58$~MHz), reaches the optimum swap rate $\kappa/4$ at 0.030--$0.032\,\Phi_0$ at every parking point. With the data resonator at $f_{r,D}=6.700$~GHz and $\kappa_D/2\pi=5.5$~MHz, its fluxonium-mediated coupling is strong enough that all four layers benefit from a preliminary data-resonator slot (at the $0.05\,\Phi_0$ amplitude cap) before their ancilla-resonator slot, with no direct coupler--resonator capacitance $C_{CR}$ required.

While our baseline assumes $C_{CR}=0$ with no dedicated coupler--resonator capacitor, sweeping $C_{CR}=0$--$1.0$~fF shows that any parasitic or deliberately routed sub-femtofarad to $\sim 1$~fF direct coupling improves the reset further: $C_{CR}=0.25$ and $0.50$~fF cut the mean steady-state residual to $p_c=2.3\times 10^{-4}$ and $9.5\times 10^{-5}$ with negligible Purcell loss (scaling as $C_{CR}^{-2}$ from the $1.0$~fF values below), and with $C_{CR}=1.0$~fF to both resonators ($J_{CR}/2\pi=\JCRMHz$ and $\JCRAMHz$~MHz, $p_c=\pcResetCCR$), modulation amplitudes of 0.024 and $0.014\,\Phi_0$ reach $\kappa/4$ for both sinks. At $C_{CR}\approx 1.0$--$1.5$~fF, the shared 100~MHz bandpass Purcell filter centered at 6.720~GHz ($800$~MHz above the 5.92~GHz CZ point) suppresses coupler Purcell decay by $24.1$~dB ($257\times$).

Three practical factors govern the reset residual across the lattice. First, because the coupler frequency depends on both neighboring fluxonia, the reset sidebands for $\ket{gg}$, $\ket{gf}$, $\ket{fg}$, and $\ket{ff}$ (data, ancilla) span several megahertz---comparable to or larger than $\kappa/4$. Capturing this dispersion requires a five-mode model (data fluxonium, coupler, ancilla fluxonium, and both resonators); a single tone calibrated at each layer's parking point to minimize the worst-state residual leaves 27--64\% of the excitation after the interleaved data-plus-ancilla slots.

Second, the four couplers sharing a fluxonium must be reset sequentially through its resonator. For any passive five-mode linear network in which one resonator decays at rate $\kappa$ and four couplers at $\gamma_{1,C}=1/T_{1,C}$, Liouville's determinant identity and the AM--GM inequality lower-bound the mean excitation remaining across the five modes after time $t$ by $\exp[-(\kappa+4\gamma_{1,C})t/4]$. The ancilla resonator sits idle for 836~ns before readout and serves its four couplers in 209~ns slots: L1 and L2 after their CZ layers, and L3 and L4 at the start of the next cycle before theirs (Fig.~\ref{fig:arch}e). Between the CZ layers and the LRU, the data resonator adds a preliminary slot for every layer (L1: 209--418~ns, L2: 418--627~ns, L3: 627--836~ns, and L4: 836--1196~ns), leaving a 180~ns buffer before the 420~ns LRU starts at 1376~ns.

Depending on layer and computational state, this interleaved schedule leaves 27--64\% of the excitation behind (Fig.~\ref{fig:reset}b), cutting $p_c$ by $25\%$ relative to ancilla-only reset on L2 and L3. Adding $3.49\times 10^{-4}$ per CZ yields a steady-state residual excitation at the next gate---averaged over layers and computational states---of $p_c=\pcReset$ ($\pcResetWorst$ for the slowest state), which gives $\epsilon_7=\epsReset$ (CSS) and $\epsResetXZZX$ (XZZX; Table~\ref{tab:qec}), versus $\epsCSS$ and $\epsXZZX$ for ideal reset. Adding a 1~fF direct capacitance to both resonators cuts $p_c$ to $\pcResetCCR$ ($\epsilon_7=\epsResetCCR$ and $\epsResetCCRXZZX$; Table~\ref{tab:qec_sweeps}, App.~\ref{app:qecsweeps}).

Third, parametric swapping cannot cool a coupler below the thermal photon population of its sink resonator. At 20~mK in equilibrium this floor is negligible ($\sim 10^{-7}$ photons at 6.70--6.74~GHz, and $(3\text{--}5)\times 10^{-5}$ thermal excitation for a coupler parked at 4.15--4.30~GHz), whereas an excess population of $\bar{n}_{\mathrm{th},r}=10^{-3}$, as often observed experimentally~\cite{yan2016photons}, imposes a floor near $10^{-3}$. The QEC simulations of Sec.~\ref{sec:qec} therefore use $p_c=0$ as the ideal-reset reference, sweep $p_c$ as an error budget, and track explicit coupler trajectories for both the simulated-reset and no-reset regimes.

Side effects of the reset modulation are negligible in simulation. Swapped photons dephase the fluxonium only in the rare cycles when the coupler is excited, adding below $10^{-4}$ per CZ gate even on the ancilla resonator; similarly, the chance that an L2 coupler swaps a photon into the ancilla resonator just before readout (836~ns) is below $10^{-4}$.

Concurrent modulation also leaves neighboring gates intact. During a neighbor's 95~ns CZ gate sharing the same data fluxonium, the reset tone shifts $\nu_{\mathrm{ff}}$ by $+2.5$ to $+7.6$~kHz on average ($\pm 40$--$75$~kHz at 2.6--2.8~GHz; mean $f_{gf}$ shift $\le 84$~Hz), adding at most $2.6\times 10^{-7}$ CZ infidelity ($\le 0.036^\circ$ phase shift) in three-mode lab-frame simulations. During the 90~ns two-photon Hadamard gates (L1 data reset, L2 and L3 ancilla resets; Fig.~\ref{fig:arch}e), it induces $\pm 2.4$--$3.8$~kHz $f_{gf}$ modulation ($\le 51$~Hz mean), perturbing the ten-level unitary by $\|M-M_0\|_F\le 2.6\times 10^{-5}$ ($\lesssim 2\times 10^{-10}$ coherent infidelity; $\lesssim 2\times 10^{-8}$ at tenfold larger amplitude). With $M_{CF}/M_{CC}\lesssim 3\times 10^{-4}$, a $0.050\,\Phi_0$ tone couples up to $15\,\mu\Phi_0$ onto an active sweet-spot coupler ($2.6\times 10^{-9}$ CZ infidelity), and $1/f$ flux noise at parking ($|df_C/d\Phi_C|=9.2$--$9.5$~GHz/$\Phi_0$, $T_{\phi,C}^*\approx 3.2\,\mu\mathrm{s}$ at $A=2\,\mu\Phi_0/\sqrt{\mathrm{Hz}}$) raises the 209~ns residual by only $+10^{-4}$. Residual flux crosstalk and spurious chip modes still require experimental verification (Sec.~\ref{sec:discussion}).

\section{QEC architecture and circuit-level performance}\label{sec:qec}

\subsection{Cycle}
\begin{figure*}[t]
\includegraphics[width=\textwidth]{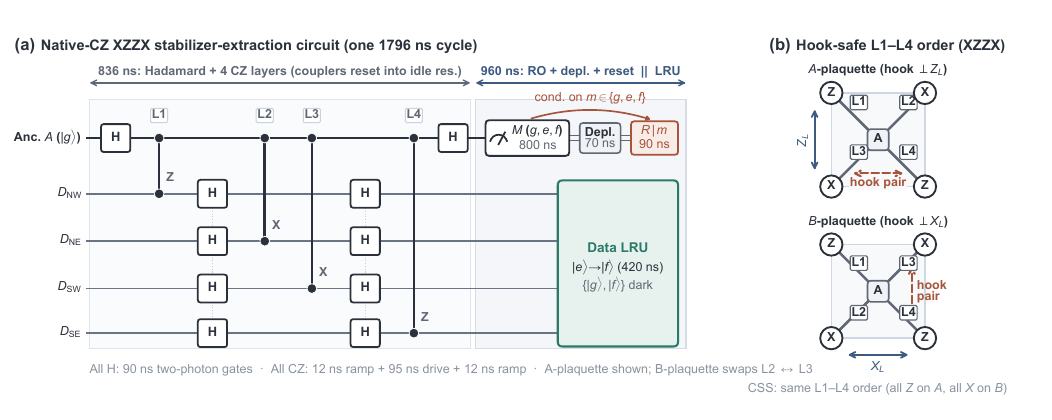}
\caption{Compiled native-CZ stabilizer-extraction circuit and hook-safe layer ordering. (a) One 1796~ns QEC cycle of a rotated XZZX $A$-plaquette ($B$-plaquettes swap L2 and L3). All Hadamard gates are 90~ns two-photon pulses, and each CZ layer comprises 12~ns flux ramps around a 95~ns drive plateau. The three-state ancilla measurement $M(g,e,f)$ (800~ns) is followed by 70~ns active resonator depletion and a 90~ns reset pulse conditioned on the recorded outcome $m$ (curved arrow; a readout error therefore triggers the wrong reset pulse, Sec.~\ref{sec:readouterr}), while the 420~ns two-drive data LRU ($\ket{e}\to\ket{f}$, leaving $\{\ket{g},\ket{f}\}$ dark) runs concurrently across all four data qubits. (b) Hook-safe L1--L4 plaquette ordering for $A$- and $B$-plaquettes: a single ancilla fault after L1 propagates to the L3--L4 pair (dashed arrow), which runs perpendicular to the corresponding logical operator ($Z_L$ or $X_L$) and thus preserves circuit distance $d$. CSS memories use the same L1--L4 order with all-$Z$ ($A$) and all-$X$ ($B$) checks.}\label{fig:qeccirc}
\end{figure*}

The order of the four CZ layers L1--L4 (Fig.~\ref{fig:arch}d) must prevent hook errors, in which a single fault on an ancilla spreads to two data qubits and lowers the circuit distance $d$~\cite{fowler2012,tomita2014}. With native CZ gates, preserving $d$ in rotated CSS and XZZX codes~\cite{horsman2012,bonilla2021} requires two ancilla Hadamard slots (before L1 and after L4) and two data Hadamard slots (between L1 and L2 and between L3 and L4), as shown in Fig.~\ref{fig:qeccirc}. In XZZX every data qubit follows the same basis rotation $[Z,X,X,Z]$ across L1--L4, whereas in CSS the odd-sublattice rotations move to the pre-L1 and post-L4 slots in parallel with the ancilla Hadamards. Table~\ref{tab:timing} (App.~\ref{app:cycle}) lists every operation and gives cycle times of $1796$~ns ($\eta=0.55$, $\tau_{\mathrm{ro}}=800$~ns) and $1996$~ns ($\eta=0.35$, $\tau_{\mathrm{ro}}=1000$~ns). The 420~ns data LRU runs at the end of the ancilla measurement window (1376--1796~ns), and each coupler is reset through both its data and ancilla resonators (Sec.~\ref{sec:lru}).

For conditional ancilla reset after three-state readout, a 90~ns two-photon $\ket{f}\to\ket{g}$ $\pi$ pulse leaves a residual error of $1.85\times 10^{-4}$, and a 60~ns AC-Stark-compensated single-photon $\ket{e}\to\ket{g}$ $\pi$ pulse ($f_d=3.1836$~GHz) reaches $99.943\%$ transfer ($5.73\times 10^{-4}$ residual error).

\subsection{Noise model and assumptions}
We simulate rotated CSS and XZZX surface-code memories ($d=3,5,7$, $R=d$ rounds, $X$ and $Z$ bases) in \texttt{Stim}~\cite{gidney2021} and decode them with minimum-weight perfect matching~\cite{higgott2022,higgott2025} on the detector error model of the same noisy circuit. All circuits follow the four-layer native-CZ schedule of Table~\ref{tab:timing}, are deterministic without noise, and have graphlike circuit distance $d$. For every distance and basis we sample until at least 100 logical failures occur (at most $10^7$ shots). The final transversal data measurement is noiseless, so $\epsilon_L$ describes the error per cycle of the memory and not of the data readout; Table~\ref{tab:blueprint} includes a 1\% final readout error.

\emph{Parameter choices.} Following earlier architecture studies~\cite{nguyen2022,wang2026}, we compute all error channels at a nominal temperature of 20~mK and treat excess thermal populations separately. Effective temperatures of superconducting circuits typically lie between 50 and 130~mK~\cite{jin2015thermal}, and readout resonators can retain $10^{-3}$ or more residual photons~\cite{yan2016photons}; their main effect here is a residual coupler excitation $p_c$ at the start of each CZ gate (Sec.~\ref{sec:lru}), which we sweep from 0 to $10^{-3}$. We also simulate a common effective temperature $T_{\mathrm{eff}}=20$--80~mK for the fluxonia, resonators and couplers. The coupler quality factor is $Q_C=3.1\times 10^6$ in the baseline, which gives a dressed coupler lifetime of $37\,\mu\mathrm{s}$ (hybridized loss model) to $54\,\mu\mathrm{s}$ (single-mode), and is swept from $0.6$ to $6.1\times 10^6$ ($T_{1,C}=15$--$45\,\mu\mathrm{s}$); measured couplers in F--T--F devices have so far been much shorter lived away from their sweet spot~\cite{singh2025}.

Table~\ref{tab:inputs} (App.~\ref{app:cycle}) compares every QEC input with our simulated value. The fluxonium coherence and single-qubit inputs come from Ref.~\cite{an2026}: $T_{1,f\to e}=456\,\mu\mathrm{s}$ (measured 400--$600\,\mu\mathrm{s}$), $T_{1,f\to g}=5$~ms, $T_\phi=470\,\mu\mathrm{s}$, and a single-qubit gate with $2.2\times 10^{-4}$ leakage and $2.8\times 10^{-4}$ remaining average infidelity (total Pauli probability $4.2\times 10^{-4}$).

The remaining components combine design targets, simulations, and matched benchmarks. The 1\% three-state readout error is a design target, supported by our readout model (0.57\% at $\eta=0.55$ in 800~ns, and 0.41\%/0.87\% at $\eta=0.55/0.35$ in 1.0~$\mu$s; App.~\ref{app:readout}) but below the mean 3.7\% measured in Ref.~\cite{an2026}; Sec.~\ref{sec:readouterr} gives results at that value. The CZ channel is the 20~mK, 32-state result of Sec.~\ref{sec:czpulse}. The transmon benchmark uses the component errors of Google Quantum AI's Willow processor~\cite{google2025} ($p_{\mathrm{CZ}}=3.0\times 10^{-3}$ depolarizing, $p_{1\mathrm{Q}}=3\times 10^{-4}$, $p_{\mathrm{ro}}=0.80\%$, $T_1=68\,\mu\mathrm{s}$, $T_{2,\mathrm{CPMG}}=89\,\mu\mathrm{s}$, i.e., $T_\phi=(1/T_2-1/2T_1)^{-1}=257\,\mu\mathrm{s}$, $T_{\mathrm{cycle}}=1.10\,\mu\mathrm{s}$; its gate errors are quoted as Pauli errors) within the same circuit engine.

\emph{Pure dephasing without echo.} The data qubits are not echoed during the cycle; during the last 420~ns of the 960~ns readout window they are driven by the LRU tones, so $T_\phi$ must describe free evolution. Reference~\cite{an2026} reports a $g$--$f$ Ramsey time $T_{2R}=357\pm 76\,\mu\mathrm{s}$ without erasure checks, which includes $f\to e$ and $f\to g$ decay. Our model carries these as separate channels (the leakage channel alone dephases the qubit at the rate $\Gamma_{f\to e}/2$, Eq.~\eqref{eq:lru_pauli}), so the pure-dephasing part is $1/T_\phi=1/T_{2R}-1/(2T_{1,f\to e})-1/(2T_{1,f\to g})$, i.e., $T_\phi\approx 625\,\mu\mathrm{s}$ (420--$900\,\mu\mathrm{s}$ within the error of $T_{2R}$). The baseline $T_\phi=470\,\mu\mathrm{s}$ lies at the conservative end of this range, so it needs no echo; together with the leakage channel it gives a free-evolution coherence time of $300\,\mu\mathrm{s}$, below the measured $T_{2R}$. Pure dephasing is still the largest single error of an idle data qubit ($p_Z\approx T_{\mathrm{cycle}}/2T_\phi=1.9\times 10^{-3}$ per cycle), and Sec.~\ref{sec:budget} sweeps it separately.

\emph{Noise channels.} Four channel groups enter each simulated cycle:

\begin{figure*}[t]
\includegraphics[width=\textwidth]{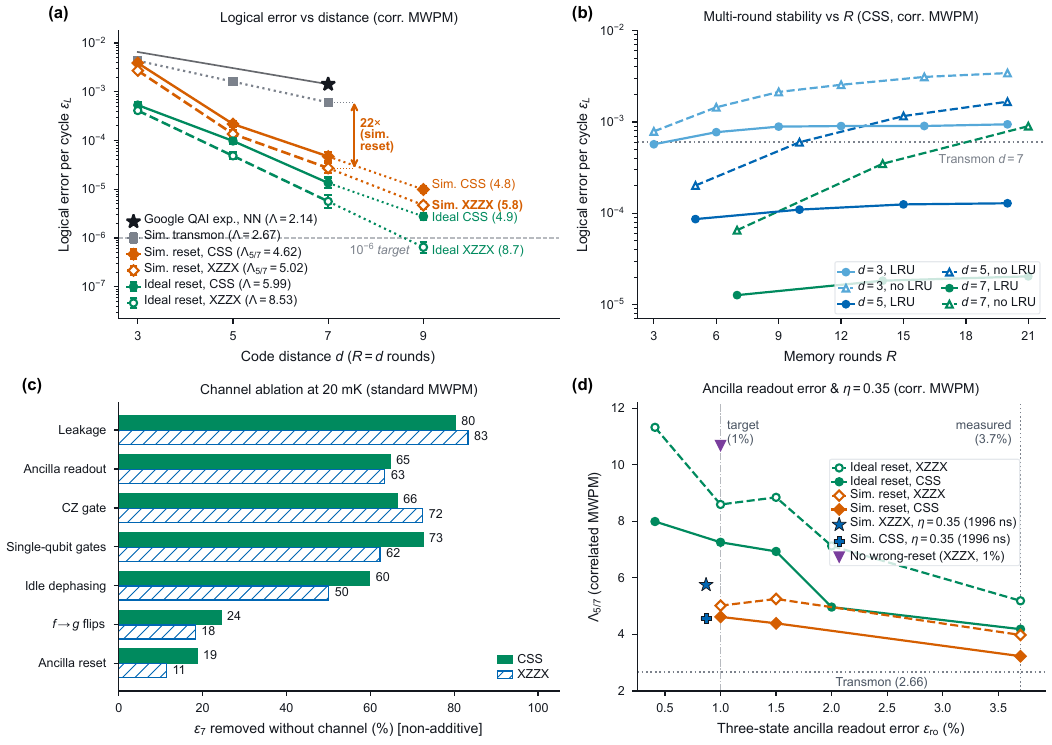}
\caption{Circuit-level memory performance, multi-round stability, error ablation, and readout sensitivity. (a) Logical error per cycle $\epsilon_L$ (averaged over $X$ and $Z$ memories; 95\% Wilson or Poisson intervals) versus code distance $d=3$--9 under correlated MWPM (Tables~\ref{tab:qec} and~\ref{tab:decoders}): Ref.~\cite{google2025} (star: reported $\epsilon_7$; line: reported $\Lambda=2.14$, neural-network decoder), the matched transmon simulation ($\Lambda=\LamCorrTransmon$), and the F--T--F design with simulated coupler reset (no $C_{CR}$, $p_c=\pcReset$) and ideal coupler reset ($Q_C=3.1\times 10^6$, $p_c=0$). CSS solid, XZZX dashed with open markers; dotted segments connect direct $d=9$ points (simulated-reset XZZX reaches $\Lambda_{7/9}=5.8$; ideal-reset XZZX reaches $\epsilon_9=\epsNineXZZXCorr<10^{-6}$, $\Lambda_{7/9}=\LamSevenNineXZZXCorr$). The arrow marks the $22\times$ reduction in $\epsilon_7$ from the matched transmon to simulated-reset XZZX ($107\times$ for ideal reset). (b) Per-cycle logical error $\epsilon_L$ versus memory rounds $R$ for CSS ($d=3,5,7$, correlated MWPM) with the two-drive LRU (solid) and without it (dashed, crossing the $d=7$ transmon benchmark by $R=21$). (c) Non-additive leave-one-out channel ablation at 20~mK (standard MWPM, $p_c=0$): percentage of $\epsilon_7$ removed when each channel is turned off individually. (d) $\Lambda_{5/7}$ (correlated MWPM) versus three-state ancilla readout error $\epsilon_{\mathrm{ro}}$ (0.41--3.7\%) for ideal and simulated reset, including $\eta=0.35$ points at 1000~ns ($0.87\%$, 1996~ns cycle; star and plus), unconditional reset at 1\% (triangle), and the 3.7\% error measured in Ref.~\cite{an2026}.}\label{fig:qec}
\end{figure*}

\begin{table*}[t]
\caption{Main circuit-level surface-code memories ($d=3,5,7$, $R=d$, averaged over $X$ and $Z$ bases, $\ge 100$ failures per distance and basis, matching Fig.~\ref{fig:qec}a and Table~\ref{tab:decoders}). Extended ablations ($C_{CR}=1$~fF, LRU swaps, readout/thermal sweeps) appear in Table~\ref{tab:qec_sweeps}, App.~\ref{app:qecsweeps}. F--T--F rows use 20~mK channels, 1796~ns cycle (except the $\eta=0.35$ row, 1996~ns and $0.87\%$ readout error), single-qubit errors from Ref.~\cite{an2026}, and the 1\% readout target. $\Lambda_{3/5}$ and $\Lambda_{5/7}$ are consecutive-distance ratios; $\Lambda_{\mathrm{fit}}$ is a failure-weighted log-linear fit over $d=3$--7 with 95\% CI (omitted when single coupler excitations defeat $d=3$). $p_{\mathrm{CZ}}$ reports average infidelity ($\tfrac45 p_{\mathrm{Pauli}}+p_{\mathrm{leak}}$) for F--T--F rows and reported/depolarizing gate error for transmon rows.}\label{tab:qec}
\begin{ruledtabular}
\footnotesize
\begin{tabular}{@{}lcccccccc@{}}
Scenario & Code & $T_{1,C}$ ($\mu$s) & $p_{\mathrm{CZ}}$ ($10^{-3}$) & $p_c$ & $\epsilon_7$ (/cycle) & $\Lambda_{3/5}$ & $\Lambda_{5/7}$ & $\Lambda_{\mathrm{fit}}$ [95\% CI] \\
\hline
\input{qec_table}
\end{tabular}
\end{ruledtabular}
\end{table*}

(i) \emph{CZ gates and coupler excitation.} Each CZ applies the 15-element Pauli channel of Sec.~\ref{sec:czpulse}, including the correlated $g\leftrightarrow f$ channel from coupler decay, with the incoherent coupler residual ($3.49\times 10^{-4}$) added as $Z$-type error. In parameter sweeps, a residual coupler excitation $p_c$ enters as an independent, uniformly random two-qubit Pauli error per gate (per-gate model). In the simulated-reset and no-reset runs, we instead follow each coupler through the nine slots of every cycle as a Markov chain: it is excited with probability $3.49\times 10^{-4}$ at the end of its CZ gate, emptied by reset slots and decay, and applies the excited-coupler channel (App.~\ref{app:reset}) to both fluxonia in every slot it remains in $\ket{1}$, while retaining the $3.49\times 10^{-4}$ $Z$-type term in the base CZ channel as a conservative bound on the in-gate phase error (Table~\ref{tab:czbudget}).

(ii) \emph{Single-qubit gates, readout, and conditional reset.} Single-qubit gates, readout, and reset use the values in Table~\ref{tab:inputs}. Because the ancilla reset pulse is conditioned on the recorded outcome, a misread ancilla also starts the next cycle in the wrong state, flipping outcomes of two consecutive cycles. Assigning the full readout error to this process is an upper bound, since late-readout relaxation can leave the ancilla in the recorded state; the transmon benchmark uses an unconditional reset without this mechanism.

(iii) \emph{Idling.} Every time slot applies parity-protected $f\to g$ bit flips and free pure dephasing as single-qubit Pauli channels on both data and ancilla qubits.

(iv) \emph{Leakage.} Thermal $f\to e$ decay and gate-induced leakage are sampled separately in every time slot on data and ancilla qubits. A leaked data qubit randomizes each check it enters (probability 1/2, standard circuit-level leakage~\cite{ghosh2013,fowler2013,suchara2015,brown2019,varbanov2020}) until cleared by the LRU (probability 0.988 per cycle, or 0.865 during the readout window; Sec.~\ref{sec:lru}). Returning to $\ket{f}$ leaves a $Z$ error with probability 1/2, while decaying to $\ket{g}$ leaves $X$ or $Y$ (modeled as depolarizing noise between L2 and L3). The data error and check flips from each leakage event are sampled jointly. A leaked ancilla randomizes its own outcome and skips its remaining CZ gates in that round, including leakage from both Hadamards, all four CZ layers, and all idle slots, with the skipped-CZ error of an ancilla leaked during L1 or L3 acting in that layer's qubit basis (a subset of parameter sweeps in Table~\ref{tab:qec_sweeps} evaluated in the round-end check basis is flagged there).

The baseline decoder is static matching on the detector error model and does not use the leakage flags of the three-state ancilla readout. Leakage-aware decoders raise the threshold or reduce the qubit overhead when leakage dominates~\cite{suchara2015,ziad2025}. An ideal herald that removes the effect of every ancilla leakage event lowers $\epsilon_7$ by $\HeraldPct\%$ ($\Lambda_{\mathrm{fit}}=\LamHerald$ versus $\LamCSS$); the data leakage, which is not measured, cannot be heralded this way. Section~\ref{sec:decoders} evaluates four zero-hardware software decoders---correlated MWPM, Markov-burst-correlated MWPM, dynamic three-state ancilla-flag reweighting, and syndrome-inferred data-leakage reweighting---on identical sampled shots.

\subsection{Baseline performance and threshold margin}
Figure~\ref{fig:qec} and Table~\ref{tab:qec} summarize the main circuit-level findings (extended sweeps appear in Table~\ref{tab:qec_sweeps}, App.~\ref{app:qecsweeps}). The matched transmon benchmark gives $\Lambda_{\mathrm{fit}}=\LamTransmon$ ($\epsilon_7=\epsTransmon$) under standard MWPM and $\Lambda_{\mathrm{fit}}=\LamCorrTransmon$ ($\epsilon_7=\epsCorrTransmon$) under correlated MWPM~\cite{higgott2025}, shifting $\Lambda$ by $\CorrGainTransmon\%$. These values bracket Ref.~\cite{google2025} ($\Lambda=2.14$ and $\epsilon_7=1.43\times 10^{-3}$ with a neural-network decoder~\cite{bausch2024}; 2.04 with ensembled matching), with $\epsilon_7$ slightly below experiment, confirming that our simplified transmon model is modestly optimistic relative to hardware.

At 20~mK with $Q_C=3.1\times 10^6$ and ideal coupler reset ($p_c=0$), standard MWPM reaches $\Lambda_{\mathrm{fit}}=\LamCSS\;\LamCSSci$ ($\epsilon_7=\epsCSS$; $\Lambda_{3/5}=\LamCSSThreeFive$, $\Lambda_{5/7}=\LamCSSFiveSeven$) for CSS and $\Lambda_{\mathrm{fit}}=\LamXZZX\;\LamXZZXci$ ($\epsilon_7=\epsXZZXone$) for XZZX. Per unit time, CSS achieves $\epsilon_7/T_{\mathrm{cycle}}=\epsPerUs\,\mu\mathrm{s}^{-1}$, roughly $\perTimeRatio\times$ below the transmon benchmark ($\epsPerUsTransmon\,\mu\mathrm{s}^{-1}$). Scaling every baseline error rate uniformly by $s$ yields $\Lambda_{\mathrm{fit}}=\LamScaleTwo$, $\LamScaleThree$, $\LamScaleFour$, and $\LamScaleSix$ at $s=2$, 3, 4, and 6, placing the threshold crossing near $s^*\approx \ScaleThreshold$ (Table~\ref{tab:qec_sweeps}). Correlated MWPM raises the F--T--F baseline to $\Lambda_{\mathrm{fit}}=\LamCorrCSS$ (CSS, $+\CorrGainCSS\%$) and $\LamCorrXZZX$ (XZZX, $+\CorrGainXZZX\%$). Underlying this XZZX gain is a strong circuit-level $Z$ bias that basis-averaged CSS rates conceal: at $d=7$ in CSS, the $Z$-error-sensitive $X$ memory has $\epsilon_7=\epsMemX$ versus $\epsMemZ$ for the $X$-error-sensitive $Z$ memory ($\epsResetMemX$ versus $\epsResetMemZ$ with simulated coupler reset).

\subsection{Coupler-excitation trajectories and lifetime}
\begin{figure*}[t]
\includegraphics[width=\textwidth]{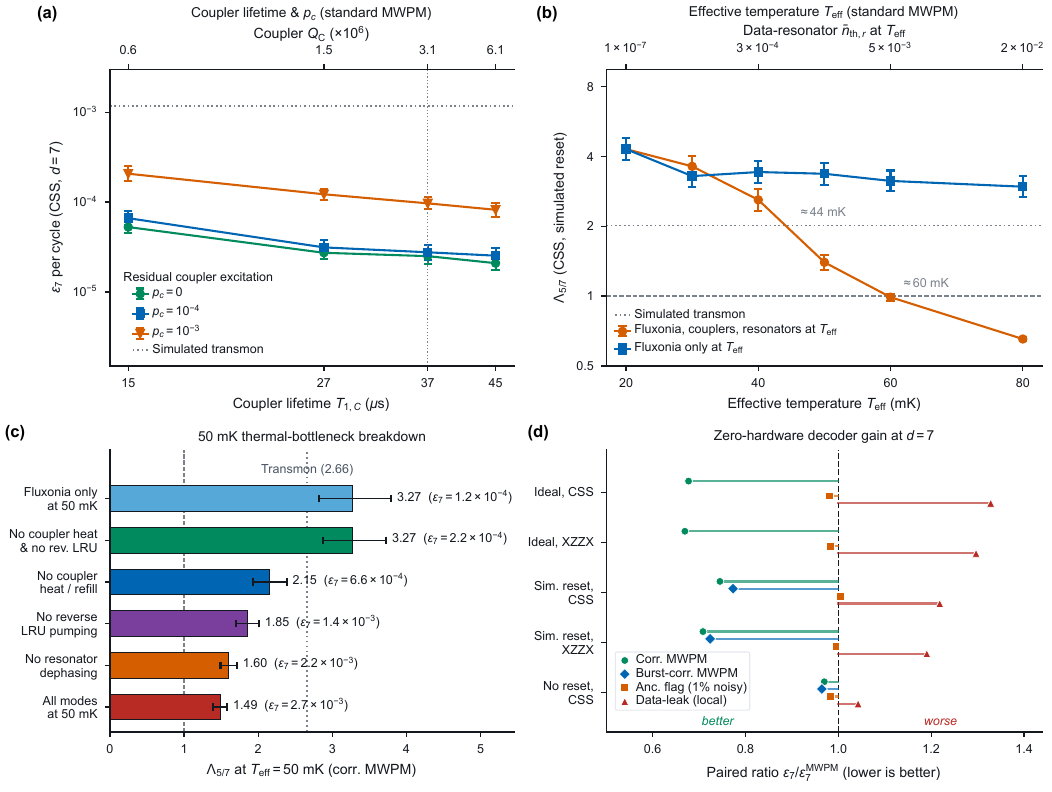}
\caption{Coupler-lifetime sensitivity, thermal ceiling, and zero-hardware decoders. (a) $\epsilon_7$ (CSS, standard MWPM) versus dressed coupler lifetime $T_{1,C}$ (hybridized loss; top axis, $Q_C$) for residual coupler excitations $p_c=0$, $10^{-4}$, and $10^{-3}$, with the CZ channel recomputed at each $Q_C$. (b) $\Lambda_{5/7}$ (CSS, standard MWPM, simulated coupler reset and explicit coupler trajectories; 95\% CIs) versus effective temperature $T_{\mathrm{eff}}$ applied to all modes (circles; top axis, equilibrium data-resonator $\bar{n}_{\mathrm{th},r}$) or fluxonia only (squares); dotted line, matched transmon simulation; dashed line, $\Lambda=1$. (c) Leave-one-out thermal breakdown at $T_{\mathrm{eff}}=50$~mK (CSS, simulated coupler reset, correlated MWPM): disabling both parked-coupler heating and reverse LRU pumping restores $\Lambda_{5/7}$ to the fluxonia-only value ($3.27$), well above the transmon benchmark. (d) Paired $d=7$ logical-error ratio $\epsilon_7/\epsilon_7^{\mathrm{MWPM}}$ across zero-hardware decoders evaluated on identical sampled shots (Table~\ref{tab:decoders}, App.~\ref{app:qecsweeps}).}\label{fig:decoders}
\end{figure*}

Within the parameter range studied, residual coupler excitation limits performance more strongly than coupler lifetime (Fig.~\ref{fig:decoders}a, Table~\ref{tab:qec_sweeps}). Under the per-gate model, raising $p_c$ from 0 to $10^{-4}$ keeps $\Lambda_{\mathrm{fit}}$ within overlapping 95\% confidence intervals ($\LamPcLow$), whereas $p_c=10^{-3}$ reduces $\Lambda_{\mathrm{fit}}$ to $\LamPcHighCSS$ (CSS) and $\LamPcHighXZZX$ (XZZX) and increases $\epsilon_7$ by $\PcHighFold\times$. Shortening $T_{1,C}$ to $15\,\mu\mathrm{s}$ lowers $\Lambda_{\mathrm{fit}}$ to $\LamTOneCShort$ ($\epsilon_7=\epsTOneCShort$), while improvements beyond $37\,\mu\mathrm{s}$ are gradual.

The penalty of an excited coupler persists far beyond the gate that created it. Subsequent CZ pulses leave it in $\ket{1}$ with probability above $0.9999$, and in every slot that it remains excited it strongly dephases both neighboring fluxonia, turning one event into a temporally correlated burst. Tracking coupler trajectories explicitly with simulated reset ($p_c=\pcReset$) gives $\epsilon_7=\epsReset$ (CSS)---$\ResetVsIdeal\times$ above ideal reset, yet $\ResetVsTransmon\times$ below the transmon benchmark. By contrast, the independent per-gate model ($\epsResetGate$) is optimistic by a factor of $\GateModelLow$. Because a single burst can defeat the $d=3$ code ($\Lambda_{3/5}\approx\LamResetThreeFive$), we track $\Lambda_{5/7}=\LamResetFiveSeven$ (CSS, standard MWPM; $\LamResetCorrFiveSeven$ correlated) and $\LamResetXZZXFiveSeven$ (XZZX, standard MWPM; $\LamResetXZZXCorrFiveSeven$ correlated), and verify scaling directly at $d=9$ across all four headline cases (Fig.~\ref{fig:qec}a).

With simulated reset, standard MWPM yields $\epsilon_9=\epsResetNine$ ($\Lambda_{7/9}=\LamResetSevenNine$) for CSS and $\epsilon_9=7.6\times 10^{-6}$ ($\Lambda_{7/9}=5.1$ [4.3, 6.0]) for XZZX. Correlated MWPM lowers these to $\epsilon_9=\epsResetNineCorr$ ($\Lambda_{7/9}=\LamResetSevenNineCorr$) and $\epsilon_9=\epsResetNineXZZXCorr$ ($\Lambda_{7/9}=\LamResetSevenNineXZZXCorr$). In every case $\Lambda_{7/9}\ge\Lambda_{5/7}$, confirming that residual coupler bursts do not cause sub-exponential scaling up to $d=9$. With ideal reset, correlated MWPM reaches $\epsilon_9=\epsNineXZZXCorr<10^{-6}$ directly at $d=9$ for XZZX ($\Lambda_{7/9}=\LamSevenNineXZZXCorr$; standard MWPM: $1.4\times 10^{-6}$, $\Lambda_{7/9}=6.2$), while CSS reaches $\epsilon_9=\epsNine$ (standard, $\Lambda_{7/9}=\LamSevenNine$) and $2.8\times 10^{-6}$ (correlated, $\Lambda_{7/9}=4.9$).

Reset timing accounts for part of the remaining penalty: even an idealized reset that empties every coupler once per cycle at the end of readout yields $\epsilon_7=\epsResetEnd$. Without reset, excitations accumulate to $p_c=\pcNoReset$ and raise $\epsilon_7$ to $\epsNoReset$ ($\NoResetFold\times$ above simulated reset; $\Lambda_{5/7}=\LamNoResetFiveSeven$). In that regime the per-gate model reverses sign and overestimates the penalty ($\epsNoResetGate$), because it misses the clustering of errors into fewer, longer-lived bursts.

\subsection{Effective temperature and thermal photons}
To assess sensitivity beyond 20~mK, we evaluate a common effective temperature $T_{\mathrm{eff}}=20$--80~mK with the simulated coupler reset and explicit coupler trajectories, collecting $\ge 300$ failures per distance and basis (Table~\ref{tab:qec_sweeps}, Fig.~\ref{fig:decoders}b). We include thermal $g\to e$ excitation at rate $\bar{n}(f_{ge})/T_{1,e\to g}$ (exact Pauli twirl, $p_X=p_Y=p_g/4$), $f\to e$ decay scaled conservatively as $T_{1,f\to e}\propto 1/[\bar{n}(f_{ef})+1]$ from $456\,\mu\mathrm{s}$ at 20~mK, and resonator-photon dephasing. Each coupler heats at rate $\bar{n}_C/T_{1,C}^{\mathrm{park}}$ while parked ($T_{1,C}^{\mathrm{park}}=45\,\mu\mathrm{s}$), and a reset slot that removes a fraction $1-r$ of its excitation returns a thermal excitation $(1-r)\bar{n}_{\mathrm{th},r}$ from the sink resonator. The resulting $p_c$ at the CZ gates is $\pcTeffThirty$, $\pcTeffForty$, and $\pcTeffFifty$ at 30, 40, and 50~mK. Both the CZ channel and the data LRU are recomputed at each $T_{\mathrm{eff}}$, including reverse LRU pumping by thermal resonator photons, which leaves residual leakage ($\revLeakFifty$, $\revLeakSixty$, and $\revLeakEighty$ per cycle at 50, 60, and 80~mK) and extra dephasing ($\revZFifty$, $\revZSixty$, and $\revZEighty$).

With all modes at $T_{\mathrm{eff}}=20$, 30, 40, 50, 60, and 80~mK, $\Lambda_{5/7}$ drops from $\LamTeffTwenty$ to $\LamTeffThirty$, $\LamTeffForty$, $\LamTeffFifty$, $\LamTeffSixty$, and $\LamTeffEighty$, while $\epsilon_7$ climbs to $\epsTeffThirty$, $\epsTeffForty$, and $\epsTeffFifty$ at 30, 40, and 50~mK. Thus $\Lambda_{5/7}$ matches the transmon benchmark ($\LamTransmonFiveSeven$) near $\TeffTransmon$~mK and crosses threshold near $\TeffThreshold$~mK, with $\epsilon_7$ reaching the transmon level near $\TeffEpsTransmon$~mK. Heating only the fluxonia degrades performance far more gently ($\Lambda_{5/7}=\LamTqThirty$, $\LamTqForty$, $\LamTqFifty$, $\LamTqSixty$, and $\LamTqEighty$ across 30--80~mK). Disabling individual thermal channels at 50~mK under correlated MWPM (Fig.~\ref{fig:decoders}c, Table~\ref{tab:qec_sweeps}) shows where the limit comes from: turning off coupler heating lifts $\Lambda_{5/7}$ from $\LamFiftyAll$ to $\LamFiftyNoPc$ ($\epsilon_7=\epsFiftyNoPc$), turning off reverse LRU pumping gives $\LamFiftyNoRev$ ($\epsilon_7=\epsFiftyNoRev$), and turning off resonator dephasing gives $\LamFiftyNoResDeph$ ($\epsilon_7=\epsFiftyNoResDeph$). Turning off both coupler heating and reverse LRU pumping gives $\LamFiftyNoBoth$ ($\epsilon_7=\epsFiftyNoBoth$), equal to the fluxonia-only value ($3.27$). Warm resonators refilling parked couplers and driving reverse LRU pumping ($\bar{n}_{r,D}=1.6\times 10^{-3}$ at 50~mK; $\ket{f,0_r}\to\ket{f,1_r}\to\ket{4,0_r}\to\ket{e,0_r}$) therefore set the thermal ceiling. Throughout these runs, CZ gates involving leaked qubits use the randomized-check approximation rather than shot-by-shot conditional phases.

\subsection{Error-channel ablation}\label{sec:budget}
At the physical single-cycle level ($p_c=0$, Table~\ref{tab:inputs}), bulk data and ancilla fluxonia experience total per-cycle error probabilities of $0.69\%$ and $1.53\%$, respectively (splitting each CZ gate's $0.737\times 10^{-3}$ two-qubit Pauli weight evenly between data and ancilla). On a data qubit, thermal $f\to e$ plus gate leakage ($36\%$), idle pure dephasing ($28\%$), and the data-side share of four CZ gates ($21\%$) account for $85\%$ of physical faults; on an ancilla qubit, the $1\%$ readout design target alone contributes $65\%$.

Figure~\ref{fig:qec}c presents the corresponding circuit-level leave-one-out ablation, reporting the percentage of $\epsilon_7$ removed when each channel is disabled individually. In $\epsilon_7$, leakage (thermal $f\to e$ decay plus gate-induced leakage) is the single largest contributor: turning it off cuts $\epsilon_7$ by $\budgetLeakageCSS\%$ (CSS) and $\budgetLeakageXZZX\%$ (XZZX), lifting $\Lambda_{\mathrm{fit}}$ to $\budgetLamLeakageCSS$ and $\budgetLamLeakageXZZX$. Ancilla readout including wrong-reset feedback ($\budgetReadoutCSS\%$), CZ gates ($\budgetCzCSS\%$), single-qubit gates ($\budgetOneqCSS\%$), and idle pure dephasing ($\budgetDephasingCSS\%$) follow at comparable magnitudes, whereas $f\to g$ bit flips ($\budgetFgCSS\%$) and ancilla reset ($\budgetResetCSS\%$) are minor. Leakage still dominates even with $98.8\%$ end-of-cycle removal ($86.5\%$ averaged over leakage occurring during the readout window) because a leaked data qubit randomizes neighboring stabilizer checks until cleared, whereas the residual $Z$ error after restoration is comparatively small.

The LRU ablation at $p_c=0$ (Fig.~\ref{fig:lru}d and Table~\ref{tab:qec_sweeps}) separates clearing leakage from preserving $Z$ bias. Without the LRU, a leaked fluxonium recovers only via natural $e\to f$ and $e\to g$ decay (1.09\% per cycle), so leakage builds up over roughly 90 cycles and an $R=d$ memory sits far from steady state. Even in these short runs, disabling the LRU ($R_{\mathrm{LRU}}=0$) raises $\epsilon_7$ by $\NoLRUCSSFold\times$ (CSS) and $\NoLRUXZZXFold\times$ (XZZX) and cuts $\Lambda_{5/7}$ to $\LamNoLRUCSSFiveSeven$ and $\LamNoLRUXZZXFiveSeven$ (standard MWPM). Longer CSS memories under correlated MWPM expose this buildup directly (Fig.~\ref{fig:qec}b): without the LRU, $\epsilon_L$ climbs from $\epsNoLRUThreeA$ ($R=3$) to $\epsNoLRUThreeC$ ($R=12$) and $\epsNoLRUThreeD$ ($R=20$) at $d=3$, from $\epsNoLRUFiveA$ ($R=5$) to $\epsNoLRUFiveC$ ($R=10$) at $d=5$, and from $\epsNoLRUSevenA$ ($R=7$) and $\epsNoLRUSevenB$ ($R=14$) to $\epsNoLRUSevenC$ ($R=21$) at $d=7$, crossing the transmon benchmark, whereas with the LRU it stays flat at $\epsWithLRUThreeD$, $\epsWithLRUFiveC$, and $\epsWithLRUSevenC$ (the extreme $d=3,R=20$ $X$-basis no-LRU point is decoded with the LRU detector error model and cross-checked with \texttt{BP+OSD}~\cite{panteleev2021,roffe2020}). Crucially, replacing the $\ket{e}\to\ket{f}$ return with an equally efficient depolarizing channel removes $Z$ bias and raises $\epsilon_7$ by $\LRUDepolCSSFold\times$ in CSS ($\Lambda_{\mathrm{fit}}=\LamLRUDepolCSS$) and by $\LRUDepolXZZXFold\times$ in XZZX under standard MWPM ($\Lambda_{\mathrm{fit}}=\LamLRUDepolXZZX$; $\LRUDepolXZZXCorrFold\times$ and $\Lambda_{\mathrm{fit}}=\LamLRUDepolXZZXCorr$ under correlated MWPM, Fig.~\ref{fig:lru}d).

\subsection{Zero-hardware leakage- and correlation-aware decoding}\label{sec:decoders}
To measure how much logical performance can be recovered purely in software, we benchmarked four zero-hardware decoders against standard MWPM on identical sampled shots across $d=3,5,7$ (Table~\ref{tab:decoders}, App.~\ref{app:qecsweeps}, and Fig.~\ref{fig:decoders}d).

Correlated MWPM~\cite{fowler2013corr,spitz2018,higgott2025} gives by far the largest gain: at $p_c=0$ it cuts $\epsilon_7$ by $32\%$ (CSS, $\Lambda_{\mathrm{fit}}: 5.33\to 5.99$) and $33\%$ (XZZX, $6.77\to 8.53$), and with simulated reset by $26\%$ (CSS, $\Lambda_{5/7}: 3.91\to 4.62$) and $29\%$ (XZZX, $4.31\to 5.02$). Reweighting a flagged ancilla's time-like edge from the three-state readout gives a smaller, consistent $1$--$3\%$ drop in $\epsilon_7$ (with $1\%$ assignment noise matching ideal flags within error bars), showing that most logical leakage errors sit on the unmeasured data qubits.

Simple local heuristics do not help further. Adding exact round-to-round excited-coupler pairs from an 8-state Markov model (\emph{Burst-corr.}) is slightly worse than correlated MWPM with simulated reset ($0.77\times$ vs.\ $0.74\times$ CSS; $0.72\times$ vs.\ $0.71\times$ XZZX), because single-round marginals are attenuated while excitations at $p_c=\pcReset$ rarely last many cycles; without reset ($p_c=\pcNoReset$), 20-cycle bursts overwhelm two-step pairs ($0.96\times$). A local rule that softens neighbor time-like edges whenever two or more checks fire $(D_r,D_{r+1})=(1,1)$ raises $\epsilon_7$ by $19$--$33\%$ at $d=7$ because of false positives. Better software decoding of unmeasured data leakage and long coupler bursts will need global space-time methods such as hidden-Markov, belief-propagation, or neural-network decoders~\cite{varbanov2020,roffe2020,panteleev2021,bausch2024}.

\subsection{Readout error}\label{sec:readouterr}
A misread ancilla also triggers the wrong reset pulse, raising the baseline $\epsilon_7$ by $\WrongResetFoldCSS\times$ (CSS) and $\WrongResetFoldXZZX\times$ (XZZX) relative to an unconditional reset at the same 1\% readout error (Fig.~\ref{fig:qec}d). At the mean 3.7\% error measured in Ref.~\cite{an2026} (which includes state preparation), ideal reset under standard MWPM gives $\Lambda_{\mathrm{fit}}=\LamRoMeasCSS$ ($\epsilon_7=\epsRoMeasCSS$, CSS) and $\LamRoMeasXZZX$ ($\epsRoMeasXZZX$, XZZX). With simulated reset and correlated MWPM, those become $\epsilon_7=\epsRoMeasResetCSS$ ($\Lambda_{5/7}=\LamRoMeasResetCSS$, CSS) and $\epsRoMeasResetXZZX$ ($\LamRoMeasResetXZZX$, XZZX), keeping CSS $\RoMeasVsTransmon\times$ below the matched transmon benchmark. At a realistic multiplexed-TWPA efficiency $\eta=0.35$ (App.~\ref{app:readout}), extending readout from 800 to 1000~ns ($T_{\mathrm{cycle}}=1996$~ns, $\epsilon_{\mathrm{ro}}=0.87\%$) preserves $\Lambda_{5/7}=\LamEtaLowXZZX$ ($\epsilon_7=\epsEtaLowXZZX$, simulated-reset XZZX, correlated MWPM; Table~\ref{tab:qec}). Even at 800~ns ($\epsilon_{\mathrm{ro}}=1.50\%$), it maintains $\Lambda_{5/7}=5.25$. At the 0.41\% error predicted in $1.0\,\mu\mathrm{s}$ for $\eta=0.55$, ideal-reset $\Lambda_{\mathrm{fit}}$ rises to $\LamRoLowCSS$ (CSS) and $\LamRoLowXZZX$ (XZZX, correlated MWPM).

\subsection{Pure dephasing}
The architecture is comparatively insensitive to pure dephasing alone. Sweeping only $T_\phi$ across all fluxonia gives $\Lambda_{\mathrm{fit}}=\LamTphiA$, $\LamTphiB$, $\LamTphiC$, $\LamCSS$, $\LamTphiD$, and $\LamTphiE$ for $T_\phi=100$, 200, 300, 470, 700, and $1000\,\mu\mathrm{s}$ (Table~\ref{tab:qec_sweeps}). Across the range implied by the measured Ramsey time (420--$900\,\mu\mathrm{s}$), $\Lambda$ varies by less than 20\%, and even $T_\phi=100\,\mu\mathrm{s}$ (near the $86\,\mu\mathrm{s}$ reported on a second device~\cite{liu2026}) remains above the transmon benchmark.

\section{Discussion}\label{sec:discussion}
Table~\ref{tab:archcompare} compares this architecture with three other superconducting surface-code approaches.

\begin{table*}[t]
\caption{Qualitative and quantitative comparison of four superconducting surface-code architectures. Entries use matched circuit-level CSS estimates from Table~\ref{tab:resources} where available; dashes (--) denote metrics not evaluated under matched conditions. For the erasure fluxonium, no matched $d=13$ F--T--F resource estimate exists, and no cycle time is fixed without specifying check hardware. For this work, ``0 fast'' indicates no qubit flux pulses; static flux offsets within $10^{-4}\,\Phi_0$ likely require slow DC bias lines or gradiometric loops (Sec.~\ref{sec:disc_resources}).}\label{tab:archcompare}
\begin{ruledtabular}
\footnotesize
\setlength{\tabcolsep}{3.5pt}
\begin{tabular}{@{}p{3.25cm}p{2.3cm}p{2.2cm}p{1.75cm}p{3.35cm}p{3.75cm}@{}}
Architecture & Elements at $\epsilon_L=10^{-6}$ & Qubit flux lines & $T_{\mathrm{cycle}}$ ($\mu$s) & Dominant bottleneck & Demonstrated vs.\ assumed \\
\hline
\raggedright This work, $g$--$f$ LRU (ideal reset, $p_c=0$) & \raggedright $\ResElBase$ ($d=\ResDBase$) & \raggedright 0 fast ($+2d^2\!-\!1$ slow DC if needed) & 1.80 & \raggedright $f\to e$ leakage; 1\% RO target; thermal ceiling ($\lesssim 40$~mK) & \raggedright $T_{1,f\to e}, T_\phi$, 1Q meas.~\cite{an2026}; $Q_C$, CZ, LRU, 1\% RO sim./assumed \tabularnewline
\raggedright This work, $g$--$f$ LRU (sim.\ reset, $p_c=\pcReset$) & \raggedright $\ResElResetB$ ($d=\ResDResetB$) & \raggedright 0 fast ($+2d^2\!-\!1$ slow DC if needed) & 1.80 & \raggedright Leakage + excited-coupler bursts + 1\% RO target & \raggedright Same as above, plus 5-mode time-domain reset sim. \tabularnewline
\raggedright Half-flux fluxonium~\cite{nguyen2022} & \raggedright -- (pub.\ $p_L\!\sim\!10^{-7}$ at $d=11$, unrot.) & \raggedright Static $0.5\Phi_0$ bias & \raggedright -- (200~ns CZ/RO) & \raggedright $T_1$ decay; unmodeled thermal $\ket{0}\!\leftrightarrow\!\ket{1}$ population & \raggedright Decoherence-limited Pauli model ($T_\phi=\infty$, instant reset) \tabularnewline
\raggedright Erasure fluxonium~\cite{an2026,wang2026} & -- & \raggedright Static $0\Phi_0$ bias & \raggedright -- (check overhead) & \raggedright Erasure attribution in 2D arrays; 3.7\% RO~\cite{an2026} & \raggedright $T_{1,f\to e}$, 1Q, 3.7\% RO meas.~\cite{an2026}; direct CZ/checks~\cite{wang2026} \tabularnewline
\raggedright Transmon, Willow~\cite{google2025} (matched sim.) & \raggedright $\ResElTransmon$ ($d=\ResDTransmon$) & \raggedright 2 (XY + fast Z) & 1.10 & \raggedright CZ error ($3.0\times 10^{-3}$) and $T_1=68\,\mu\mathrm{s}$ & \raggedright Hardware-meas.\ errors ($\Lambda=2.14$ exp.~\cite{google2025}; $\LamTransmon$ sim.) \tabularnewline
\end{tabular}
\end{ruledtabular}
\end{table*}

\subsection{Device variation and benchmarks}\label{sec:disc_bench}
Our main simulations assume spatially uniform devices at 20~mK and omit slow parameter drift~\cite{klimov2018,muller2019} and ionizing-radiation bursts~\cite{vepsalainen2020,wilen2021,mcewen2022}. We test uniformity with device-to-device variation (Table~\ref{tab:qec_sweeps}): each fluxonium draws lognormal factors (median 1, width $\sigma_{\ln}$) on its dephasing rate and its $f\to e$ rate, and each coupler a factor on its CZ channel, on four independent chips per scenario. With $\sigma_{\ln}=0.3$ the ensemble keeps $\Lambda_{\mathrm{fit}}=\LamVarA$ (single chips $\LamVarAlo$--$\LamVarAhi$), and $\epsilon_7$ rises by $\VarEpsRisePct\%$. With $\sigma_{\ln}=0.5$, $\Lambda_{\mathrm{fit}}=\LamVarB$ ($\LamVarBlo$--$\LamVarBhi$); with 5\% of the fluxonia carrying fivefold rates, as for strongly coupled two-level-system (TLS) defects~\cite{klimov2018,muller2019}, $\LamVarC$ ($\LamVarClo$--$\LamVarChi$); and decoding these chips with the model of the uniform device lowers it to $\LamVarD$ ($\LamVarDlo$--$\LamVarDhi$). Static variation therefore costs little $\Lambda$ when the decoder uses calibrated per-qubit rates, and even an uncalibrated decoder keeps every simulated chip at least $\VarMinOverTransmon$ times above the transmon benchmark.

Because our noise model is simplified, the reported $\Lambda$ values should be compared with the transmon benchmark simulated in the same way ($\Lambda_{\mathrm{fit}}=\LamTransmon$) rather than directly with the experimental value $\Lambda=2.14$ of Ref.~\cite{google2025}. Even this comparison is not fully symmetric: the fluxonium CZ error is a 20~mK simulation, whereas the transmon benchmark uses measured component errors from Ref.~\cite{google2025} that already contain every experimental imperfection. Exchanging only the CZ errors separates the two contributions, following matched-model comparisons of erasure and transmon qubits~\cite{sahay2023,chang2024,gu2025} (Table~\ref{tab:qec_sweeps}, App.~\ref{app:qecsweeps}): with a $3.0\times 10^{-3}$ CZ the fluxonium memory still reaches $\Lambda_{\mathrm{fit}}=\LamFluxCZthreeVal$, and with the fluxonium CZ channel the transmon memory reaches $\LamTransmonCZfluxVal$. At equal CZ error the fluxonium advantage is therefore a factor of $\EqualCzFactor$ in $\Lambda$ rather than $\HeadlineFactor$, and about $\CzSharePct\%$ of the total advantage (in $\ln\Lambda$) comes from the CZ error alone. With correlated MWPM the corresponding values are $\LamCorrFluxCZthree$ and $\LamCorrTransmonCZflux$ against $\LamCorrTransmon$, so the advantage at equal CZ error is a factor of $\EqualCzFactorCorr$ and the total ratio $\HeadlineFactorCorr$: a stronger decoder narrows the fluxonium advantage slightly but does not remove it.

The fluxonium inputs also rest mainly on one device~\cite{an2026}; a second integer fluxonium shows $T_{1,f\to e}\approx 132\,\mu\mathrm{s}$~\cite{liu2026}, which raises the $f\to e$ leakage rate 3.5-fold. As in other proposals for qubits with few experimental realizations~\cite{chamberland2022,nguyen2022}, we sweep this input (Table~\ref{tab:qec_sweeps}): $\Lambda_{\mathrm{fit}}=\LamTfeA$, $\LamTfeB$, $\LamTfeC$ and $\LamTfeD$ for $T_{1,f\to e}=132$, 200, 300 and $600\,\mu\mathrm{s}$, so even the shorter-lived device keeps $\TfeAOverTransmon$ times the $\Lambda$ of the transmon benchmark.

\subsection{Comparison with a half-flux-biased fluxonium architecture}\label{sec:disc_halfflux}
A previous fluxonium surface-code proposal~\cite{nguyen2022} reports a cumulative logical error rate $p_L\sim 10^{-7}$ at $d=11$ for an unrotated XZZX code (441 qubits, compared with 241 in the rotated layout used here). That estimate uses a decoherence-limited Pauli model ($T_1=0.3$--$1$~ms, $T_\phi=\infty$, 10~ns single-qubit gates, 200~ns CZ gates, 200~ns readout, and instantaneous reset, taking $1-F_{\mathrm{avg}}$ as the total Pauli probability), omits coherent errors, crosstalk, leakage, and wrong-reset feedback, and includes a $1\%$ final data readout error (which keeps $p_L$ nearly insensitive to $T_1$ at small $d$). Re-evaluating both architectures under matched circuit conventions isolates the underlying physical trade-off (Table~\ref{tab:blueprint}, App.~\ref{app:qecsweeps}).

Placed inside the idealized environment of Ref.~\cite{nguyen2022} with no leakage, our parity-protected lifetime $T_{1,f\to g}=5$~ms gives $p_L(11)=\bpGFStrictUnrotPLeleven$ (unrotated) and $\bpGFStrictRotPLeleven$ (rotated), 27--28\% below our reproduction of Ref.~\cite{nguyen2022} at $T_1=700\,\mu\mathrm{s}$ ($\bpNGUnrotPLeleven$ unrotated, $\bpNGRotPLeleven$ rotated; switching alone from unrotated to rotated accounts for a $4.7\times$ jump, and our unrotated $d=3$--7 fit lies slightly above the plotted $\sim 10^{-7}$ mainly because it omits mild curvature beyond $d=7$). Keeping our $g$--$f$ gate errors, $f\to e$ leakage, and LRU inside the external timing and idealizations of Ref.~\cite{nguyen2022} ($T_\phi=\infty$, 200~ns readout, instantaneous unconditional reset, $p_c=0$, noiseless final data measurement) yields $\Lambda_\epsilon=\bpGFinNGXZZXLam$ and $\epsilon_{11}=\bpGFinNGXZZXEpsEleven$ per cycle.

Placing the half-flux-biased model into our rotated-XZZX 20~mK environment ($T_\phi=470\,\mu\mathrm{s}$, 1796~ns cycle, exact Pauli-twirl idle errors, our CZ, single-qubit, and $5.7\times 10^{-4}$ conditional-reset errors, noiseless final data measurement, and $p_c=0$) yields $\Lambda_\epsilon=\bpNGinGFRotLam$ and $\epsilon_{11}\approx\bpNGinGFRotEpsEleven$ per cycle at $T_1=700\,\mu\mathrm{s}$---about $\bpGapRatioSeven\times$ below our $g$--$f$ baseline at $d=7$ and $\bpGapRatio\times$ extrapolated to $d=11$ ($\epsilon_{11}\approx\epsXZZXEleven$, $p_L(11)\approx\pLXZZXEleven$). At $T_1=300\,\mu\mathrm{s}$, however, the comparison reverses ($\Lambda_\epsilon=\bpNGThreeLam$, $\epsilon_{11}\approx\bpNGThreeEpsEleven$), and a $1\%$ final data readout narrows the $T_1=700\,\mu\mathrm{s}$ gap in $p_L(11)$ to $\bpGapRatioFinRO\times$. Including explicit simulated coupler reset ($p_c=\pcReset$) in rotated XZZX gives $\Lambda_{7/9}=5.08$ ($\epsilon_{11}=1.5\times 10^{-6}$) under standard MWPM and $\Lambda_{7/9}=5.76$ ($\epsilon_{11}=8.2\times 10^{-7}$) under correlated MWPM (Table~\ref{tab:blueprint}), placing our realistic trajectory model within $1.4\times$ of the per-gate $p_c=4.1\times 10^{-4}$ half-flux benchmark ($\epsilon_{11}=\bpNGinGFRotPcEpsEleven$).

This matched environment still favors the half-flux-biased model in two respects: it inherits our gate Pauli errors and $5.7\times 10^{-4}$ reset (below the $1\%$ assumed in Ref.~\cite{nguyen2022}) without adding gate leakage or the thermal $\ket{0}\leftrightarrow\ket{1}$ population typical of a low-frequency half-fluxonium at 20~mK, and its $p_c=4.1\times 10^{-4}$ entry ($\epsilon_{11}\approx\bpNGinGFRotPcEpsEleven$) uses the per-gate depolarizing model rather than explicit coupler trajectories (omitting the 24~ns ramp idle, a $\sim 2.5\%$ idle-$Z$ difference). The intrinsic gap at $T_1=700\,\mu\mathrm{s}$ thus stems chiefly from $f\to e$ thermal leakage. In return, the present architecture offers zero-flux operation without fast qubit flux lines, standard 3~GHz microwave control, and a $5.7\times 10^{-4}$ simulated reset error (the 45\% qubit reduction versus Ref.~\cite{nguyen2022} comes from the rotated layout available to both encodings), at the cost of controlling residual coupler excitation and demonstrating the parity-preserving LRU experimentally.

\subsection{Resource estimates and key assumptions}\label{sec:disc_resources}
The main assumptions that require experimental confirmation are:
\begin{enumerate}
\item A transmon coupler quality factor $Q_C=3.1\times 10^6$ (bare $T_1\approx 83\,\mu\mathrm{s}$ at 5.9~GHz; dressed lifetime 37--$54\,\mu\mathrm{s}$ at the sweet spot, comparable to high-coherence transmons~\cite{place2021} but above current F--T--F coupler experiments~\cite{singh2025}) and a fluxonium plasmon $Q_F=5\times 10^5$~\cite{somoroff2021}.
\item Active sweet-spot coupler dephasing $T_{\phi,C}=100\,\mu\mathrm{s}$ and $1/f$ flux-noise amplitude $A=2\,\mu\Phi_0/\sqrt{\mathrm{Hz}}$~\cite{yoshihara2006,braumuller2020}.
\item Suppression of next-nearest-neighbor fluxonium--fluxonium capacitance to $C_{\mathrm{FF}}\le 0.03$~fF with grounded coupler islands and airbridges, to be confirmed by 3D electromagnetic simulation, since spatially correlated unitary errors of this kind can noticeably raise logical error rates~\cite{ni2023}.
\item Parametric flux modulation of parked couplers at 2.4--2.8~GHz through their flux lines (confirmed in simulation to add $<3\times 10^{-7}$ error to neighboring CZ gates and $\le 2\times 10^{-10}$ coherent error to concurrent 90~ns Hadamard gates, though spurious chip modes remain to be tested experimentally), and readout resonators close to thermal equilibrium, so that the residual coupler excitation after reset stays near $\pcReset$ with the four layers parked at different frequencies.
\item $0.5\%$ post-fabrication laser annealing~\cite{kreikebaum2020,hertzberg2021} across 168 couplers and 97 fluxonia, needed for 100\% sweet-spot yield.
\item Static flux offsets of every fluxonium within about $10^{-4}\,\Phi_0$ of zero flux. The offset mixes $\ket{e}$ and $\ket{f}$ and shifts $f_{gf}$ quadratically: for the data fluxonium the calculated shift and $\ket{e}$ admixture of $\ket{f}$ are 27.5~kHz and 0.21\% at $10^{-4}\,\Phi_0$, 243~kHz and 1.8\% at $3\times 10^{-4}\,\Phi_0$, and 2.3~MHz and 13\% at $10^{-3}\,\Phi_0$, while making $f_{gf}$ first-order sensitive to flux noise ($\sim 550$~MHz/$\Phi_0$ at $10^{-4}\,\Phi_0$). Because a uniform global coil cannot cancel site-to-site offsets across 97 fluxonia, practical patches will likely require either a slow DC bias line per fluxonium (adding $2d^2-1$ low-bandwidth lines beyond the fast-line count in Table~\ref{tab:resources}) or gradiometric fluxonium loops. These static offsets are not included in the QEC simulations.
\item Microwave isolation of about $-40$~dB between simultaneously driven couplers of one layer, or carriers annealed into two groups about 80~MHz apart (Sec.~\ref{sec:czrobust}).
\item Continuous parallel LRU driving at $\varepsilon_p\approx 260$~MHz on every data fluxonium drive line during the 420~ns window (Sec.~\ref{sec:lru}). Driving dozens of high-amplitude tones simultaneously risks cryogenic-attenuator heating (raising $\bar{n}_{\mathrm{th},r}$), microwave crosstalk to neighboring qubits, and TLS scrambling; verifying line-heating budgets and crosstalk immunity is a prerequisite for scaling.
\end{enumerate}

\begin{table*}[t]
\caption{Estimated rotated-surface-code patch for a target logical error per cycle (Tables~\ref{tab:qec} and~\ref{tab:decoders}; anchored at direct $d=9$ runs where marked $^{a}$; $^{c}$ marks CZ-swap runs from Table~\ref{tab:qec_sweeps}). Projections with $d\gtrsim 15$ are order-of-magnitude guides only. Elements: qubits plus couplers. Lines: F--T--F, one microwave line per fluxonium and a flux line plus a microwave line per coupler (excluding $+2d^2-1$ slow DC bias lines if needed for static flux offsets); transmon, XY and Z lines per qubit and a flux line per coupler. Readout lines are not counted.}\label{tab:resources}
\begin{ruledtabular}
\footnotesize
\begin{tabular}{@{}lccc@{}}
Scenario & $\Lambda$ & $\epsilon_L=10^{-6}$: $d$ / elements / lines & $\epsilon_L=10^{-9}$: $d$ / elements / lines \\
\hline
\input{resources_table}
\end{tabular}
\end{ruledtabular}
\footnotetext[1]{Extrapolated from direct $d=9$ verification ($\Lambda_{7/9}$ for simulated reset; $\Lambda_{5/7}=1.45$ near threshold at 50~mK).}
\footnotetext[3]{Matched CZ-error swap rows (Table~\ref{tab:qec_sweeps}).}
\end{table*}

Lowering the inductive energy further (e.g., to $E_L\approx 0.12$~GHz) can lengthen $T_{1,f\to e}$ and shorten the CZ gate, but we keep $E_{L,D}/E_{L,A}=0.160/0.170$~GHz because $E_L=0.12$~GHz requires larger superinductances ($L_J>1.3\,\mu\mathrm{H}$) that are harder to fabricate reproducibly and pulls $f_{gf}$ down to $\sim 2.3$~GHz, raising the thermal occupation $\bar{n}_{\mathrm{th}}(f_{gf})$ by $2.5\times$ at 40~mK (tightening the thermal budget by nearly 10~mK).

To estimate the patch needed for a target logical error per cycle, we extrapolate $\epsilon_L(d)=\epsilon_7\Lambda^{-(d-7)/2}$ (Table~\ref{tab:resources}), using $\Lambda_{\mathrm{fit}}$, or $\Lambda_{5/7}$ for the runs with explicit coupler trajectories. A direct $d=9$ simulation of the CSS baseline gives $\epsilon_9=\epsNine$ (standard MWPM, $\Lambda_{7/9}=\LamSevenNine\;\LamSevenNineci$, vs.\ extrapolated $\epsNinePred$), while direct $d=9$ verification of the simulated-reset CSS and XZZX memories confirms $\Lambda_{7/9}\ge\Lambda_{5/7}$ in every case (Sec.~\ref{sec:qec}). A rotated distance-$d$ patch has $2d^2-1$ qubits and $4d(d-1)$ couplers. Each fluxonium needs one microwave line and no fast flux line (a static offset bias per fluxonium, if required, adds $2d^2-1$ slow DC lines and is not counted), whereas each coupler needs a fast flux line and a microwave CZ drive. For $\epsilon_L=10^{-6}$ per cycle under standard MWPM, the ideal-reset CSS baseline needs $d=\ResDBase$ ($\ResElBase$ elements, $\ResLinesBase$ lines) and the transmon benchmark $d=\ResDTransmon$ ($\ResElTransmon$ elements, $\ResLinesTransmon$ lines), a factor of $\ResElRatio$ in elements; with simulated reset (no $C_{CR}$), the CSS patch is $d=\ResDResetB$ ($\ResElResetB$ elements, $\ResLinesResetB$ lines) from $d=9$ ($\Lambda_{7/9}$) or $d=\ResDResetA$ ($\ResElResetA$ elements) from $\Lambda_{5/7}$, still $\ResRatioResetA$--$\ResRatioResetB\times$ fewer elements than the transmon benchmark. Under matched correlated MWPM, the target drops to $d=\ResDIdealXZZXCorr$ ($\ResElIdealXZZXCorr$ elements, ideal XZZX, reached directly at $d=9$), $d=\ResDSimXZZXCorr$ ($\ResElSimXZZXCorr$ elements, simulated-reset XZZX), and $d=\ResDSimCSSCorr$ ($\ResElSimCSSCorr$ elements, simulated-reset CSS), compared with $d=\ResDTransmonCorr$ ($\ResElTransmonCorr$ elements) for the transmon benchmark. A transmon with the same CZ error as the fluxonium would need $d=\ResDTransmonCZ$, so at equal CZ error the factor is $\ResElRatioCZ$. Because the F--T--F cycle is $1.63\times$ longer, the advantage per unit time is smaller: the two patches chosen for $\epsilon_L\le 10^{-6}$ per cycle reach $\ResEpsBase$ and $\ResEpsTransmon$ per cycle, i.e., $\ResPerSecBase$ and $\ResPerSecTransmon$ logical errors per second.

\subsection{Engineering priorities, coupler readout, and roadmap}\label{sec:disc_eng}
Four hardware targets determine an experimental implementation:
\begin{enumerate}
\item \emph{Cold readout resonators.} A swap cannot cool a coupler below the thermal photon number of the resonator it is swapped into, and the data resonator also drives reverse LRU pumping when it is warm. Reducing the residual coupler excitation $p_c$ from $10^{-3}$ to $10^{-4}$ raises the CSS $\Lambda_{\mathrm{fit}}$ from $\LamPcHighCSS$ to $\LamPcLow$ (Table~\ref{tab:qec_sweeps}). With a common effective temperature, $\Lambda_{5/7}$ falls from $\LamTeffThirty$ at 30~mK to $\LamTeffForty$ at 40~mK ($\bar{n}_{r,D}\approx 3\times 10^{-4}$) and $\LamTeffFifty$ at 50~mK (where both $p_c$ and reverse LRU pumping are active), so the resonators must be colder than the effective temperatures often reported~\cite{jin2015thermal,yeh2017,krinner2019}.
\item \emph{Coupler lifetime of tens of microseconds at the sweet spot.} The CZ error falls from $1.67\times 10^{-3}$ at $T_{1,C}=15\,\mu\mathrm{s}$ to $8.3\times 10^{-4}$ at $37\,\mu\mathrm{s}$ and improves only slowly beyond.
\item \emph{Fast flux-crosstalk calibration ($M_{CF}/M_{CC}\lesssim 3\times 10^{-4}$).} Coupler flux pulses of $0.35\,\Phi_0$ with 12~ns ramps require a calibrated linear flux-crosstalk matrix~\cite{rol2020} that keeps the static fluxonia within $|\delta\Phi_F|\lesssim 10^{-4}\,\Phi_0$ ($\Delta f_{gf}\le 28$~kHz, uncalibrated $Z$ error $\approx 5\times 10^{-5}$), together with per-layer virtual-$Z$ tracking~\cite{mckay2017}.
\item \emph{Wafer-scale laser annealing.} Post-fabrication junction trimming ($\sigma_{E_J}\approx 0.5\%$~\cite{hertzberg2021}) gives 100\% sweet-spot yield over 168 couplers and keeps the ancilla $f_{f\to 5}$ inside the MIST-free readout window. This has not been verified for the present circuit: laser annealing has been demonstrated on single junctions of fixed-frequency transmons~\cite{hertzberg2021}, but not on the two junctions of an asymmetric SQUID or on fluxonium junctions, and without trimming a 3\% spread gives 0\% sweet-spot yield (Fig.~\ref{fig:czrobust}c). In a closed SQUID loop, room-temperature resistance probing measures only the parallel conductance $G_1+G_2\propto E_{J,\Sigma}$, which fixes the upper sweet-spot frequency $f_{C,\max}$, but cannot independently determine the junction asymmetry $d=(E_{J1}-E_{J2})/(E_{J1}+E_{J2})$; residual spread in $d$ shifts each coupler's parking flux $\Phi_{\mathrm{park}}$ and flux slope $df_C/d\Phi_C$ (requiring per-coupler calibration of parking bias and parametric reset amplitude) without pushing $f_{C,\max}$ out of the sweet-spot window.
\end{enumerate}

\emph{Role of coupler readout.} Readout resonators on the transmon couplers would allow direct detection and conditional reset of coupler excitation, weight-2 parity checks for Floquet or subsystem codes, and faster calibration of flux-crosstalk matrices. In a scaled surface code, however, five costs outweigh these benefits: (i) a distance-7 patch has 168 couplers alongside 97 fluxonia, so coupler readout would multiply the number of readout channels by $2.7$; (ii) measurement back-action on a coupler dephases the neighboring data fluxonia; (iii) with $T_{1,C}\approx 37\text{--}54\,\mu\mathrm{s}$, a $0.5\text{--}1\,\mu\mathrm{s}$ coupler readout incurs $1\text{--}3\%$ relaxation error; (iv) coupler resonators would collide either with the 4.15--4.30~GHz parking range or with the $6.22\text{--}6.74$~GHz plasmon and readout band; and (v) the incoherent coupler excitation that would accumulate across cycles ($3.5\times 10^{-4}$ per CZ at the baseline) can be removed by unconditional parametric reset through the existing resonators without coupler readout, and what remains enters the error budget as $p_c$ (Secs.~\ref{sec:lru} and \ref{sec:qec}). Weakly coupled diagnostic coupler resonators are useful on single-cell and five-mode test chips but unnecessary in $d\ge 3$ QEC arrays.

\emph{Experimental path.} A five-step test sequence covers these points: (1) one integer fluxonium ($(5.60,1.40,0.160)$~GHz) coupled to a $C_{r,D}=0.60$~fF, $6.700$~GHz resonator ($\kappa_D/2\pi=5.5$~MHz) to measure $\Delta_{\mathrm{plasmon}}\ge 200$~MHz, thermal-photon tolerance, 90~ns two-photon Hadamards, and the 420~ns two-drive LRU; (2) one dynamically parked F--T--F cell to test 12~ns ramps, 95~ns FAST DRAG CZ gates near $8\times 10^{-4}$ infidelity, and residual coupler excitation after parametric reset; (3) a five-mode $A_1$--$C_1$--$D$--$C_2$--$A_2$ chain to check parked NNN shifts below 50~kHz and flux-crosstalk calibration to $M_{CF}/M_{CC}\lesssim 3\times 10^{-4}$; (4) a 1D repetition code to test whether the parallel data LRU keeps $Z$ bias over 100 or more cycles; and (5) a distance-3 rotated or XZZX surface code with 17 static fluxonia and 24 couplers.

\section{Conclusion}\label{sec:conclusion}

We have proposed a rotated surface-code architecture using static $g$--$f$ integer fluxonia and dynamically parked transmon couplers to deal with thermally saturated $f\to e$ decay through passive recovery instead of erasure flagging. Increasing the plasmon splitting above 200~MHz widens the coupler band to 3.2~GHz and puts the readout resonators above low-photon ionization, so couplers can park at staggered frequencies and pulse to their upper sweet spots for uniform 95~ns CZ gates. During ancilla readout, a 420~ns two-drive LRU pumps $\ket{e}$ back to $\ket{f}$ as a pure phase error, while parametric reset clears excited couplers through the existing resonators with no extra readout port or capacitor.

With published fluxonium coherence and single-qubit errors, assumed coupler coherence ($Q_C=3.1\times 10^6$), and a 1\% readout target, explicit coupler-trajectory simulations put the distance-7 logical error more than an order of magnitude below a matched transmon simulation ($\Lambda_{5/7}=\LamResetXZZXCorrFiveSeven$ and $\Lambda_{7/9}=5.8$ at $d=9$ for XZZX with correlated MWPM; $\Lambda_{5/7}=\LamResetFiveSeven$ for CSS with standard MWPM; ideal-reset XZZX reaches $\Lambda=\LamCorrXZZX$ and $\epsilon_9=\epsNineXZZXCorr$ at $d=9$). Reaching this in hardware requires cooling resonators and couplers below $\sim 40$~mK, meeting the 1\% three-state readout target, achieving tens-of-microseconds coupler lifetimes, annealing asymmetric SQUIDs to $0.5\%$, and testing parallel LRU drives and static flux bias control. In software, global space-time decoders for data leakage and excited-coupler bursts remain the clearest next step.

\begin{acknowledgments}
This project is supported by the National Science and Technology Council in Taiwan with the grant NSTC 115-2119-M-007-006, Taiwan Centers of Excellence funded by the Ministry of Education, and the Higher Education Sprout Project funded by the Ministry of Education.
\end{acknowledgments}

\section*{Data and code availability}
The code for the circuit, master-equation, fabrication-yield and surface-code simulations, together with the data and scripts behind every figure and table, will be deposited in a public Zenodo repository upon publication and are available from the authors upon reasonable request.

\appendix

\section{Static frequency-multiplexed F--T--F lattices}\label{sec:audit}
A static lattice assigns each coupler one of four fixed frequency classes (A--D) and trims fabrication spread with DC flux. We analyzed such a baseline with fluxonium parameters close to Ref.~\cite{an2026} ($E_{J,F}=5.00$~GHz, $E_{C,F}=1.40$~GHz, $E_{L,D}/E_{L,A}=0.190/0.200$~GHz; $C_c=2.0$~fF, $C_r=0.8$~fF; coupler classes at $f_C^{\mathrm{ff}}=5.45, 5.30, 5.15, 5.00$~GHz). Single-cell coherent CZ infidelities are $0.42\text{--}3.25\times 10^{-4}$ for classes A--D at $80\text{--}200$~ns. Multi-mode and open-system calculations still show three effects that limit a static four-class F--T--F lattice (Table~\ref{tab:audit} and Figs.~\ref{fig:czgate}b and~\ref{fig:czrobust}a).

\begin{table}[t]
\caption{Selected results for the static four-class reference: simplified model versus full multi-mode, open-system model (20~mK; assumed $Q_C=3.1\times 10^6$, $Q_F=5\times 10^5$, $T_{\phi,C}=100\,\mu\mathrm{s}$ unless noted).}\label{tab:audit}
\begin{ruledtabular}
\footnotesize
\begin{tabular}{@{}p{3.3cm}p{2.15cm}p{2.4cm}@{}}
Quantity & Simplified model & Full model \\
\hline
Fluxonium self-capacitance & 4.99~fF & 4.85~fF \\
CZ infidelity, classes A--D & $0.80\text{--}1.80\times 10^{-3}$ & $0.82\text{--}1.85\times 10^{-3}$ \\
Coupler Purcell lifetime ($\ket{g1g}$) & 199--1219~$\mu$s & 310--1724~$\mu$s \\
Next-nearest-neighbor shift, $A_2$ in $\ket{f}$ / $\ket{e}$, $\Delta=150$~MHz & Not converged & 0.60 / 3.47~MHz \\
Median $T_{\phi,C}$ at 90\% yield of 168 couplers: 3\% / 0.5\% spread & 5--9~$\mu$s & 5.4 / 11.4~$\mu$s \\
Hybridization-onset photon number $n_{\mathrm{hyb}}$ & Not modeled & 6 \\
Qubits in the readout window & Not modeled & 57--59.5\% \\
Coherent class-A CZ infidelity with 1\% amplitude imbalance / $1^\circ$ skew (ideal: $0.42\times 10^{-4}$) & Not modeled & $1.04 / 0.98\times 10^{-4}$ \\
\end{tabular}
\end{ruledtabular}
\end{table}

\begin{table*}[t]
\caption{Comparison of the static four-class reference and the dynamically parked F--T--F architecture (20~mK). Unmeasured hardware assumptions ($Q_C,Q_F,T_{\phi,C},C_{\mathrm{FF}},\eta,A_\Phi$) are identical for both designs.}\label{tab:v1v2}
\begin{ruledtabular}
\footnotesize
\begin{tabular}{@{}p{4.2cm}p{5.7cm}p{6.7cm}@{}}
Quantity & Static four-class reference & Dynamically parked architecture \\
\hline
Fluxonium $(E_J,E_C,E_{L,D}/E_{L,A})$ & $(5.00, 1.40, 0.190/0.200)$~GHz ($\Phi_F=0$) & $(5.60, 1.40, 0.160/0.170)$~GHz ($\Phi_F=0$, never pulsed) \\
$f_{gf}$ / $f_{ef}$ / $\Delta_{\mathrm{plasmon}}$ & $3.52/3.70$~GHz; $32\text{--}36$~MHz; $+218/+175$~MHz & $3.02/3.20$~GHz; $13.1/14.5$~MHz; $+250/+216$~MHz \\
Capacitances $(C_c,C_{r,A}/C_{r,D}) \to C_{\mathrm{self}}$ & $(2.0, 0.8/0.8)$~fF $\to 4.85$~fF & $(1.50, 0.90/0.60)$~fF $\to$ 6.84 ($A$) / 7.14 ($D$)~fF \\
Coupler scheme & 4 static classes A--D ($5.00\text{--}5.45$~GHz), DC trim & Dynamic parking: 4.15--4.30~GHz $\leftrightarrow$ sweet spot $\Phi_C=0$ (12~ns) \\
Static $ZZ$ (active / parked) & $-540$~Hz (always on) & $-13.3$~Hz active / $-26.8$~Hz parked ($41\times$ lower) \\
Next-nearest-neighbor shift, $A_2$ in $\ket{f}$ / $\ket{e}$ & $+600$~kHz / $+3.47$~MHz & $+8.64$~kHz / $+45.4$~kHz ($69\text{--}76\times$ lower) \\
Coupler dephasing in a $d=7$ patch (168 couplers)\footnotemark[1] & $T_{\phi,C}=5.4\,\mu$s (3\% spread) / $11.4\,\mu$s (0.5\% spread), 90\% yield & $T_{\phi,C}=100\,\mu$s at $\Phi_C=0$ (0.5\% spread), 100\% yield \\
Flux-pulse tail ($0.5\%$, $\tau=100$~ns) & $1.54\times 10^{-2}$ (trimmed 50~MHz off the sweet spot) & $1.58\times 10^{-6}$ at $\Phi_C=0$ ($10^4\times$ lower) \\
CZ gate duration & $80 / 130 / 160 / 200$~ns (A--D; sum 570~ns) & 95~ns in every layer ($\times 4$ layers + ramps = 476~ns) \\
CZ infidelity at 20~mK & $0.82\text{--}1.85\times 10^{-3}$, without spectator shifts & $0.71\text{--}0.83\times 10^{-3}$ (FAST DRAG); $1.18\times 10^{-3}$ (two harmonics) \\
Two-photon $H$ / conditional ancilla reset & Not simulated & $1.64\text{--}1.73\times 10^{-4}$ (90~ns) / $1.85\text{--}5.73\times 10^{-4}$ \\
Ancilla readout: frequency, error & $6.30$~GHz, $\sim 5.6\%$ (onset at 6 photons) & $6.739$~GHz, 0.57\% ($\eta=0.55$) / 1.50\% ($\eta=0.35$) in $800$~ns \\
Data thermal-photon limit (dephasing only) & $\bar{n}_{\mathrm{th},r}<6.5\times 10^{-4}$ ($T_r<41.2$~mK) & $\bar{n}_{\mathrm{th},r}<1.49\times 10^{-3}$ ($T_r<49.4$~mK, $2.3\times$ higher; reset/LRU set $\lesssim 40$~mK) \\
Data LRU and coupler reset & None & 420~ns two-drive LRU ($98.8\%$ of $\ket{e}$ removed); interleaved parametric coupler reset \\
QEC cycle time $T_{\mathrm{cycle}}$ & $2.51\,\mu$s (360~ns Hadamard, 570~ns CZ, 1000~ns readout, 580~ns passive ring-down) & 1796~ns ($\eta=0.55$) / 1996~ns ($\eta=0.35$) \\
\end{tabular}
\end{ruledtabular}
\footnotetext[1]{Static-reference trimmed values use the static-design coupler spectrum ($5.35$ and $11.4\,\mu\mathrm{s}$); evaluating the parked-design coupler spectrum with the same trim offsets gives $5.16$, $7.01$, and $11.0\,\mu\mathrm{s}$ at $3\%$, $1.5\%$, and $0.5\%$ spread.}
\end{table*}

\emph{1. Next-nearest-neighbor spectator shifts.} Couplers detuned by $\Delta=150\text{--}200$~MHz interact through the shared fluxonium plasmon transitions ($g\to 3$, $f\to 5$), producing a next-nearest-neighbor (NNN) interaction along the five-mode chain $A_1$--$C_1$--$D$--$C_2$--$A_2$~\cite{zwanenburg2026}. We compute it by hierarchical subsystem diagonalization, keeping 18 dressed states per $(A_i,C_i)$ pair and 10 levels of the shared data fluxonium; enlarging the basis to 30 pair states changes the shifts by at most $0.1\%$ at $\Delta=150$~MHz and by less than 0.5~kHz at the detuning of the parked design. Flipping the remote ancilla $A_2$ from $\ket{g}$ to $\ket{f}$ shifts the CZ transition $\nu_{\mathrm{ff}}$ of $C_1$ by $+531$~kHz ($C_{\mathrm{FF}}=0$) or $+600$~kHz ($C_{\mathrm{FF}}=0.10$~fF) at $\Delta=150$~MHz; if $A_2$ leaks to $\ket{e}$, the shift grows to $+3.14\text{--}3.47$~MHz (Fig.~\ref{fig:czrobust}a). Because virtual-$Z$ corrections are fixed within a QEC cycle, a shift of $+530$~kHz causes a coherent CZ error of $2.1\times 10^{-3}$ (class~A) to $8.2\times 10^{-3}$ (class~D) per spectator neighbor, above the $10^{-3}$ CZ budget. Reducing the shift below $50$~kHz requires $\Delta\approx 0.6\text{--}1.0$~GHz for $A_2$ in $\ket{f}$ and at least 1.5~GHz for $A_2$ in $\ket{e}$.

\emph{2. One-sided DC trimming and coupler yield.} DC flux trimming from the upper sweet spot ($\Phi_C=0$) can only lower a coupler frequency. A rotated distance-$d$ surface code contains $d^2$ data qubits, $d^2-1$ ancillas and $4d(d-1)$ couplers: 24 couplers at $d=3$ and 168 at $d=7$. Monte Carlo sampling of fabrication disorder ($\sigma_{E_{J,C}}=3\%$, $\sigma_{\mathrm{ff}}\approx 83$~MHz) gives 50.0\% single-coupler yield and 0\% patch yield without a design offset. Reaching 90\% chip yield over 168 couplers ($99.94\%$ single-coupler yield) requires designing the couplers $+268$~MHz high, so that the median coupler is trimmed $268$~MHz below its sweet spot (Table~\ref{tab:v1v2}). With $1/f$ flux noise of amplitude $A_\Phi=2\,\mu\Phi_0/\sqrt{\mathrm{Hz}}$~\cite{yoshihara2006,braumuller2020}, this trim lowers the median coupler pure-dephasing time to $T_{\phi,C}=5.35\,\mu\mathrm{s}$ (5th percentile $4.40\,\mu\mathrm{s}$; static-reference spectrum) and raises the CZ error to $3.4\times 10^{-3}$ for class~A and $8.1\times 10^{-3}$ for class~D. Even with $0.5\%$ laser annealing~\cite{hertzberg2021} ($\sigma_{\mathrm{ff}}=16$~MHz), a $+51.6$~MHz offset is needed for 90\% yield, which limits the median $T_{\phi,C}$ to $11.4\,\mu\mathrm{s}$ (5th percentile $9.5\,\mu\mathrm{s}$; static-reference spectrum). DC-trimmed static frequency classes therefore cannot provide both high yield and high coherence.

\emph{3. Readout-induced transitions at 6.30~GHz.} A readout resonator at $f_r=6.30$~GHz lies only $\Delta_{r,f5}\approx 200$~MHz above the $f\to 5$ plasmon ($\sim 6.10$~GHz). Branch tracking of the Jaynes--Cummings ladder in a $28\times 68$ basis~\cite{dumas2024} (App.~\ref{app:mist}) shows that the data $\ket{f}$ branch hybridizes strongly with plasmon states ($|\langle\hat{N}_F\rangle-2|>0.35$) at $n_{\mathrm{hyb}}=6$ photons ($n_{\mathrm{hyb}}=10$ for the ancilla $\ket{f}$). For $\bar{n}=4$, the Poisson tail $P(n\ge 6|\bar{n}=4)=21.5\%$ ($P(n\ge 10)=0.8\%$ for the ancilla) causes substantial measurement-induced leakage. The self-Kerr shift of the data resonator ($-0.23$~MHz per photon in $\ket{f}$) also compresses $\chi_{gf}$ by 35\% at four photons, and fabrication spread in $f_{f\to 5}$ ($\sigma_{f\to 5}=66\text{--}71$~MHz) leaves only 57--59.5\% of qubits inside a usable readout window, giving a yield below $10^{-2}$ for a 17-qubit $d=3$ patch. Passive ring-down at $\kappa/2\pi=2\text{--}3$~MHz takes $440\text{--}660$~ns to reach $\bar{n}<10^{-3}$, so active depletion is required~\cite{mcclure2016,bultink2016,walter2017}.

Open-system and five-mode calculations refine the simplified baseline model in three ways:
\begin{itemize}
\item \emph{Dressed-basis dissipation.} Jump operators defined on the bare subsystems violate detailed balance in a hybridized F--T--F cell as $T\to 0$ and produce $5.05\times 10^{-6}$ spurious upward excitation during an 80~ns idle. We therefore use secular dressed-basis Lindblad operators~\cite{beaudoin2011} that obey $S(+\omega)/S(-\omega)=\exp(\hbar\omega/k_{\mathrm{B}}T)$. They matter most for the $32\text{--}36$~MHz $f\leftrightarrow e$ transition, where $\bar{n}_{\mathrm{th}}\approx 11\text{--}13$ at 20~mK. The 32-level master equation gives 20~mK CZ infidelities of $0.82$, $1.20$, $1.46$ and $1.85\times 10^{-3}$ for classes A--D (Fig.~\ref{fig:czgate}b), 2--3\% above first-order perturbative estimates ($0.80$, $1.17$, $1.42$ and $1.80\times 10^{-3}$).
\item \emph{Purcell decay and dielectric loss.} Solving the five-mode non-Hermitian Hamiltonian $\hat{H}_{\mathrm{eff}}=\hat{H}_5 - i\frac{\kappa_D}{2}\hat{a}_D^\dagger\hat{a}_D - i\frac{\kappa_A}{2}\hat{a}_A^\dagger\hat{a}_A$ gives coupler Purcell lifetimes of $310, 638, 1131$ and $1724\,\mu\mathrm{s}$ for $\ket{g1g}$, 40--60\% longer than single-mode perturbative estimates ($199\text{--}1219\,\mu\mathrm{s}$) because of destructive multi-mode interference, and $690\text{--}2380\,\mu\mathrm{s}$ for $\ket{f1f}$. The fluxonium plasmon has $T_{1,\mathrm{Purcell}}(D\ket{3})=10.8\,\mu\mathrm{s}$. Evaluating dielectric loss with the branch-flux operator $\hat{\Phi}_b$ yields coupler lifetimes (in $\ket{f1f}$, classes A--D) of $64\text{--}76\,\mu\mathrm{s}$ in the single-mode model, an upper bound, and $39\text{--}50\,\mu\mathrm{s}$ in the conservative hybridized model, for $Q_C=3.1\times 10^6$ and $Q_F=5\times 10^5$. A small fraction of coupler decay events also flips an adjacent fluxonium between $\ket{g}$ and $\ket{f}$; the corresponding correlated $X/Y$ channel ($1.7\times 10^{-5}$ per CZ at the baseline) is included in the QEC simulations.
\item \emph{Flux-line decay and pulse sensitivity.} Coupler decay into the flux line depends on how the external flux is allocated between the two junctions~\cite{you2019,riwar2022}. With the irrotational allocation for junction capacitances proportional to the junction areas, the decay vanishes at $\Phi_C=0$ and gives $T_{1,\mathrm{flux}}\approx 1.8\text{--}2.1$~s at a 150~MHz trim (mutual inductance $M=1$~pH); an equal allocation gives $18\text{--}28$~ms. Either value is far above the dielectric lifetime. The large DRAG parameter of the baseline pulses ($|\beta|=36\text{--}60$~ns, peak $|Q/I|=0.93\text{--}2.25$) makes the class-A CZ sensitive to control errors: its coherent infidelity rises from $4.2\times 10^{-5}$ to $1.04\times 10^{-4}$ for a 1\% I/Q amplitude imbalance and to $9.8\times 10^{-5}$ for a $1^\circ$ quadrature skew. This motivates smooth $C^1$ multi-harmonic waveforms that vanish at the endpoints.
\end{itemize}

Table~\ref{tab:v1v2} compares this static reference with the parked architecture of the main text.

\section{Fluxonium and dynamic-parking optimization maps}\label{app:optmaps}
\begin{figure*}[tbp]
\includegraphics[width=\textwidth]{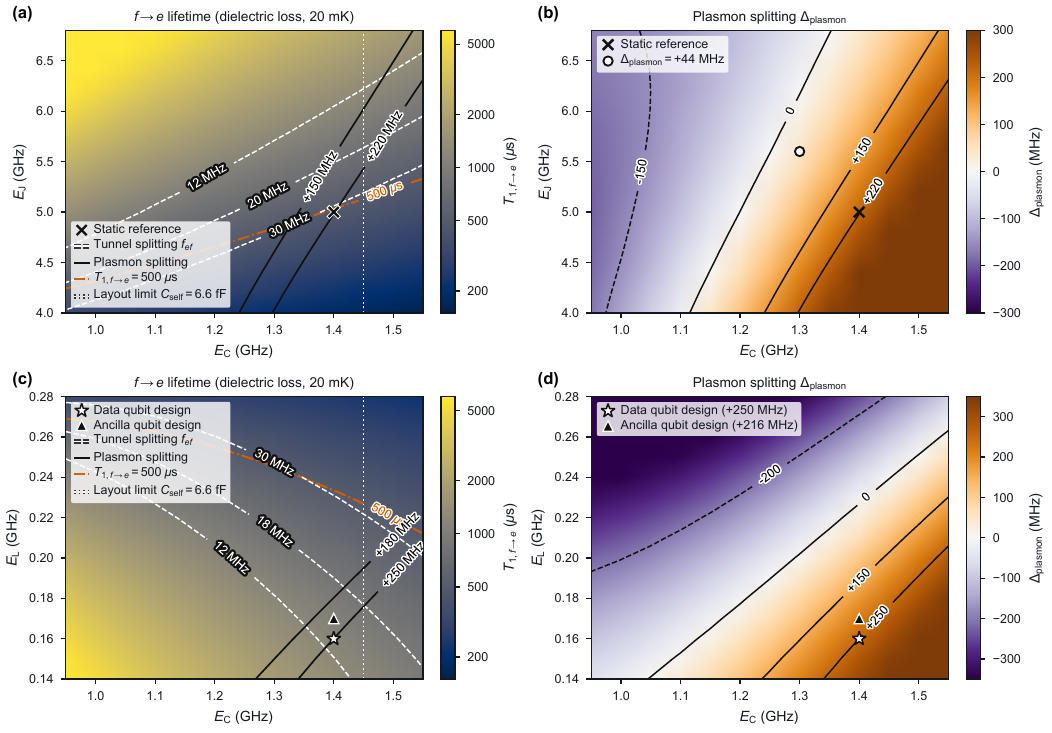}
\caption{Choice of the fluxonium parameters at $\Phi_{\mathrm{ext}}=0$. (a),(b) $(E_J,E_C)$ plane at $E_L=0.19$~GHz: 20~mK $T_{1,f\to e}$ under dielectric scaling (a) and plasmon splitting $\Delta_{\mathrm{plasmon}}=f_{f\to 5}-f_{g\to 3}$ (b). The circle marks $(E_J,E_C)=(5.6,1.30)$~GHz ($\Delta_{\mathrm{plasmon}}=+44$~MHz, near the zero-crossing contour) and the cross the static four-class reference. (c),(d) $(E_L,E_C)$ plane at $E_J=5.60$~GHz: $T_{1,f\to e}$ (c) and $\Delta_{\mathrm{plasmon}}$ (d). Contours show $\Delta_{\mathrm{plasmon}}$, $f_{ef}$, the $500\,\mu\mathrm{s}$ reference lifetime (orange dash-dot), and the $C_{\mathrm{self}}=6.6$~fF layout limit (evaluated at $C_c=1.50$~fF, $C_r=0.80$~fF). White stars and triangles mark the data and ancilla operating points $(E_J,E_C,E_{L,D}/E_{L,A})=(5.60,1.40,0.160/0.170)$~GHz.}\label{fig:opt1}
\end{figure*}

\begin{figure}[tbp]
\includegraphics[width=\columnwidth]{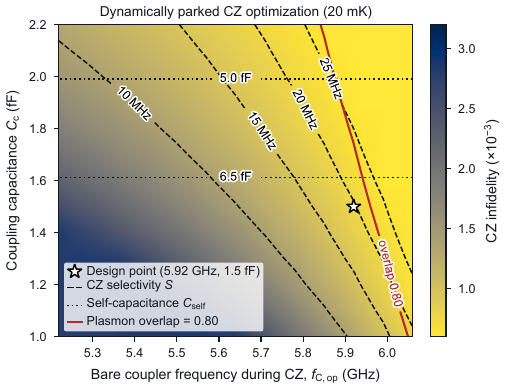}
\caption{CZ error under dynamic coupler parking for the optimized fluxonia $(5.60,1.40,0.160/0.170)$~GHz: estimated 20~mK CZ infidelity (mixed $T_{1,f\to e}$ scaling at $C_r=0.80$~fF) versus coupler capacitance $C_c$ and active operating frequency $f_{C,\mathrm{op}}$ with idle neighbors parked at $4.20$~GHz. Contours mark the selectivity $S=10$--25~MHz (dashed), the 2D self-capacitance $C_{\mathrm{self}}=5.0, 6.5$~fF (dotted), and a plasmon overlap of 0.80 (red). The operating point $(C_c,f_{C,\mathrm{op}})=(1.50\;\text{fF}, 5.920\;\text{GHz})$ (white star) yields $S=19.5$~MHz and $C_{\mathrm{self},A}=6.84$~fF in all four layers.}\label{fig:opt2}
\end{figure}

Figures~\ref{fig:opt1} and~\ref{fig:opt2} collect the two-dimensional design sweeps supporting the fluxonium operating point (Sec.~\ref{sec:fluxonium}) and the dynamically parked coupler parameters (Sec.~\ref{sec:cz}).

\section{Readout resonators and thermal photons}\label{app:resonators}
\begin{figure*}[tbp]
\includegraphics[width=\textwidth]{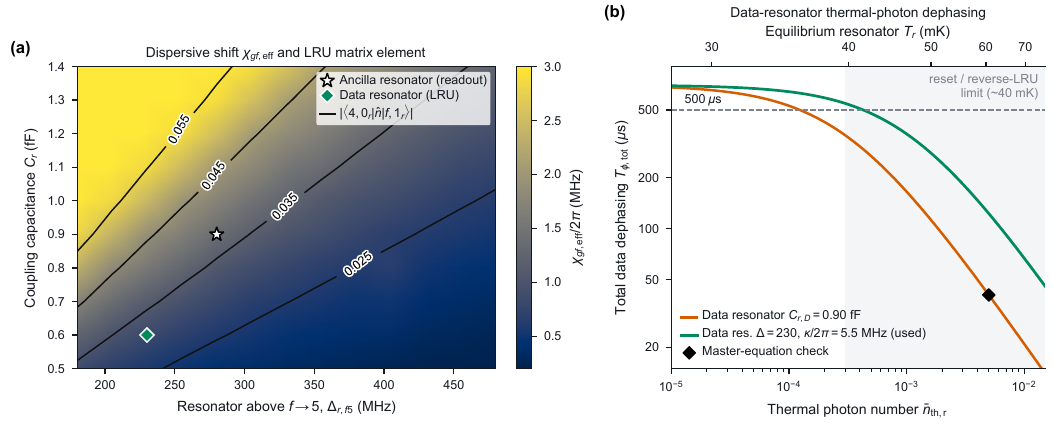}
\caption{Resonator design and data-resonator thermal-photon dephasing. (a) Kerr-compressed dispersive shift $\chi_{gf,\mathrm{eff}}$ (color) and LRU sideband matrix element $|\bra{4,0_r}\hat{n}\ket{f,1_r}|$ (contours) over $(\Delta_{r,f5},C_r)$, marking the ancilla readout resonator (star) and weakly coupled data resonator (diamond). (b) Total data-qubit dephasing time $T_{\phi,\mathrm{tot}}$ versus data-resonator thermal photon number $\bar{n}_{\mathrm{th},r}$ (top axis: equilibrium temperature $T_r$ at $6.700$~GHz) from the Clerk--Utami formula~\cite{clerk2007} (Eq.~\eqref{eq:clerk_utami}), matching a two-mode master-equation check to $0.02\%$ (diamond). Shaded region marks the tighter $\bar{n}_{\mathrm{th},r}\gtrsim 3\times 10^{-4}$ ($\gtrsim 40$~mK) regime set by coupler reset and reverse LRU pumping (Sec.~\ref{sec:qec}).}\label{fig:opt3}
\end{figure*}

Designing the ancilla and data resonators separately gives fast ancilla readout without MIST and data qubits that tolerate thermal photons (Fig.~\ref{fig:opt3}). We swept $(\Delta_{r,f5}, C_r)\in[180,480]\;\text{MHz}\times[0.5,1.4]\;\text{fF}$ using quantum-jump Monte Carlo, including $f\to e$, $e\to g$ and $e\to f$ jumps during integration, Kerr compression of $\chi_{gf}$ and the $28\times 68$ MIST limits (App.~\ref{app:readout}); the $(\kappa/2\pi, C_r)$ optimization at $\tau_{\mathrm{ro}}=800$~ns is shown in Fig.~\ref{fig:ro_codesign}f.

\emph{Ancilla readout.} We place the ancilla resonator at $\Delta_{r,f5,A}=+280$~MHz ($f_{r,A}=6.739$~GHz) with $C_{r,A}=0.90$~fF ($g_r/2\pi=74.2$~MHz) and $\kappa/2\pi=3.5$~MHz behind the shared 100~MHz bandpass Purcell filter centered at 6.720~GHz ($J_{\mathrm{PF},A}/2\pi=10.0$~MHz; $9.35$~MHz if centered directly at $f_{r,A}$). This avoids sharp MIST swaps up to $n=45$ (hybridization begins at $n=11$) and supports $\bar{n}=5.0$ photons (Apps.~\ref{app:mist} and~\ref{app:readout}). With 70~ns active resonator depletion to $\bar{n}<10^{-3}$~\cite{walter2017} ($68.2$~ns simulated), 20~mK quantum-jump Monte Carlo predicts three-state assignment errors of $0.57\%$ ($\eta=0.55$, $\bar{n}=5.0$) and $1.50\%$ ($\eta=0.35$, $\bar{n}=5.5$) at $\tau_{\mathrm{ro}}=800$~ns (and $0.41\%$/$0.87\%$ at $1.00\,\mu\mathrm{s}$; App.~\ref{app:readout}).
The QEC baseline of Sec.~\ref{sec:qec} uses the 1\% three-state readout design target (Sec.~\ref{sec:readout}) at $\tau_{\mathrm{ro}}=800$~ns (results at the 3.7\% assignment error of Ref.~\cite{an2026} appear in Sec.~\ref{sec:readouterr}).

\emph{Weakly coupled data resonators.} Data fluxonia are never measured during the circuit, so coupling them as strongly as the ancillas ($\chi_{gf}/2\pi=1.81$~MHz at $C_{r,D}=0.90$~fF) only exposes them to dephasing by thermal photons in the resonator.
The exact Clerk--Utami rate~\cite{clerk2007,sears2012},
\begin{equation}\label{eq:clerk_utami}
\Gamma_\phi^{\mathrm{th}} = \frac{\kappa}{2}\,\mathrm{Re}\!\left[\sqrt{\left(1 + i\frac{\chi_{gf}}{\kappa}\right)^2 + 4i\frac{\chi_{gf}}{\kappa}\bar{n}_{\mathrm{th},r}} - 1\right],
\end{equation}
agrees with a two-mode master equation to $0.02\%$ at $\bar{n}_{\mathrm{th},r}=5\times 10^{-3}$ ($T_\phi^{\mathrm{th}}=43.23\,\mu\mathrm{s}$ analytic versus $43.22\,\mu\mathrm{s}$ numerical). For $C_{r,D}=0.90$~fF it keeps $T_\phi^{\mathrm{th}}>500\,\mu\mathrm{s}$ only for $\bar{n}_{\mathrm{th},r}<4.33\times 10^{-4}$ ($T_r<41.8$~mK), and the total dephasing time drops to $T_{\phi,\mathrm{tot}}=40.7\,\mu\mathrm{s}$ at $\bar{n}_{\mathrm{th},r}=5\times 10^{-3}$ ($T_r=61$~mK; Fig.~\ref{fig:opt3}b).

Reducing the data coupling to $C_{r,D}=0.60$~fF at $\Delta_{r,f5,D}=+230$~MHz ($f_{r,D}=6.700$~GHz, $\kappa/2\pi=5.5$~MHz) lowers $\chi_{gf}/2\pi$ to $1.104$~MHz. Because $\Gamma_\phi^{\mathrm{th}}\propto \chi_{gf}^2/(\kappa^2+\chi_{gf}^2)$, the tolerable thermal photon number rises by $3.4\times$ relative to $C_{r,D}=0.90$~fF: $T_\phi^{\mathrm{th}}$ stays above $500\,\mu\mathrm{s}$ up to $\bar{n}_{\mathrm{th},r}=1.49\times 10^{-3}$ ($T_r=49.4$~mK) and above 1~ms up to $\bar{n}_{\mathrm{th},r}=7.47\times 10^{-4}$ ($T_r=44.7$~mK). The weaker coupling also adds $0.30$~fF of data self-capacitance ($C_{\mathrm{self},D}=7.14$~fF), while the 420~ns two-drive LRU returns $98.8\%$ of $\ket{e}$ (Sec.~\ref{sec:lru}).

\section{2D capacitance matrix and loaded charging energy}\label{app:cap}
In a surface-code lattice of degree 4, each fluxonium island connects to four transmon couplers ($C_c$), one readout resonator ($C_{r,D}$ or $C_{r,A}$) and ground ($C_{\mathrm{self},F}$); each coupler connects to two fluxonia ($C_c$) and ground ($C_{\mathrm{self},C}$). Inverting the six-node periodic Maxwell capacitance matrix $\mathbf{C}$, with diagonal entries $C_{F,\Sigma}=C_{\mathrm{self},F}+4C_c+C_r+4C_{\mathrm{FF}}$ and $C_{C,\Sigma}=C_{\mathrm{self},C}+2C_c$, gives the loaded charging energy $E_{C,F}=K_C(\mathbf{C}^{-1})_{FF}$ and the couplings $J_{ij}=8K_C(\mathbf{C}^{-1})_{ij}$ (Eq.~\eqref{eq:Jij}), where $K_C=e^2/2h=19.37$~GHz$\cdot$fF so that $K_C/E_{C,F}=13.84$~fF differs slightly from $C_{F,\Sigma}$ through the off-diagonal loading. Setting $C_{\mathrm{FF}}=0$ and matching the loaded $E_{C,F}=1.40$~GHz at $C_c=1.50$~fF gives $C_{\mathrm{self},A}=6.844$~fF ($C_{r,A}=0.90$~fF; $+41\%$ over the static-reference value of $4.845$~fF at $C_c=2.0$~fF and $C_r=0.8$~fF) and $C_{\mathrm{self},D}=7.144$~fF ($C_{r,D}=0.60$~fF, $+47\%$). Even without direct capacitance between coupler pads, the matrix inversion creates a second-order coupling $J_{C1,C2}\propto C_c^2/(C_{F,\Sigma}C_{C,\Sigma}^2)$ through each shared fluxonium node ($7.1$~MHz in the baseline, $4.0$~MHz in the parked design), which we keep in all five-mode spectator models.

\section{Kraus operators and summary of the parity-protected LRU}\label{app:kraus}
Consider a data fluxonium in a code state $\rho = \sum_{a,b\in\{g,f\}} \rho_{ab}\ket{a}\bra{b}$ that undergoes $f\to e$ decay with probability $p$ during a QEC cycle, followed by ideal restoration $\ket{e}\to\ket{f}$ (no $\ket{e}\to\ket{g}$ branching and no disturbance of the code space). The two Kraus operators on $\{\ket{g},\ket{f}\}$ are $K_0=\ket{g}\bra{g}+\sqrt{1-p}\,\ket{f}\bra{f}$ and $K_1=\sqrt{p}\,\ket{f}\bra{f}$, with $K_0^\dagger K_0 + K_1^\dagger K_1 = I$. The resulting density matrix is
\begin{equation}
\mathcal{E}(\rho) = K_0\rho K_0^\dagger + K_1\rho K_1^\dagger = \begin{pmatrix} \rho_{gg} & \sqrt{1-p}\,\rho_{gf} \\ \sqrt{1-p}\,\rho_{fg} & \rho_{ff} \end{pmatrix}.
\end{equation}
Comparison with a Pauli-$Z$ dephasing channel $(1-p_Z)\rho + p_Z Z\rho Z$, whose off-diagonal elements scale as $(1-2p_Z)$, gives Eq.~\eqref{eq:lru_pauli}: $p_X=p_Y=0$ and $p_Z=(1-\sqrt{1-p})/2=p/4+p^2/16+\cdots$. A finite residual non-computational probability $1-R_{\mathrm{LRU}}$ and $e\to g$ branching ($0.05\%$ in Table~\ref{tab:lru}) add $p_X\approx p_Y\approx p\cdot P(e\to g)/4\approx 1.1\times 10^{-4}p$ (the twirl of $\sqrt{p\,P(e\to g)}\,\ket{g}\bra{f}$), so the $Z/X$ noise bias of the thermal leakage channel is about $1100$. Composing an $f\to e$ jump with the full simulated LRU confirms this (App.~\ref{app:timedomain}): $p_Z=0.247p$--$0.261p$, $p_X+p_Y=2.25\times 10^{-4}p$, and the shortfall from $(1-\sqrt{1-p})/2$ equals the leakage that is not removed within the cycle. Table~\ref{tab:lru} compares the optimized two-drive LRU directly against the static-reference three-tone LRU.

\begin{table}[tbp]
\caption{Data LRU at 20~mK: the sequential three-tone LRU of the static reference and the two-drive LRU of the dynamically parked design, simulated with the same model. $^{a}$Dephasing bound alone; coupler reset and reverse LRU pumping require $\bar{n}_{\mathrm{th},r}\lesssim 3\times 10^{-4}$ ($\lesssim 40$~mK; Sec.~\ref{sec:qec}).}\label{tab:lru}
\begin{ruledtabular}
\footnotesize
\begin{tabular}{@{}p{3.15cm}p{2.25cm}p{2.55cm}@{}}
Quantity & Static reference & This design \\
\hline
Data resonator ($C_{r,D}, f_{r,D}$) & 0.80~fF, 6.30~GHz & 0.60~fF, 6.700~GHz \\
Thermal limit ($T_\phi^{\mathrm{th}}>500\,\mu\mathrm{s}$ only$^{a}$) & $\bar{n}_{\mathrm{th},r}<6.5\times 10^{-4}$ ($41.2$~mK) & $\bar{n}_{\mathrm{th},r}<1.49\times 10^{-3}$ ($49.4$~mK) \\
Drives, LRU time & pump + 3 tones, 550~ns & pump + $\ket{e}$ tone, 420~ns \\
$P(e\to f)$, $P(e\to g)$, not returned & 91.1\%, 0.15\%, 8.7\% & 98.8\%, 0.05\%, 1.2\% \\
$\ket{3}$ / $\ket{5}$ return to $\{g,f\}$ & 94.4\% / 74.1\% & 7.5\% / 18.5\% (not driven) \\
Code-space infidelity, LRU / idle & $(0.64 / 0.90)\times 10^{-3}$ & $(0.47 / 0.67)\times 10^{-3}$ \\
Difference, LRU $-$ idle & $-2.63\times 10^{-4}$ & $-2.04\times 10^{-4}$ \\
Effective Pauli channel & \multicolumn{2}{c}{Pure $Z$: $p_Z=p_{f\to e}/4$, $p_X\approx p_Y\approx 0$} \\
Neighbor-coupler crosstalk & $<10^{-6}$ & $\ll 10^{-6}$ \\
\end{tabular}
\end{ruledtabular}
\end{table}

\section{Time-domain verification of the gates and of leakage handling}\label{app:timedomain}
\begin{figure*}[tbp]
\includegraphics[width=\textwidth]{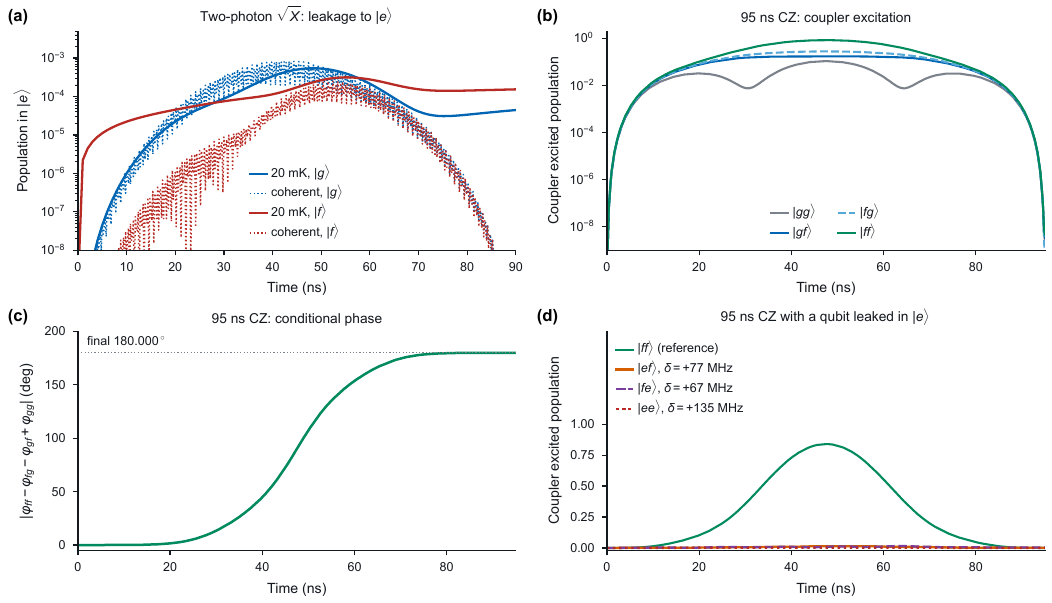}
\caption{Time-domain gate verification at 20~mK with the optimized pulses (LRU dynamics appear in Fig.~\ref{fig:lru}b,c). (a) 90~ns two-photon $\sqrt{X}$ gate on the data fluxonium (ten levels, lab frame, no RWA): population in $\ket{e}$ for inputs $\ket{g}$ and $\ket{f}$, coherent (dotted) and with thermal $f\leftrightarrow e$ transitions (solid). (b),(c) 95~ns parked CZ gate (133 dressed states): coupler excited population for the four computational inputs (b) and accumulated conditional phase (c). (d) Coupler population under the same CZ pulse when the data or ancilla qubit is leaked in $\ket{e}$, with detuning $\delta$ from the CZ drive.}\label{fig:timedomain}
\end{figure*}

Figure~\ref{fig:timedomain} resolves the state dynamics inside each optimized operation, corroborating the process-tomography summaries of the main text and illustrating how a qubit leaked into $\ket{e}$ behaves under the CZ pulse and LRU.

\emph{Single-qubit gate.} In a ten-level lab-frame simulation without the RWA, the 90~ns two-photon $\sqrt{X}$ gate takes $\ket{g}$ to $P_f=0.5000$ and rotates the $g$--$f$ Bloch vector smoothly from the pole to the equator. The drive populates $\ket{e}$ virtually during the pulse (up to $8\times 10^{-4}$), but this population returns at the end, where the coherent leakage is at most $1.7\times 10^{-5}$ (input $\ket{f}$). With thermal $f\leftrightarrow e$ transitions at 20~mK, the population left in $\ket{e}$ after the gate is $4.5\times 10^{-5}$ for input $\ket{g}$ and $1.5\times 10^{-4}$ for input $\ket{f}$ (Fig.~\ref{fig:timedomain}a), consistent with $T_{1,f\to e}$ and with the leakage in Table~\ref{tab:inputs}.

\emph{CZ gate.} In the three-mode cell (133 dressed states below 20.5~GHz, lab-frame interaction picture), the coupler population for $\ket{ff}$ completes a round trip with a maximum of 0.84 and returns below $10^{-8}$. The off-resonant drive also excites the coupler transiently for $\ket{gg}$, $\ket{gf}$ and $\ket{fg}$ (up to 0.28), and this population also returns below $10^{-8}$ (Fig.~\ref{fig:timedomain}b). The conditional phase $\varphi_{ff}-\varphi_{fg}-\varphi_{gf}+\varphi_{gg}$ accumulates smoothly to $180.000^\circ$ (Fig.~\ref{fig:timedomain}c).

\emph{CZ with a leaked qubit.} When the data or the ancilla is in $\ket{e}$, the coupler line is shifted by $+42$ to $+135$~MHz from the drive ($+77$, $+67$ and $+135$~MHz for $\ket{ef}$, $\ket{fe}$ and $\ket{ee}$). The pulse then leaves the pair almost untouched: the coupler population peaks below 3.6\%, the return probability is at least 98.4\%, and the residual coupler excitation after the gate is at most $1.59\times 10^{-2}$ (for $\ket{ge}$; $1.27\times 10^{-2}$ for $\ket{eg}$, $1.4\times 10^{-3}$ for $\ket{ef}$, and $4.0\times 10^{-3}$ for $\ket{fe}$; Fig.~\ref{fig:timedomain}d). The partner of a leaked qubit therefore receives a spurious phase of 26--$33^\circ$ instead of $\pi$, so the check no longer measures the leaked data qubit; the circuit-level model represents this by randomizing the affected checks (Sec.~\ref{sec:qec}). The small coupler excitation left behind is removed by the coupler reset of the same cycle. Weighting it by the probability that a qubit is leaked when a CZ starts (about $3\times 10^{-3}$ for a data qubit and $7\times 10^{-4}$ for an ancilla, which is reset every cycle) adds about $2.8\times 10^{-5}$ to the residual coupler excitation per gate. This is below $p_c=10^{-4}$, which changes $\Lambda_{\mathrm{fit}}$ by less than its statistical error (Table~\ref{tab:qec_sweeps}), so it is not included separately in the circuit-level model.

\emph{LRU and $f\to e$ restoration.} Starting from $\ket{e,0_r}$, population transfers through $\ket{4,0_r}$ and $\ket{f,1_r}$ into $\ket{f,0_r}$ within $\sim 250$~ns, reaching $98.8\%$ in $\ket{f,0_r}$ at 420~ns with $0.51\%$ remaining in $\ket{e}$ and $0.05\%$ in $\ket{g}$ (Fig.~\ref{fig:lru}b). Composing an $f\to e$ jump of probability $p$ with the full simulated LRU channel and twirling over the code space gives $p_Z=0.247p$--$0.261p$ across $p=0.01$--$0.2$, $p_X+p_Y=2.25\times 10^{-4}p$, and residual leakage $0.0056p$ (Fig.~\ref{fig:lru}c): the $1.2\%$ unremoved fraction accounts for the small shortfall below the ideal $(1-\sqrt{1-p})/2$, yielding a leakage-channel $Z/X$ bias of $\approx 1100$.

\section{Crosstalk between simultaneous CZ gates}\label{app:xtalk}
We use the three-mode cell of App.~\ref{app:timedomain} (133 dressed states below 20.5~GHz, lab frame, no RWA) with the FAST DRAG CZ pulse of Sec.~\ref{sec:czpulse} and add, through the same coupler drive operator, a copy of the same pulse scaled by $\varepsilon$ at carrier $f_d+\delta$ and relative phase $\phi$. The extra error is the population error $1-\overline{|U_{kk}|^2}$ over the four computational inputs (leakage, coupler residual and population transfer), which no phase calibration removes; deterministic single-qubit and conditional phases, which a simultaneous calibration absorbs, are excluded. The baseline without crosstalk is $8.2\times 10^{-8}$ (population error; cf.\ $8.2\times 10^{-8}$ average gate infidelity in Sec.~\ref{sec:czpulse}), and halving the time step changes the crosstalk error by less than $10^{-4}$ relative.

\begin{figure*}[tbp]
\includegraphics[width=\textwidth]{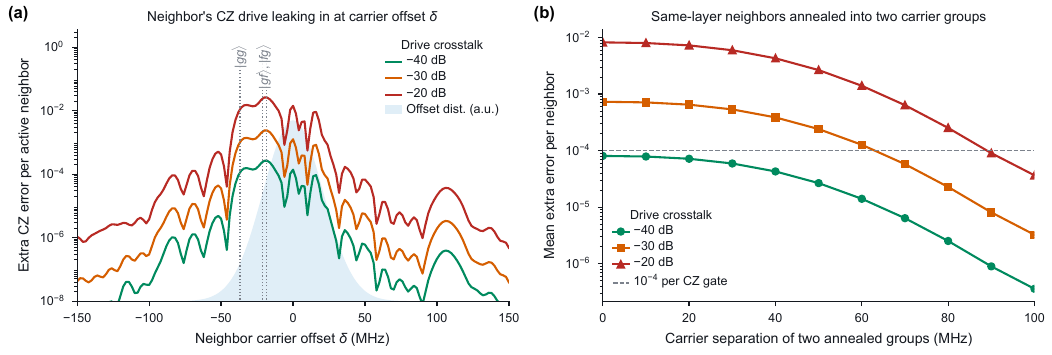}
\caption{Microwave crosstalk between simultaneous CZ gates at 20~mK. (a) Extra population error of a CZ gate when an attenuated copy of a neighbor's pulse (amplitude ratio $-40$, $-30$ and $-20$~dB, $\phi=0$) arrives at carrier offset $\delta$; dotted lines mark the coupler lines conditioned on $\ket{gg}$ and on $\ket{gf}$, $\ket{fg}$, and the shaded curve is the distribution of $\delta$ for annealed couplers ($\sigma=14.8$~MHz per carrier). (b) Mean extra error per neighbor when same-layer nearest neighbors are annealed into two carrier groups separated by the given amount; the dashed line marks $10^{-4}$.}\label{fig:xtalk}
\end{figure*}

We sweep $\delta$ from $-150$ to $+150$~MHz in 2~MHz steps for $\varepsilon=0.01$, 0.03 and 0.1 (Fig.~\ref{fig:xtalk}a). The response peaks where the neighbor carrier meets a coupler line conditioned on another computational state ($\ket{gg}$, $\ket{gf}$, $\ket{fg}$ at $-37$, $-21$ and $-18$~MHz); at $\delta=0$ the copy adds to the gate's own drive and over-rotates the $\ket{ff}$ transition, an error that depends on $\phi$. Carriers above $f_d^{(i)}$ are harmless because the coupler lines of the leaked states, which lie above, are never populated.

Averaging over $\delta\sim\mathcal{N}(0,\sqrt{2}\,\sigma)$ with $\sigma=14.8$~MHz gives the mean extra error per neighbor quoted in Sec.~\ref{sec:czrobust} ($8.1\times 10^{-5}$, $7.3\times 10^{-4}$ and $8.2\times 10^{-3}$ for $\varepsilon=0.01$, 0.03 and 0.1; $\sigma=20.3$~MHz changes these by about 10\%). Splitting same-layer neighbors into two annealed carrier groups separated by $\Delta_g$ moves $\delta$ to $\pm\Delta_g$ and lowers the mean error steeply above $\Delta_g\approx 50$~MHz (Fig.~\ref{fig:xtalk}b).

\section{Parametric coupler reset}\label{app:reset}
We model the data fluxonium (six levels), the coupler (five levels, in the charge basis with $n_{\mathrm{cut}}=25$) and the data resonator (four photons) with the capacitance-matrix couplings of the CZ cell, plus an optional direct coupler--resonator capacitance $C_{CR}$. The asymmetric SQUID enters with its exact flux dependence, $H_C(\Phi)=4E_C\hat{n}^2-E_{J,\max}[\cos(\pi\Phi)\cos\hat{\varphi}+d\sin(\pi\Phi)\sin\hat{\varphi}]$, and the flux is modulated as $\Phi(t)=\Phi_{\mathrm{park}}+\delta\Phi\,s(t)\cos(2\pi f_{\mathrm{mod}}t)$ with 15~ns $\sin^2$ ramps $s(t)$. We integrate the Schr\"odinger equation in the lab frame without the rotating-wave approximation (dressed basis below 19~GHz, interaction picture, fourth-order Runge--Kutta, $dt=2$~ps). Resonator decay ($\kappa/2\pi=3.5$~MHz) and parked-coupler decay ($T_1=45\,\mu\mathrm{s}$) enter as a non-Hermitian term, which in the one-excitation sector gives the remaining coupler excitation exactly. The modulation amplitude is set by the first-sideband Floquet swap rate (Bessel expansion of the flux modulation, including the static shift from the time-averaged flux) at $g_{\mathrm{sw}}\approx\kappa/4$, and the single tone sits between the $\ket{g}$ and $\ket{f}$ sidebands (2.7~MHz apart) at the frequency that minimizes the larger of the two residuals at 360~ns.

\begin{figure*}[t]
\includegraphics[width=\textwidth]{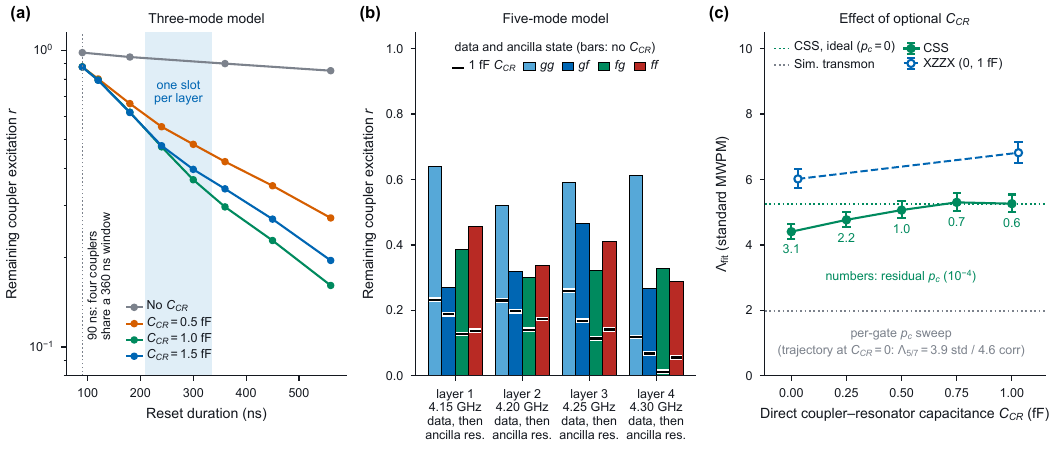}
\caption{Parametric coupler reset at 20~mK. (a) Three-mode model (data fluxonium, coupler at 4.20~GHz, data resonator): remaining coupler excitation $r$ (larger of the values for data in $\ket{g}$ and $\ket{f}$) versus reset duration without direct coupler--resonator capacitance (best amplitude, $0.03\,\Phi_0$) and with $C_{CR}=0.5$, 1.0 and 1.5~fF (swap rate $\approx\kappa/4$). (b) Five-mode model with the ancilla and both resonators: remaining excitation for each (data, ancilla) state and layer without $C_{CR}$ (bars; all four layers L1--L4 through the data and then the ancilla resonator; one calibrated tone per 209~ns slot, 360~ns for L4 into the data resonator) and with $C_{CR}=1.0$~fF to both resonators (white-haloed ticks; both resonators for every layer). (c) $\Lambda_{\mathrm{fit}}$ (95\% confidence intervals) with the resulting steady-state $p_c$ versus $C_{CR}$ (best schedule per layer, per-gate $p_c$ model of Sec.~\ref{sec:qec}; the full Markov-chain trajectory at $C_{CR}=0$ gives $\Lambda_{5/7}=\LamResetFiveSeven$): CSS (filled circles) and XZZX (open circles); dashed, ideal reset ($p_c=0$); dotted, transmon benchmark.}\label{fig:reset}
\end{figure*}

\emph{Three-mode model (data fluxonium, coupler, data resonator).} Without $C_{CR}$ the coupler couples to the resonator only virtually through the fluxonium, and the swap rate is only $0.33$--$0.46$~MHz at $\delta\Phi=0.03\,\Phi_0$. Larger amplitudes shift the sideband and, near $\delta\Phi=0.045\,\Phi_0$, bring $3f_{\mathrm{mod}}$ onto the coupler $0\to 2$ transition, which excites up to $68\%$ of the coupler from $\ket{g,0_C,0_r}$. With $C_{CR}=1.0$~fF the same swap rate needs only $0.020\,\Phi_0$ (Fig.~\ref{fig:reset}a). This model omits the ancilla and therefore the dependence of the coupler frequency on the ancilla state.

\emph{Five-mode model.} The model used for all quoted reset results adds the ancilla fluxonium (six levels) and the ancilla resonator (three photon states) and keeps the same capacitance network, with an optional direct capacitance $C_{CR}$ between the coupler and each resonator (levels $(6,4,6,3,3)$ for data, coupler, ancilla and the two resonators; dressed basis below 18.5~GHz, lab frame, interaction-picture RK4 with $dt=2$~ps). The energy cutoff must include the states with one coupler and one resonator excitation on top of $\ket{ff}$ near 17.3~GHz: a cutoff at 16.5~GHz removes them and moves the $\ket{ff}$ sideband by a spurious 8--15~MHz, whereas raising the cutoff to 20.5~GHz or the level numbers to $(8,5,8,3,3)$ changes every sideband by less than 0.2~MHz, and a second-order (ac Stark) calculation of the sideband shifts reproduces the time-domain resonances within 1~MHz.

Each reset slot is calibrated at its own parking point, as it would be in an experiment: the modulation amplitude is set by the first-sideband Floquet rate averaged over the four computational states, $\overline{g}_{\mathrm{sw}}=\kappa/4$ (capped at $0.05\,\Phi_0$), and the tone frequency by a 150~ns time-domain scan from $-4$ to $+6$~MHz around the first-order sideband, choosing the tone that minimizes $q_0r_{\max}+c$, where $r_{\max}$ is the remaining excitation of the slowest of the four states and $c$ the excitation the tone creates. Two tones on one resonator do not help: their sidebands lie within $1/T$ of each other and act as a single tone of larger amplitude.

Each coupler is reset once per cycle in slots of total length $T$, which leave a fraction $r$ (the product of the two slots when a layer uses both resonators), and decays while parked during the rest of the cycle, $x=\exp[-(T_{\mathrm{cycle}}-T)/T_{1,C}^{\mathrm{park}}]$. With $q_0=3.49\times 10^{-4}$ added per CZ and the excitation $c$ that the modulation itself creates, the steady-state residual excitation at the next CZ is $p_c=x(q_0r+c)/(1-rx)$, averaged over the four layers and the four computational states.

For each layer we use whichever of one or two slots gives the lower $p_c$; every combination fits one cycle without two resets on the same resonator at once. At $f_{r,D}=6.700$~GHz and $\kappa_D/2\pi=5.5$~MHz, all four layers (L1--L4) achieve a lower $p_c$ with the interleaved two-resonator schedule even at $C_{CR}=0$ (creating at most $1.0\times 10^{-4}$ excitation on the data port), as well as for $C_{CR}\ge 0.50$~fF.

\emph{Errors caused by an excited coupler.} When a coupler is in $\ket{1}$, its transition frequency depends on the state of its two fluxonia: relative to $\ket{gg}$ it is higher by 2.7, 3.1 and 5.8~MHz for (data, ancilla) $=\ket{gf}$, $\ket{fg}$ and $\ket{ff}$ at the parking points (three-mode dressed spectrum), completing a full $\ket{ff}$ phase turn in about 170~ns. During its own CZ gate, a lab-frame simulation started from $\ket{1}$ returns the coupler to $\ket{1}$ with probability $\ge 0.9999$ for all four states; including the two flux ramps, the Pauli-twirled error is $Z$-type ($ZI$, $IZ$, or $ZZ$) with total probability 0.87 (stable within 0.002 across 20.5--30~GHz cutoffs).

In the parked slots the error is also purely $Z$-type (0.69--0.96, depending on slot and layer), and in the Hadamard slots the same phases act during the 90~ns pulse and add $X$ and $Y$ errors on the driven fluxonium. Each slot is twirled separately and sampled as a Markov chain over the nine slots of a cycle, reproducing the recursion $p_c$ above. The matching decoder uses the same slot-averaged error rates without their correlation; shot-to-shot changes of the reset efficiency with the two-qubit state and effects of an excited coupler on neighboring CZ gates are not included.

Without $C_{CR}$ the coupler loses energy into the resonators only through the fluxonium, a path already contained in the dressed coupler lifetimes used here. A direct capacitance of 1~fF to both resonators would limit it, without Purcell filters, to 0.4--0.6~ms when parked and 0.13--0.27~ms at the CZ point, which the shared 100~MHz bandpass Purcell filter ($24.1$~dB suppression at 5.92~GHz) pushes into the tens-of-milliseconds range.

\emph{Staggered parking.} The four couplers of a fluxonium share it as a coupling element. In a model of one data fluxonium with its four couplers (capacitances as above, eight fluxonium and three coupler levels each), projecting the dressed spectrum onto the single-coupler-excitation manifold gives a direct plus fluxonium-mediated exchange of $\gParkMHz$~MHz between parked couplers when the fluxonium is in $\ket{g}$ and 0.2~MHz when it is in $\ket{f}$. If all couplers are parked at one frequency, an excitation in one coupler therefore moves to its neighbors within about 50~ns (up to 25\% to each). Parking the couplers of L1--L4 at 4.15, 4.20, 4.25 and 4.30~GHz limits the largest coherent transfer within 2~$\mu$s to $\PtransferStag\%$ (0.4\% for 100~MHz spacing), and the 12~ns flux ramps from every parking point keep a round-trip infidelity below $1.8\times 10^{-11}$.

\section{Pedersen fidelity, Lindblad rates, and CZ error accounting}\label{app:open}
For a unitary or completely positive trace-preserving map $\mathcal{E}$ acting on a $d$-dimensional computational subspace ($d=4$ for CZ, $d=2$ for the single-qubit LRU) inside a larger Hilbert space, the average gate fidelity including leakage follows the Pedersen formula~\cite{nielsen2002,pedersen2007},
\begin{equation}
F_{\mathrm{avg}} = \frac{1}{d(d+1)} \Big[\Tr(M^\dagger M) + \left|\Tr(U_{\mathrm{ideal}}^\dagger M)\right|^2\Big],
\end{equation}
for coherent evolution ($M=P_c U P_c$). For open-system evolution we reconstruct the process from 16 (CZ) or 4 (LRU) input operators. To avoid unphysical upward jumps as $T\to 0$ in strongly hybridized circuits, all dielectric and Purcell jump operators are transformed into the dressed eigenbasis $\{\ket{\tilde{\alpha}}\}$~\cite{beaudoin2011}, with rates $\Gamma_{\tilde{\alpha}\to\tilde{\beta}} = |\bra{\tilde{\beta}}\hat{O}\ket{\tilde{\alpha}}|^2 S_O(\omega_{\tilde{\alpha}\tilde{\beta}})$ that satisfy $S_O(+\omega)/S_O(-\omega)=\exp(\hbar\omega/k_{\mathrm{B}}T)$ at $T=20$~mK. 

The coherent CZ simulations integrate the Schr\"odinger equation with a fourth-order Runge--Kutta method. The coherent error of the FAST DRAG pulse is $8.9\times 10^{-8}$ with all dressed states below 20.5~GHz and $8.4\times 10^{-8}$ below 25.5~GHz ($dt=1$~ps; $8.2\times 10^{-8}$ and $7.7\times 10^{-8}$ at $dt=4$~ps), converged to within 0.3\% between $dt=2$ and 1~ps. A cutoff of 14.5~GHz omits $\ket{f2f}$ and overestimates the coherent error 60-fold. The master-equation gate results use an absolute tolerance of $10^{-12}$, a relative tolerance of $10^{-10}$ and a maximum step of 0.05~ns. Table~\ref{tab:czbudget} partitions the resulting 95~ns hybridized CZ channel into mutually exclusive components and lists the corresponding circuit-level representations.

\begin{table}[tbp]
\caption{Accounting of the 95~ns CZ channel (hybridized loss model, 20~mK, $Q_C=3.1\times 10^6$). Each row is a disjoint component of the simulated process; the final column lists the circuit-level channel representing it. Average infidelity $=\tfrac45 p_{\mathrm{Pauli}}+p_{\mathrm{leak}}=8.26\times 10^{-4}$. $^{a}$Retained in explicit trajectory simulations as a conservative upper bound on the in-gate dephasing of the excitation-creating gate (Sec.~\ref{sec:qec}).}\label{tab:czbudget}
\begin{ruledtabular}
\footnotesize
\begin{tabular}{@{}p{2.9cm}p{1.35cm}p{3.6cm}@{}}
Component & Prob. & Circuit-level representation \\
\hline
In-subspace $Z$-type ($IZ$, $ZI$, $ZZ$) & $3.70\times 10^{-4}$ & Two-qubit Pauli channel \\
In-subspace $X/Y$ (coupler decay flips $g\leftrightarrow f$) & $1.8\times 10^{-5}$ & Two-qubit Pauli channel \\
Coupler left excited & $3.49\times 10^{-4}$ & Added as $IZ$, $ZI$, $ZZ$ (total Pauli $7.37\times 10^{-4}$)$^{a}$ \\
Thermal $f\to e$ during gate & $1.67\times 10^{-4}$ & Per-slot thermal leakage ($2.6\times 10^{-4}$ per pair and 119~ns layer) \\
Coherent leakage of pulse & $<10^{-7}$ & Gate leakage allowance ($1.5\times 10^{-5}$ per qubit) \\
\hline
Total average infidelity & $8.26\times 10^{-4}$ & $\tfrac45(3.88\times 10^{-4}) + 5.15\times 10^{-4}$ \\
\end{tabular}
\end{ruledtabular}
\end{table}

\section{Branch analysis of measurement-induced state transitions}\label{app:mist}
\begin{figure*}[tbp]
\includegraphics[width=\textwidth]{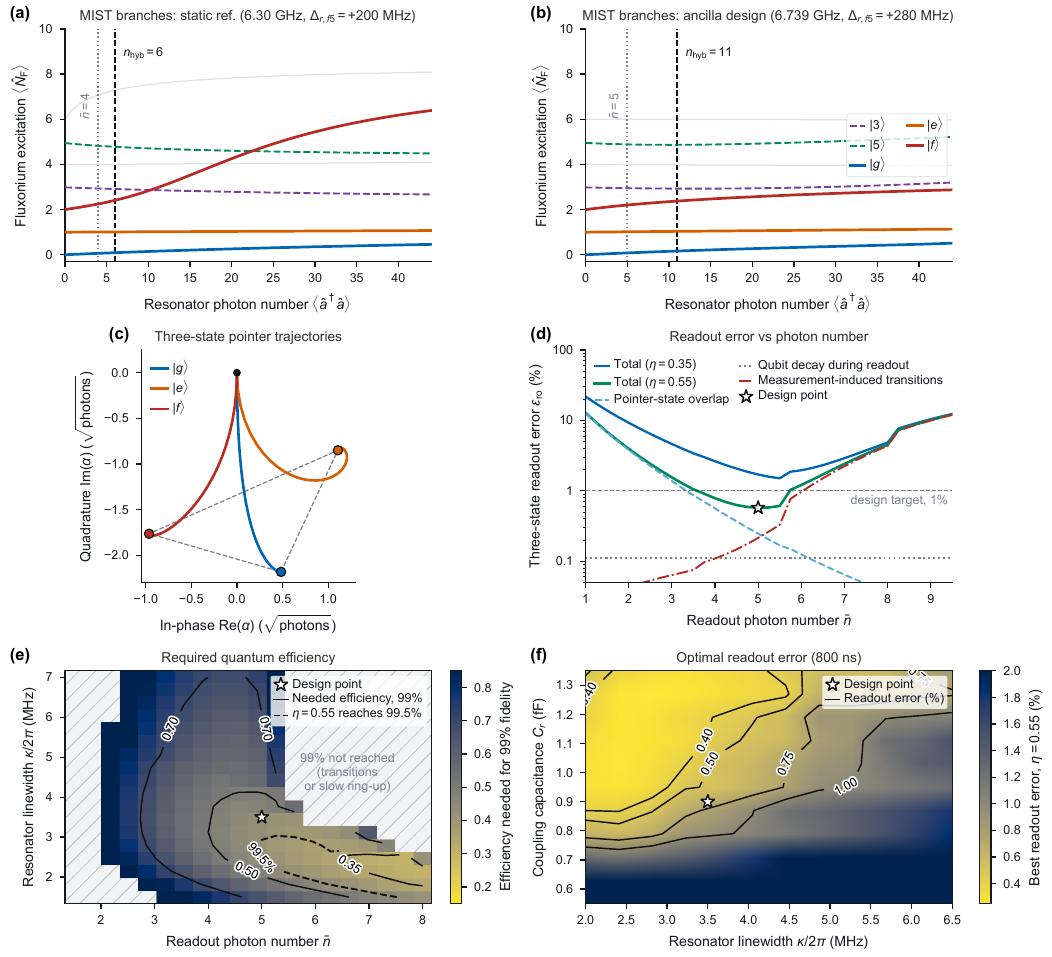}
\caption{MIST branch analysis and ancilla readout co-design. (a),(b) Non-RWA mean fluxonium excitation $\langle\hat{N}_{\mathrm{F}}\rangle$ versus resonator photon number $\langle\hat{a}^\dagger\hat{a}\rangle$ ($28\times 68$ basis, 26 tracked branches~\cite{dumas2024}) for the static-reference $6.30$~GHz resonator ($\Delta_{r,f5}=+200$~MHz, $n_{\mathrm{hyb}}=6$; (a)) and the optimized $6.739$~GHz ancilla resonator ($+280$~MHz, $n_{\mathrm{hyb}}=11$; (b)); dotted and dashed lines mark $\bar{n}$ and $n_{\mathrm{hyb}}$ ($|\langle\hat{N}_F\rangle-2|>0.35$). (c) IQ pointer-state trajectories $\alpha_q(t)$ for $\ket{g}$, $\ket{e}$, and $\ket{f}$ at the $6.739$~GHz ancilla resonator ($C_{r,A}=0.90$~fF, $g_r/2\pi=74.2$~MHz, $\kappa/2\pi=3.5$~MHz, $\bar{n}=5.0$, $\tau_{\mathrm{ro}}=800$~ns). (d) Three-state readout error $\epsilon_{\mathrm{ro}}$ versus $\bar{n}$ at $\eta=0.35$ and $\eta=0.55$, decomposed into pointer-state overlap, qubit decay, and MIST; star marks the design point. (e) Quantum efficiency $\eta_{\mathrm{req}}$ required for 99.0\% fidelity (color and solid contours) and 99.5\% contour at $\eta=0.55$ (dashed) in $800$~ns over $(\bar{n},\kappa/2\pi)$. (f) Optimal $\epsilon_{\mathrm{ro}}$ ($\eta=0.55$, $\tau_{\mathrm{ro}}=800$~ns) over $(\kappa/2\pi,C_r)$ with operating point $(3.5\;\text{MHz}, 0.90\;\text{fF})$ (star).}\label{fig:ro_codesign}
\end{figure*}

To quantify readout ionization~\cite{sank2016,shillito2022,cohen2023,khezri2023} and Kerr compression beyond the two-level estimate $n_{\mathrm{crit}}=\Delta^2/(4g^2)$, we diagonalized the full two-mode fluxonium--resonator Hamiltonian without the RWA in a $28\times 68$ basis ($1904\times 1904$; $24\times 26$ for the 2D sweeps),
\begin{equation}
\hat{H}_{\mathrm{FR}} = \hat{H}_F + f_r\hat{a}^\dagger\hat{a} + i\,J n_{\mathrm{zpf}}\,\hat{n}_F(\hat{a}^\dagger - \hat{a}),
\end{equation}
with $J=8K_C(\mathbf{C}^{-1})_{Fr}$ and the loaded $E_{C,F}=1.40$~GHz enforced exactly. Following Dumas \emph{et al.}~\cite{dumas2024}, we tracked 26 adiabatic branches starting from $\ket{\widetilde{q_0,0}}$ up to $n=45$ photons, using a non-colliding Hungarian assignment that maximizes the photon-raising overlap,
\begin{equation}
k_{n+1} = \arg\max_j \left|\bra{\psi_j}\hat{a}^\dagger\ket{\psi_{k_n}}\right|^2,
\end{equation}
and plotted the mean fluxonium excitation $\langle\hat{N}_F\rangle$ versus photon number $\langle\hat{a}^\dagger\hat{a}\rangle$ (Fig.~\ref{fig:ro_codesign}a,b). Three regimes appear. (i) For the static-reference $6.30$~GHz resonator, $\ket{f}$ lies close in modular energy to $\ket{5}$ ($\Delta_{r,f5}=+200$~MHz); strong plasmon hybridization sets in at $n_{\mathrm{hyb}}=6$ ($|\langle\hat{N}_F\rangle-2|>0.35$, $P(n\ge 6|\bar{n}=4)=21.5\%$), and the branch climbs through $\ket{3}$ and $\ket{5}$ to $\langle\hat{N}_F\rangle=6.4$ (Fig.~\ref{fig:ro_codesign}a). (ii) For the optimized $6.739$~GHz ancilla resonator, the branches stay separated up to $n=45$ without a sharp ionization swap, shifting hybridization onset to $n_{\mathrm{hyb}}=11$ (Fig.~\ref{fig:ro_codesign}b). (iii) The unmeasured $6.700$~GHz data resonator ($C_{r,D}=0.60$~fF) likewise shows no branch transition up to $n=45$.

\section{Readout error from the branch analysis}\label{app:readout}
To connect the branch analysis of App.~\ref{app:mist} to the readout hardware ($g_r$, $\kappa$, $\bar{n}$, $\tau_{\mathrm{ro}}$, Purcell-filter coupling $J_{\mathrm{PF}}$ and required quantum efficiency $\eta_{\mathrm{req}}$), we integrated photon-number-dependent pointer-state trajectories $\alpha_q(t)$ with $\chi_q(n) = [E_{q,n+1}-E_{q,n}] - f_r$ and evaluated the matched-filter signal-to-noise ratio $\mathrm{SNR}_{ij}^2 = 2\eta\kappa\int_0^{\tau_{\mathrm{ro}}}|\alpha_i(t)-\alpha_j(t)|^2\,dt$~\cite{gambetta2007,walter2017,gusenkova2021} together with 20~mK quantum-jump and MIST errors~\cite{dumas2024} (Fig.~\ref{fig:ro_codesign}c--f). Because ancilla readout accounts for $65\%$ of the ancilla per-cycle physical error probability (Sec.~\ref{sec:budget}), we optimize $\Delta_{r,f5}$, $\kappa$, and $\bar{n}$ so three-state readout stays at or below the $1\%$ target under realistic measurement-chain quantum efficiencies without reaching MIST onset. All QEC baseline simulations in Sec.~\ref{sec:qec} adopt this $1\%$ target (results at the $3.7\%$ mean error of Ref.~\cite{an2026} appear in Sec.~\ref{sec:readouterr}).

At the ancilla operating point ($C_{r,A}=0.90$~fF, $g_r/2\pi=74.2$~MHz, $f_{r,A}=6.739$~GHz, $\kappa/2\pi=3.5$~MHz behind the shared 100~MHz bandpass Purcell filter~\cite{jeffrey2014,sete2015} centered at 6.720~GHz with $J_{\mathrm{PF},A}/2\pi=10.0$~MHz; $9.35$~MHz for a filter centered directly at $f_{r,A}$), $\bar{n}=5.0$ photons balances IQ separation against $f\to e$ and $e\to g$ jumps and MIST, giving 99.0\% fidelity at $\eta_{\mathrm{req}}=0.43$ and 99.5\% at $\eta_{\mathrm{req}}=0.59$ in $\tau_{\mathrm{ro}}=800$~ns ($0.57\%$ error at $\eta=0.55$; at $\eta=0.35$ the optimum moves to $\bar{n}=5.5$ with $1.50\%$ error, while extending $\tau_{\mathrm{ro}}$ to $1.00\,\mu\mathrm{s}$ reaches $0.41\%$ at $\eta=0.55, \bar{n}=4.5$ and $0.87\%$ at $\eta=0.35, \bar{n}=5.5$). While $\chi_{gf}$, $\kappa$, and $\bar{n}$ set the separation integral $I_{ij}=\kappa\int|\alpha_i-\alpha_j|^2\,dt$, the efficiency $\eta$ is set by the output chain:
\begin{equation}
\eta \approx \eta_{\mathrm{amp,lim}}\,\eta_{\mathrm{loss}}\left(1 + n_{\mathrm{amp,ex}} + \frac{n_{\mathrm{HEMT}}}{G_{\mathrm{amp}}}\right)^{-1}.
\end{equation}
For a broadband phase-preserving traveling-wave parametric amplifier (TWPA), amplifying both quadratures caps the quantum limit at $\eta_{\mathrm{amp,lim}}=0.5$. Combined with $1.5$--$3.0$~dB of passive insertion loss between chip and TWPA ($\eta_{\mathrm{loss}}\approx 0.50$--$0.71$), internal TWPA loss and excess added noise ($n_{\mathrm{amp,ex}}$), and the following HEMT noise ($n_{\mathrm{HEMT}}/G_{\mathrm{amp}}$, which stays small for $G_{\mathrm{amp}}\approx 18$--$20$~dB but grows near gain-ripple dips), multiplexed TWPA chains typically reach $\eta\approx 0.20$--$0.35$ in the phase-sensitive convention used here. For comparison, converting literature values to this convention gives $\eta=0.66$ for a single-qubit phase-sensitive parametric amplifier~\cite{walter2017}, $\eta\approx 0.35$ for a near-quantum-limited Josephson TWPA chain (reported as $70\%$ relative to the phase-preserving limit~\cite{macklin2015}), and $\eta\approx 0.21$--$0.26$ (mean $0.245$, reported as $42$--$52\%$) in a multiplexed TWPA readout~\cite{heinsoo2018}.

\section{Compiled QEC cycle, timing, and noise-model inputs}\label{app:cycle}
For the compiled circuit of Fig.~\ref{fig:qeccirc} (Sec.~\ref{sec:qec}), Table~\ref{tab:timing} gives the complete slot-by-slot timing including concurrent parametric coupler resets and the 420~ns data LRU; and Table~\ref{tab:inputs} compares every simulated 20~mK parameter with the value used in the circuit-level baseline (Sec.~\ref{sec:qec}).

\begin{table}[tbp]
\caption{QEC cycle timing ($\eta=0.55$; for $\eta=0.35$ readout extends to 1000~ns, $T_{\mathrm{cycle}}=1996$~ns) for native-CZ rotated CSS and XZZX surface codes with circuit distance $d$. $^{a}$In CSS, half of the data qubits rotate in the same slots. $^{b}$L3 and L4 ancilla-resonator reset slots execute at the start of the next cycle.}\label{tab:timing}
\begin{ruledtabular}
\footnotesize
\begin{tabular}{@{}p{2.95cm}ccp{2.1cm}@{}}
Operation & Dur.\ (ns) & Interval (ns) & Concurrent reset/LRU \\
\hline
Ancilla $H$ (pre-L1)$^{a}$ & 90 & 0--90 & L3 (anc. res.)$^{b}$ \\
CZ layer 1 & 119 & 90--209 & L3 (anc. res.)$^{b}$ \\
Data $H$ (L1--L2) & 90 & 209--299 & L1 (data), L4 (anc.)$^{b}$ \\
CZ layer 2 & 119 & 299--418 & L1 (data), L4 (anc.)$^{b}$ \\
CZ layer 3 & 119 & 418--537 & L2 (data), L1 (anc.) \\
Data $H$ (L3--L4) & 90 & 537--627 & L2 (data), L1 (anc.) \\
CZ layer 4 & 119 & 627--746 & L3 (data), L2 (anc.) \\
Ancilla $H$ (post-L4)$^{a}$ & 90 & 746--836 & L3 (data), L2 (anc.) \\
Ancilla readout (3-state) & 800 & 836--1636 & L4 (data, 836--1196); LRU (1376--1636) \\
Resonator depletion & 70 & 1636--1706 & Data LRU \\
Cond.\ ancilla reset & 90 & 1706--1796 & Data LRU \\
\hline
Total $T_{\mathrm{cycle}}$ & 1796 & 0--1796 & -- \\
\end{tabular}
\end{ruledtabular}
\end{table}

\begin{table*}[tbp]
\caption{Error inputs of the circuit-level simulations: values simulated in this work at 20~mK and the values used in the F--T--F baseline. Gate errors are per gate and per qubit unless stated; $D/A$ = data/ancilla. Where a measured value exists~\cite{an2026}, the QEC simulations use it instead of the simulated one.}\label{tab:inputs}
\begin{ruledtabular}
\footnotesize
\begin{tabular}{@{}p{3.0cm}p{5.1cm}p{4.8cm}p{2.9cm}@{}}
Input & Simulated here (20~mK) & Used in QEC & Origin of QEC value \\
\hline
Two-photon gate (90~ns) & Pauli $0.86/0.88\times 10^{-4}$, leakage $1.15/1.06\times 10^{-4}$ ($D/A$) & Pauli $4.2\times 10^{-4}$, leakage $2.2\times 10^{-4}$ & Measured~\cite{an2026} (Pauli: $\tfrac32\times$ average infidelity) \\
CZ gate (95~ns) & $0.83\times 10^{-3}$ (hybridized), $0.71\times 10^{-3}$ (single-mode) average infidelity & Hybridized-model Pauli channel incl.\ coupler residual, total $0.74\times 10^{-3}$; thermal leakage per slot; $1.5\times 10^{-5}$ gate-leakage allowance per qubit & Simulated (Table~\ref{tab:czbudget}, App.~\ref{app:open}); allowance $>100\times$ the simulated coherent leakage \\
Three-state ancilla readout (800~ns) & $0.57\%$ ($\eta=0.55$), $1.50\%$ ($\eta=0.35$) & $1.0\%$; also 3.7\% & Design target; 3.7\% measured~\cite{an2026} \\
Conditional ancilla reset (90~ns) & $1.85\times 10^{-4}$ ($\ket{f}\to\ket{g}$), $5.73\times 10^{-4}$ ($\ket{e}\to\ket{g}$) & $5.73\times 10^{-4}$ (worst case) & Simulated \\
Data LRU, $\ket{e}\to\ket{f}$ & $98.8\%$ (two drives, 420~ns); 0.865 for leakage created during readout & 0.988 per cycle; 0.865 during readout & Simulated \\
$T_{1,f\to e}$ & $1138/680\,\mu$s (dielectric/mixed scaling) & $456\,\mu$s & Within measured range~\cite{an2026} \\
$T_{1,e\to g}$, $T_{1,f\to g}$ & -- & $250\,\mu$s, 5~ms & Measured~\cite{an2026} \\
Pure dephasing $T_{\phi}$ & $700\,\mu$s (gate simulations) & $470\,\mu$s, no echo & Measured Ramsey $T_{2R}$~\cite{an2026} minus $f\to e$, $f\to g$ decay ($\approx 625\,\mu$s) \\
Residual coupler excitation $p_c$ & $\pcReset$ (five-mode reset, no $C_{CR}$; $\pcResetWorst$ for the slowest state); $(3\text{--}5)\times 10^{-5}$ thermal floor & 0 (swept to $10^{-3}$; simulated values in separate rows) & Simulated / error budget \\
Coupler/circuit assumptions & \multicolumn{3}{p{13.4cm}@{}}{See Table~\ref{tab:devparams}: $Q_C=3.1\times 10^6$, $Q_F=5\times 10^5$, $T_{\phi,C}=100\,\mu\mathrm{s}$, $A_\Phi=2\,\mu\Phi_0/\sqrt{\mathrm{Hz}}$, $C_{\mathrm{FF}}\le 0.03$~fF, $M_{CF}/M_{CC}\lesssim 3\times 10^{-4}$} \\
\end{tabular}
\end{ruledtabular}
\end{table*}

\onecolumngrid
\section{Extended QEC sweeps, decoder benchmarks, and half-flux comparison}\label{app:qecsweeps}
This appendix collects the complete circuit-level tables accompanying Secs.~\ref{sec:qec} and~\ref{sec:discussion}: extended parameter sweeps including $C_{CR}=1$~fF and matched CZ swaps (Table~\ref{tab:qec_sweeps}), paired zero-hardware decoder benchmarks on identical shots (Table~\ref{tab:decoders}), and the matched cross-comparison with the half-flux-biased proposal of Ref.~\cite{nguyen2022} (Table~\ref{tab:blueprint}).

\begin{table}[!htbp]
\caption{Extended circuit-level surface-code parameter sweeps and ablations at $d=3,5,7$ ($R=d$, averaged over $X$ and $Z$ bases). Columns match Table~\ref{tab:qec}; uncertainties are 95\% confidence intervals from weighted log-linear fits to $\epsilon_L(d)$. $p_{\mathrm{CZ}}$ reports average infidelity ($\tfrac45 p_{\mathrm{Pauli}}+p_{\mathrm{leak}}$) except where marked $^{a}$.}\label{tab:qec_sweeps}
\begin{ruledtabular}
\scriptsize
\renewcommand{\arraystretch}{0.83}
\begin{tabular}{@{}lcccccccc@{}}
Scenario & Code & $T_{1,C}$ ($\mu$s) & $p_{\mathrm{CZ}}$ ($10^{-3}$) & $p_c$ & $\epsilon_7$ (/cycle) & $\Lambda_{3/5}$ & $\Lambda_{5/7}$ & $\Lambda_{\mathrm{fit}}$ [95\% CI] \\
\hline
\input{qec_sweeps_table}
\end{tabular}
\end{ruledtabular}
\footnotetext[1]{Total Pauli probability of the CZ channel (depolarizing for the transmon); the fluxonium baseline channel has $0.74\times 10^{-3}$ total Pauli weight.}
\footnotetext[2]{Median per-coupler CZ infidelity; individual fluxonia and couplers draw lognormal rate multipliers (median 1) across four independent chips per scenario (Sec.~\ref{sec:disc_bench}).}
\footnotetext[3]{Evaluated with round-end check-basis skipped-CZ errors (within $\sim 6$--$14\%$ conservative offset on simulated-reset $\epsilon_7$).}
\end{table}

\begin{table}[!htbp]
\caption{Paired zero-hardware decoder comparison at $d=3,5,7$ ($R=d$, averaged over $X$ and $Z$ bases, identical shots per column). Each cell lists $\epsilon_7$ (ratio to MWPM on the same shots) above $\Lambda_{5/7}$ (with $\Lambda_{\mathrm{fit}}$ over $d=3$--7 in parentheses for the $p_c=0$ columns, matching Fig.~\ref{fig:qec}a). \emph{Corr.\ MWPM}: PyMatching~2.4 correlated matching (\texttt{enable\_correlations=True}). \emph{Burst-corr.}: correlated MWPM with exact round-to-round excited-coupler correlations from an 8-state Markov propagation. \emph{Anc.\ flag (ideal / 1\% noisy)}: per-shot dynamic reweighting of the flagged ancilla's time-like edge using the existing three-state readout ($p_{\mathrm{fn}}=1\%$, $p_{\mathrm{fp}}=0.5\%$, Bayes posterior $0.19$). \emph{Data-leak (local)}: two-pass softening of neighbor time-like edges when $\ge 2$ checks around a data qubit both show $(D_r,D_{r+1})=(1,1)$ (posterior $\ge 0.45$).}\label{tab:decoders}
\begin{ruledtabular}
\footnotesize
\setlength{\tabcolsep}{4.5pt}
\begin{tabular}{@{}lccccc@{}}
Decoder & Ideal ($p_c=0$), CSS & Ideal ($p_c=0$), XZZX & Sim.\ reset, CSS & Sim.\ reset, XZZX & No reset, CSS \\
\hline
\noalign{\vskip 2pt}
\shortstack[l]{MWPM\\[-0.5pt](baseline)} & \shortstack{$1.99\times10^{-5}$\\[-0.5pt]5.85 (5.33)} & \shortstack{$8.43\times10^{-6}$\\[-0.5pt]7.58 (6.77)} & \shortstack{$6.33\times10^{-5}$\\[-0.5pt]3.91} & \shortstack{$3.84\times10^{-5}$\\[-0.5pt]4.31} & \shortstack{$3.53\times10^{-3}$\\[-0.5pt]1.51} \\[6pt]
\shortstack[l]{Corr.\\[-0.5pt]MWPM} & \shortstack{$1.35\times10^{-5}$ (0.68$\times$)\\[-0.5pt]7.26 (5.99)} & \shortstack{$5.64\times10^{-6}$ (0.67$\times$)\\[-0.5pt]8.60 (8.53)} & \shortstack{$4.72\times10^{-5}$ (0.74$\times$)\\[-0.5pt]4.62} & \shortstack{$2.72\times10^{-5}$ (0.71$\times$)\\[-0.5pt]5.02} & \shortstack{$3.42\times10^{-3}$ (0.97$\times$)\\[-0.5pt]1.55} \\[6pt]
\shortstack[l]{Burst-corr.\\[-0.5pt]MWPM} & \shortstack{--\\[-0.5pt]--} & \shortstack{--\\[-0.5pt]--} & \shortstack{$4.89\times10^{-5}$ (0.77$\times$)\\[-0.5pt]4.47} & \shortstack{$2.78\times10^{-5}$ (0.72$\times$)\\[-0.5pt]5.02} & \shortstack{$3.41\times10^{-3}$ (0.96$\times$)\\[-0.5pt]1.55} \\[6pt]
\shortstack[l]{Anc.\ flag\\[-0.5pt](ideal)} & \shortstack{$1.93\times10^{-5}$ (0.97$\times$)\\[-0.5pt]5.85} & \shortstack{$8.14\times10^{-6}$ (0.97$\times$)\\[-0.5pt]7.77} & \shortstack{$6.25\times10^{-5}$ (0.99$\times$)\\[-0.5pt]3.95} & \shortstack{$3.77\times10^{-5}$ (0.98$\times$)\\[-0.5pt]4.30} & \shortstack{$3.48\times10^{-3}$ (0.99$\times$)\\[-0.5pt]1.51} \\[6pt]
\shortstack[l]{Anc.\ flag\\[-0.5pt](1\% noisy)} & \shortstack{$1.95\times10^{-5}$ (0.98$\times$)\\[-0.5pt]5.78} & \shortstack{$8.29\times10^{-6}$ (0.98$\times$)\\[-0.5pt]7.64} & \shortstack{$6.36\times10^{-5}$ (1.00$\times$)\\[-0.5pt]3.88} & \shortstack{$3.82\times10^{-5}$ (0.99$\times$)\\[-0.5pt]4.24} & \shortstack{$3.47\times10^{-3}$ (0.98$\times$)\\[-0.5pt]1.53} \\[6pt]
\shortstack[l]{Data-leak\\[-0.5pt](local)} & \shortstack{$2.65\times10^{-5}$ (1.33$\times$)\\[-0.5pt]4.98} & \shortstack{$1.09\times10^{-5}$ (1.30$\times$)\\[-0.5pt]6.48} & \shortstack{$7.71\times10^{-5}$ (1.22$\times$)\\[-0.5pt]3.64} & \shortstack{$4.58\times10^{-5}$ (1.19$\times$)\\[-0.5pt]4.01} & \shortstack{$3.68\times10^{-3}$ (1.04$\times$)\\[-0.5pt]1.46} \\[6pt]
\shortstack[l]{Combined\\[-0.5pt](1\% flag)} & \shortstack{$2.64\times10^{-5}$ (1.32$\times$)\\[-0.5pt]4.87} & \shortstack{$1.09\times10^{-5}$ (1.30$\times$)\\[-0.5pt]6.44} & \shortstack{$7.74\times10^{-5}$ (1.22$\times$)\\[-0.5pt]3.62} & \shortstack{$4.55\times10^{-5}$ (1.19$\times$)\\[-0.5pt]3.93} & \shortstack{$3.62\times10^{-3}$ (1.03$\times$)\\[-0.5pt]1.48} \\[2pt]
\end{tabular}
\end{ruledtabular}
\end{table}

\begin{table}[!htbp]
\caption{Matched cross-comparison at $d=11$ with the half-flux-biased fluxonium proposal of Ref.~\cite{nguyen2022}, extrapolated from $d=3,5,7$ weighted log-linear fits (at least 150 failures per case). ``Final data RO'' indicates whether a $1\%$ readout error is applied to the final transversal data measurement ($1\%$ matches Fig.~11 of Ref.~\cite{nguyen2022}; $0$ matches Table~\ref{tab:qec}). Here $\Lambda$ is fitted to the cumulative $d$-round error $p_L(d)$ when final data RO is $1\%$ (so the time-independent boundary error does not inflate the ratio) and to the per-cycle error $\epsilon_L(d)$ when final data RO is $0$; $p_L(11)$ and $\epsilon_{11}$ denote the extrapolated 11-round cumulative and per-cycle logical errors, respectively. Unrotated and rotated $d=11$ XZZX patches contain 441 and 241 qubits, respectively.}\label{tab:blueprint}
\begin{ruledtabular}
\footnotesize
\begin{tabular}{@{}lccccc@{}}
Scenario & Code & Final data RO & $\Lambda$ & $p_L(11)$ & $\epsilon_{11}$ (/cycle) \\
\hline
\input{blueprint_table}
\end{tabular}
\end{ruledtabular}
\footnotetext[1]{Applied with the per-gate depolarizing $p_c$ model (Sec.~\ref{sec:qec}), which is optimistic relative to explicit coupler trajectories.}
\end{table}

\clearpage
\twocolumngrid
\bibliography{manuscript}
\end{document}

%% file: numbers.tex
\newcommand{\LamCSS}{5.33}
\newcommand{\LamCSSci}{[4.87, 5.84]}

\newcommand{\LamXZZX}{6.77}
\newcommand{\LamXZZXci}{[6.18, 7.41]}

\newcommand{\LamCSSThreeFive}{5.06}
\newcommand{\LamCSSFiveSeven}{5.85}
\newcommand{\epsCSS}{1.99\times 10^{-5}}
\newcommand{\epsXZZX}{8.4\times 10^{-6}}
\newcommand{\LamTransmon}{1.99}
\newcommand{\epsTransmon}{1.17\times 10^{-3}}

\newcommand{\pCZ}{8.3\times 10^{-4}}

\newcommand{\epsReset}{6.3\times 10^{-5}}
\newcommand{\LamResetFiveSeven}{3.9}
\newcommand{\LamResetThreeFive}{14}
\newcommand{\epsResetXZZX}{3.8\times 10^{-5}}
\newcommand{\LamResetXZZXFiveSeven}{4.3}

\newcommand{\epsNoReset}{3.5\times 10^{-3}}
\newcommand{\LamNoResetFiveSeven}{1.5}

\newcommand{\epsResetEnd}{4.1\times 10^{-5}}

\newcommand{\epsResetCCR}{4.5\times 10^{-5}}

\newcommand{\epsResetCCRXZZX}{2.9\times 10^{-5}}

\newcommand{\epsResetNine}{1.5\times 10^{-5}}
\newcommand{\LamResetSevenNine}{4.2 [3.6, 5.1]}
\newcommand{\ResetVsIdeal}{3.2}
\newcommand{\ResetVsTransmon}{19}
\newcommand{\NoResetFold}{56}
\newcommand{\NoResetVsTransmon}{3.0}

\newcommand{\pcNoReset}{8.6\times 10^{-3}}
\newcommand{\epsResetGate}{3.6\times 10^{-5}}
\newcommand{\epsNoResetGate}{7.0\times 10^{-3}}
\newcommand{\GateModelLow}{1.6}
\newcommand{\pcReset}{3.1\times 10^{-4}}
\newcommand{\pcResetWorst}{5.9\times 10^{-4}}
\newcommand{\pcResetCCR}{6.1\times 10^{-5}}

\newcommand{\LamLRUthree}{5.51}

\newcommand{\JCRMHz}{5.2}
\newcommand{\JCRAMHz}{5.4}
\newcommand{\gParkMHz}{3.4}
\newcommand{\PtransferStag}{1.6}
\newcommand{\budgetDephasingCSS}{60}

\newcommand{\budgetCzCSS}{66}

\newcommand{\budgetLeakageCSS}{80}

\newcommand{\budgetLamLeakageCSS}{8.04}
\newcommand{\budgetLeakageXZZX}{83}

\newcommand{\budgetLamLeakageXZZX}{10.74}
\newcommand{\budgetReadoutCSS}{65}

\newcommand{\budgetOneqCSS}{73}

\newcommand{\budgetResetCSS}{19}

\newcommand{\budgetFgCSS}{24}

\newcommand{\LamTphiA}{3.15}
\newcommand{\LamTphiB}{4.22}
\newcommand{\LamTphiC}{4.93}
\newcommand{\LamTphiD}{5.67}
\newcommand{\LamTphiE}{5.87}

\newcommand{\epsXZZXone}{8.4\times 10^{-6}}
\newcommand{\epsPerUs}{1.1\times 10^{-5}}
\newcommand{\epsPerUsTransmon}{1.1\times 10^{-3}}
\newcommand{\perTimeRatio}{100}
\newcommand{\LamScaleTwo}{2.52}
\newcommand{\LamScaleThree}{1.61}
\newcommand{\LamScaleFour}{1.24}
\newcommand{\LamScaleSix}{0.88}
\newcommand{\LamPcLow}{4.98}
\newcommand{\LamPcHighCSS}{3.47}
\newcommand{\LamPcHighXZZX}{4.03}
\newcommand{\PcHighFold}{3.9}
\newcommand{\LamTOneCShort}{4.52}
\newcommand{\epsTOneCShort}{5.3\times 10^{-5}}
\newcommand{\LamTeffTwenty}{4.31}

\newcommand{\LamTeffThirty}{3.63}
\newcommand{\LamTqThirty}{3.29}
\newcommand{\epsTeffThirty}{1.1\times 10^{-4}}
\newcommand{\pcTeffThirty}{3.6\times 10^{-4}}
\newcommand{\LamTeffForty}{2.60}
\newcommand{\LamTqForty}{3.43}
\newcommand{\epsTeffForty}{3.4\times 10^{-4}}
\newcommand{\pcTeffForty}{8.4\times 10^{-4}}
\newcommand{\LamTeffFifty}{1.40}
\newcommand{\LamTqFifty}{3.37}
\newcommand{\epsTeffFifty}{3.0\times 10^{-3}}
\newcommand{\pcTeffFifty}{2.5\times 10^{-3}}
\newcommand{\LamTeffSixty}{0.99}
\newcommand{\LamTqSixty}{3.14}

\newcommand{\LamTeffEighty}{0.65}
\newcommand{\LamTqEighty}{2.96}

\newcommand{\revLeakFifty}{2.0\times 10^{-3}}
\newcommand{\revZFifty}{2.6\times 10^{-3}}
\newcommand{\revLeakSixty}{5.6\times 10^{-3}}
\newcommand{\revZSixty}{7.6\times 10^{-3}}
\newcommand{\revLeakEighty}{2.0\times 10^{-2}}
\newcommand{\revZEighty}{2.8\times 10^{-2}}
\newcommand{\TeffEpsTransmon}{46}
\newcommand{\ScaleThreshold}{5.2}
\newcommand{\CorrGainCSS}{12}
\newcommand{\CorrGainXZZX}{26}
\newcommand{\CorrGainTransmon}{34}
\newcommand{\TfeAOverTransmon}{1.7}

\newcommand{\LamTransmonFiveSeven}{2.01}
\newcommand{\TeffTransmon}{44}
\newcommand{\TeffThreshold}{60}
\newcommand{\LamFiftyNoPc}{2.15}
\newcommand{\epsFiftyNoPc}{6.6\times 10^{-4}}
\newcommand{\LamFiftyNoRev}{1.85}
\newcommand{\epsFiftyNoRev}{1.4\times 10^{-3}}
\newcommand{\LamFiftyNoBoth}{3.27}
\newcommand{\epsFiftyNoBoth}{2.2\times 10^{-4}}
\newcommand{\LamFiftyNoResDeph}{1.60}
\newcommand{\epsFiftyNoResDeph}{2.2\times 10^{-3}}
\newcommand{\LamRoMeasCSS}{3.42}
\newcommand{\epsRoMeasCSS}{4.8\times 10^{-5}}
\newcommand{\LamRoMeasResetCSS}{3.2}
\newcommand{\epsRoMeasResetCSS}{9.6\times 10^{-5}}
\newcommand{\LamRoLowCSS}{8.21}
\newcommand{\WrongResetFoldCSS}{1.5}
\newcommand{\LamRoMeasXZZX}{4.41}
\newcommand{\epsRoMeasXZZX}{2.2\times 10^{-5}}
\newcommand{\LamRoMeasResetXZZX}{4.0}
\newcommand{\epsRoMeasResetXZZX}{5.2\times 10^{-5}}
\newcommand{\LamRoLowXZZX}{9.63}
\newcommand{\WrongResetFoldXZZX}{1.6}
\newcommand{\RoMeasVsTransmon}{6.3}
\newcommand{\epsMemX}{3.7\times 10^{-5}}
\newcommand{\epsMemZ}{2.7\times 10^{-6}}
\newcommand{\epsResetMemX}{1.0\times 10^{-4}}
\newcommand{\epsResetMemZ}{2.5\times 10^{-5}}
\newcommand{\epsNoLRUThreeA}{7.9\times 10^{-4}}

\newcommand{\epsNoLRUThreeC}{2.6\times 10^{-3}}

\newcommand{\epsNoLRUThreeD}{3.4\times 10^{-3}}
\newcommand{\epsWithLRUThreeD}{9.4\times 10^{-4}}
\newcommand{\epsNoLRUFiveA}{2.0\times 10^{-4}}

\newcommand{\epsNoLRUFiveC}{6.0\times 10^{-4}}
\newcommand{\epsWithLRUFiveC}{1.1\times 10^{-4}}
\newcommand{\epsNoLRUSevenA}{6.5\times 10^{-5}}

\newcommand{\epsNoLRUSevenB}{3.5\times 10^{-4}}

\newcommand{\LamCorrCSS}{5.99}
\newcommand{\LamCorrXZZX}{8.53}
\newcommand{\epsCorrTransmon}{6.1\times 10^{-4}}
\newcommand{\LamCorrTransmon}{2.67}
\newcommand{\LamCorrFluxCZthree}{4.08}
\newcommand{\LamCorrTransmonCZflux}{4.68}
\newcommand{\LamHerald}{5.69}
\newcommand{\HeraldPct}{36}
\newcommand{\LamXtalkForty}{4.53}
\newcommand{\LamXtalkThirty}{2.16}
\newcommand{\LamTfeA}{3.32}
\newcommand{\LamTfeB}{4.17}
\newcommand{\LamTfeC}{4.85}
\newcommand{\LamTfeD}{5.17}
\newcommand{\LamFluxCZthreeVal}{3.45}
\newcommand{\LamTransmonCZfluxVal}{3.28}
\newcommand{\EqualCzFactor}{1.7}
\newcommand{\HeadlineFactor}{2.6}
\newcommand{\CzSharePct}{43}
\newcommand{\EqualCzFactorCorr}{1.5}
\newcommand{\HeadlineFactorCorr}{2.4}
\newcommand{\LamVarA}{5.25}
\newcommand{\LamVarAlo}{5.0}
\newcommand{\LamVarAhi}{5.7}
\newcommand{\LamVarB}{5.08}
\newcommand{\LamVarBlo}{4.7}
\newcommand{\LamVarBhi}{6.1}
\newcommand{\LamVarC}{5.06}
\newcommand{\LamVarClo}{4.4}
\newcommand{\LamVarChi}{5.6}
\newcommand{\LamVarD}{4.82}
\newcommand{\LamVarDlo}{4.2}
\newcommand{\LamVarDhi}{5.5}
\newcommand{\VarEpsRisePct}{2}
\newcommand{\VarMinOverTransmon}{2.1}
\newcommand{\epsNine}{4.5\times 10^{-6}}
\newcommand{\epsNinePred}{3.7\times 10^{-6}}

\newcommand{\LamSevenNine}{4.4}
\newcommand{\LamSevenNineci}{[3.6, 5.4]}
\newcommand{\ResEpsBase}{9.1\times 10^{-7}}
\newcommand{\ResEpsTransmon}{6.0\times 10^{-7}}
\newcommand{\ResPerSecBase}{0.50}
\newcommand{\ResPerSecTransmon}{0.55}
\newcommand{\ResDBase}{11}
\newcommand{\ResElBase}{681}
\newcommand{\ResLinesBase}{1121}
\newcommand{\ResDTransmon}{29}
\newcommand{\ResElTransmon}{4929}
\newcommand{\ResLinesTransmon}{6610}
\newcommand{\ResDTransmonCZ}{17}
\newcommand{\ResElRatio}{7.2}
\newcommand{\ResElRatioCZ}{2.4}
\newcommand{\ResDTransmonCorr}{21}
\newcommand{\ResElTransmonCorr}{2561}

\newcommand{\ResDResetA}{15}
\newcommand{\ResElResetA}{1289}

\newcommand{\ResDResetB}{13}
\newcommand{\ResElResetB}{961}
\newcommand{\ResLinesResetB}{1585}
\newcommand{\ResDIdealXZZXCorr}{9}
\newcommand{\ResElIdealXZZXCorr}{449}

\newcommand{\ResDSimXZZXCorr}{11}
\newcommand{\ResElSimXZZXCorr}{681}

\newcommand{\ResDSimCSSCorr}{13}
\newcommand{\ResElSimCSSCorr}{961}

\newcommand{\ResRatioResetA}{3.8}
\newcommand{\ResRatioResetB}{5.1}
\newcommand{\NoLRUCSSFold}{3.6}
\newcommand{\NoLRUXZZXFold}{5.3}
\newcommand{\LRUDepolCSSFold}{1.4}
\newcommand{\LRUDepolXZZXFold}{2.1}
\newcommand{\LRUDepolXZZXCorrFold}{1.8}
\newcommand{\LamNoLRUCSSFiveSeven}{2.84}
\newcommand{\LamNoLRUXZZXFiveSeven}{3.11}
\newcommand{\LamLRUDepolCSS}{5.30}
\newcommand{\LamLRUDepolXZZX}{6.35}
\newcommand{\LamLRUDepolXZZXCorr}{7.84}
\newcommand{\LamEtaLowXZZX}{5.76}
\newcommand{\epsEtaLowXZZX}{2.7\times 10^{-5}}
\newcommand{\epsNineXZZXCorr}{6.5\times 10^{-7}}
\newcommand{\LamSevenNineXZZXCorr}{8.7}
\newcommand{\epsResetNineCorr}{9.9\times 10^{-6}}
\newcommand{\LamResetSevenNineCorr}{4.8 [3.9, 5.9]}
\newcommand{\epsResetNineXZZXCorr}{4.7\times 10^{-6}}
\newcommand{\LamResetSevenNineXZZXCorr}{5.8 [4.7, 7.0]}
\newcommand{\epsNoLRUSevenC}{9.0\times 10^{-4}}
\newcommand{\epsWithLRUSevenC}{2.0\times 10^{-5}}
\newcommand{\LamFiftyAll}{1.49}

\newcommand{\LamResetCorrFiveSeven}{4.6}
\newcommand{\epsResetXZZXCorr}{2.7\times 10^{-5}}
\newcommand{\LamResetXZZXCorrFiveSeven}{5.0}
\newcommand{\ResetXZZXCorrVsTransmon}{22}

\newcommand{\bpNGUnrotPLeleven}{4.0\times 10^{-7}}
\newcommand{\bpNGRotPLeleven}{1.9\times 10^{-6}}

\newcommand{\bpGFStrictUnrotPLeleven}{2.9\times 10^{-7}}
\newcommand{\bpGFStrictRotPLeleven}{1.3\times 10^{-6}}

\newcommand{\bpNGinGFRotEpsEleven}{9.3\times 10^{-8}}

\newcommand{\bpNGinGFRotLam}{7.96}
\newcommand{\bpNGThreeEpsEleven}{3.6\times 10^{-7}}
\newcommand{\bpNGThreeLam}{6.58}
\newcommand{\bpNGinGFRotPcEpsEleven}{6.0\times 10^{-7}}
\newcommand{\bpGFinNGXZZXEpsEleven}{4.1\times 10^{-8}}
\newcommand{\bpGFinNGXZZXLam}{9.82}
\newcommand{\epsXZZXEleven}{2.6\times 10^{-7}}
\newcommand{\pLXZZXEleven}{2.8\times 10^{-6}}

\newcommand{\bpGapRatio}{2.7}
\newcommand{\bpGapRatioSeven}{2.0}
\newcommand{\bpGapRatioFinRO}{1.7}

%% file: qec_table.tex
Ref.~\cite{google2025} (exp.) & -- & -- & 3.00 & -- & $1.43\times 10^{-3}$ & -- & -- & 2.14 \\
Sim.\ transmon & CSS & -- & 3.00 & -- & $1.17\times 10^{-3}$ & 1.97 & 2.01 & 1.99 [1.91, 2.08] \\
Sim.\ transmon, corr.\ MWPM & CSS & -- & 3.00 & -- & $6.07\times 10^{-4}$ & 2.68 & 2.66 & 2.67 [2.54, 2.82] \\
\hline
Baseline & CSS & 37 & 0.83 & 0 & $1.99\times 10^{-5}$ & 5.06 & 5.85 & 5.33 [4.87, 5.84] \\
Baseline & XZZX & 37 & 0.83 & 0 & $8.43\times 10^{-6}$ & 6.36 & 7.58 & 6.77 [6.18, 7.41] \\
Simulated reset, no $C_{CR}$ & CSS & 37 & 0.83 & $\pcReset$ & $6.33\times 10^{-5}$ & 14.27 & 3.91 & -- \\
Simulated reset, no $C_{CR}$ & XZZX & 37 & 0.83 & $\pcReset$ & $3.84\times 10^{-5}$ & 15.57 & 4.31 & -- \\
No coupler reset & CSS & 37 & 0.83 & $\pcNoReset$ & $3.53\times 10^{-3}$ & 3.27 & 1.51 & -- \\
\hline
Baseline, corr.\ MWPM & CSS & 37 & 0.83 & 0 & $1.35\times 10^{-5}$ & 5.44 & 7.26 & 5.99 [5.40, 6.64] \\
Baseline, corr.\ MWPM & XZZX & 37 & 0.83 & 0 & $5.64\times 10^{-6}$ & 8.49 & 8.60 & 8.53 [7.70, 9.44] \\
Simulated reset, corr.\ MWPM & CSS & 37 & 0.83 & $\pcReset$ & $4.72\times 10^{-5}$ & 17.83 & 4.62 & -- \\
Simulated reset, corr.\ MWPM & XZZX & 37 & 0.83 & $\pcReset$ & $2.72\times 10^{-5}$ & 19.89 & 5.02 & -- \\
Sim.\ reset, $\eta\!=\!0.35$ (1996~ns), corr. & XZZX & 37 & 0.83 & $\pcReset$ & $2.73\times 10^{-5}$ & 18.09 & 5.76 & -- \\

%% file: resources_table.tex
F--T--F baseline, CSS (MWPM) & 5.33 & 11 / 681 / 1121 & 19 / 2089 / 3457 \\
F--T--F, sim.\ reset CSS (MWPM)$^{a}$ & 4.24 & 13 / 961 / 1585 & 23 / 3081 / 5105 \\
F--T--F, $T_{\mathrm{eff}}=50$~mK CSS (MWPM)$^{a}$ & 1.45 & -- (near threshold) & -- \\
Sim.\ transmon, CSS (MWPM) & 1.99 & 29 / 4929 / 6610 & 49 / 14209 / 19010 \\
Transmon, fluxonium CZ (MWPM)$^{c}$ & 3.28 & 17 / 1665 / 2242 & 29 / 4929 / 6610 \\
\hline
F--T--F baseline, XZZX (corr.\ MWPM) & 8.53 & 9 / 449 / 737 & 17 / 1665 / 2753 \\
F--T--F, sim.\ reset XZZX (corr.\ MWPM)$^{a}$ & 5.76 & 11 / 681 / 1121 & 19 / 2089 / 3457 \\
F--T--F, sim.\ reset CSS (corr.\ MWPM)$^{a}$ & 4.77 & 13 / 961 / 1585 & 21 / 2561 / 4241 \\
Sim.\ transmon, CSS (corr.\ MWPM) & 2.67 & 21 / 2561 / 3442 & 35 / 7209 / 9658 \\

%% file: qec_sweeps_table.tex
No data LRU ($R=0$) & CSS & 37 & 0.83 & 0 & $7.12\times 10^{-5}$ & 3.46 & 2.84 & 3.15 [2.93, 3.39] \\
No data LRU ($R=0$) & XZZX & 37 & 0.83 & 0 & $4.48\times 10^{-5}$ & 4.10 & 3.11 & 3.57 [3.31, 3.85] \\
Depolarizing LRU (no $Z$ bias) & CSS & 37 & 0.83 & 0 & $2.80\times 10^{-5}$ & 5.53 & 5.08 & 5.30 [4.98, 5.63] \\
Depolarizing LRU (no $Z$ bias) & XZZX & 37 & 0.83 & 0 & $1.73\times 10^{-5}$ & 5.88 & 6.81 & 6.35 [5.95, 6.77] \\
Depolarizing LRU, corr.\ MWPM & XZZX & 37 & 0.83 & 0 & $9.96\times 10^{-6}$ & 6.86 & 9.04 & 7.84 [7.27, 8.46] \\
\hline
RO 0.41\% (800~ns), corr. & CSS & 37 & 0.83 & 0 & $8.20\times 10^{-6}$ & 8.40 & 7.99 & 8.21 [7.58, 8.90] \\
RO 0.41\% (800~ns), corr. & XZZX & 37 & 0.83 & 0 & $4.12\times 10^{-6}$ & 8.29 & 11.33 & 9.63 [8.93, 10.37] \\
RO 0.87\%, $\eta\!=\!0.35$ (1996~ns), corr. & CSS & 37 & 0.83 & 0 & $1.57\times 10^{-5}$ & 6.08 & 6.25 & 6.16 [5.71, 6.64] \\
RO 0.87\%, $\eta\!=\!0.35$ (1996~ns), corr. & XZZX & 37 & 0.83 & 0 & $6.31\times 10^{-6}$ & 7.98 & 8.95 & 8.43 [7.83, 9.08] \\
RO 1.50\%, $\eta\!=\!0.35$ (800~ns), corr. & XZZX & 37 & 0.83 & 0 & $7.32\times 10^{-6}$ & 6.50 & 8.85 & 7.54 [6.99, 8.13] \\
RO 2.0\% (800~ns), corr. & CSS & 37 & 0.83 & 0 & $2.35\times 10^{-5}$ & 5.63 & 4.97 & 5.29 [4.89, 5.71] \\
RO 2.0\% (800~ns), corr. & XZZX & 37 & 0.83 & 0 & $8.87\times 10^{-6}$ & 6.53 & 7.13 & 6.81 [6.31, 7.35] \\
RO 3.7\% (800~ns), corr. & CSS & 37 & 0.83 & 0 & $3.43\times 10^{-5}$ & 3.89 & 4.18 & 4.03 [3.75, 4.33] \\
RO 3.7\% (800~ns), corr. & XZZX & 37 & 0.83 & 0 & $1.61\times 10^{-5}$ & 5.09 & 5.19 & 5.14 [4.77, 5.54] \\
RO 0.87\% (1996~ns), sim.\ reset, corr. & CSS & 37 & 0.83 & $\pcReset$ & $4.79\times 10^{-5}$ & 18.37 & 4.57 & -- \\
RO 1.50\% (800~ns), sim.\ reset, corr. & XZZX & 37 & 0.83 & $\pcReset$ & $3.31\times 10^{-5}$ & 14.67 & 5.25 & -- \\
RO 3.7\%, sim.\ reset, corr. & CSS & 37 & 0.83 & $\pcReset$ & $9.60\times 10^{-5}$ & 11.90 & 3.23 & -- \\
RO 3.7\%, sim.\ reset, corr. & XZZX & 37 & 0.83 & $\pcReset$ & $5.25\times 10^{-5}$ & 16.57 & 3.98 & -- \\
\hline
50~mK, all modes, corr. & CSS & 37 & 1.18 & $2.5\times 10^{-3}$ & $2.75\times 10^{-3}$ & 3.38 & 1.49 & -- \\
50~mK, no res.\ deph., corr. & CSS & 37 & 1.18 & $2.5\times 10^{-3}$ & $2.17\times 10^{-3}$ & 3.55 & 1.60 & -- \\
50~mK, no rev.\ LRU, corr. & CSS & 37 & 1.18 & $2.5\times 10^{-3}$ & $1.39\times 10^{-3}$ & 4.11 & 1.85 & -- \\
50~mK, no coupler heat, corr. & CSS & 37 & 1.18 & $3.3\times 10^{-4}$ & $6.58\times 10^{-4}$ & 6.04 & 2.15 & -- \\
50~mK, no heat \& no rev.\ LRU, corr. & CSS & 37 & 1.18 & $3.3\times 10^{-4}$ & $2.16\times 10^{-4}$ & 8.09 & 3.27 & -- \\
50~mK, fluxonia only, corr. & CSS & 37 & 0.83 & $\pcReset$ & $1.21\times 10^{-4}$ & 10.69 & 3.27 & -- \\
\hline
Simulated reset, $C_{CR}=1$~fF$^{c}$ & CSS & 37 & 0.83 & $\pcResetCCR$ & $4.49\times 10^{-5}$ & 13.44 & 5.19 & -- \\
No coupler reset$^{c}$ & XZZX & 37 & 0.83 & $\pcNoReset$ & $3.06\times 10^{-3}$ & 3.19 & 1.51 & -- \\
Fluxonium, transmon CZ error$^{c}$ & CSS & 37 & 3.00$^{a}$ & 0 & $1.44\times 10^{-4}$ & 3.46 & 3.44 & 3.45 [3.24, 3.68] \\
Sim.\ transmon, fluxonium CZ error & CSS & -- & 0.74$^{a}$ & -- & $2.34\times 10^{-4}$ & 3.27 & 3.31 & 3.28 [3.07, 3.51] \\
Residual coupler excitation$^{c}$ & CSS & 37 & 0.83 & $10^{-4}$ & $2.76\times 10^{-5}$ & 4.79 & 5.20 & 4.98 [4.57, 5.42] \\
Residual coupler excitation$^{c}$ & CSS & 37 & 0.83 & $10^{-3}$ & $9.68\times 10^{-5}$ & 3.62 & 3.33 & 3.47 [3.22, 3.75] \\
Residual coupler excitation$^{c}$ & XZZX & 37 & 0.83 & $10^{-3}$ & $6.76\times 10^{-5}$ & 4.54 & 3.58 & 4.03 [3.74, 4.35] \\
Three-tone LRU (850~ns)$^{c}$ & CSS & 37 & 0.83 & 0 & $2.03\times 10^{-5}$ & 5.05 & 6.05 & 5.51 [5.22, 5.80] \\
Coupler lifetime$^{c}$ & CSS & 15 & 1.67 & 0 & $5.27\times 10^{-5}$ & 4.58 & 4.45 & 4.52 [4.21, 4.85] \\
Coupler lifetime$^{c}$ & CSS & 27 & 1.04 & 0 & $2.73\times 10^{-5}$ & 4.97 & 5.93 & 5.41 [5.01, 5.84] \\
Coupler lifetime$^{c}$ & CSS & 45 & 0.72 & 0 & $2.09\times 10^{-5}$ & 5.67 & 4.94 & 5.30 [4.86, 5.78] \\
$T_{1,f\to e}=132\,\mu$s$^{c}$ & CSS & 37 & 0.83 & 0 & $1.25\times 10^{-4}$ & 3.89 & 2.81 & 3.32 [3.09, 3.57] \\
\hline
Variation $\sigma_{\ln}=0.3^{c}$ & CSS & 37 & 0.83$^{b}$ & 0 & $2.55\times 10^{-5}$ & 5.19 & 5.30 & 5.25 [5.11, 5.38] \\
Variation $\sigma_{\ln}=0.5^{c}$ & CSS & 37 & 0.83$^{b}$ & 0 & $3.06\times 10^{-5}$ & 5.27 & 4.88 & 5.08 [4.96, 5.21] \\
Variation $0.3$, 5\% TLS outliers$^{c}$ & CSS & 37 & 0.83$^{b}$ & 0 & $3.28\times 10^{-5}$ & 5.25 & 4.85 & 5.06 [4.94, 5.19] \\
Same, uniform-model decoder$^{c}$ & CSS & 37 & 0.83$^{b}$ & 0 & $3.51\times 10^{-5}$ & 4.89 & 4.73 & 4.82 [4.70, 4.94] \\
\hline
$T_{\mathrm{eff}}=30$~mK, all modes$^{c}$ & CSS & 37 & 0.93 & $3.6\times 10^{-4}$ & $1.05\times 10^{-4}$ & 10.93 & 3.63 & -- \\
$T_{\mathrm{eff}}=40$~mK, all modes$^{c}$ & CSS & 37 & 1.05 & $8.4\times 10^{-4}$ & $3.44\times 10^{-4}$ & 6.69 & 2.60 & -- \\
$T_{\mathrm{eff}}=60$~mK, all modes$^{c}$ & CSS & 37 & 1.35 & $6.1\times 10^{-3}$ & $2.13\times 10^{-2}$ & 1.63 & 0.99 & -- \\
$T_{\mathrm{eff}}=80$~mK, all modes$^{c}$ & CSS & 37 & 1.76 & $2.1\times 10^{-2}$ & $2.20\times 10^{-1}$ & 1.11 & 0.65 & -- \\
$T_{\mathrm{eff}}=80$~mK, fluxonia only$^{c}$ & CSS & 37 & 0.83 & $\pcReset$ & $3.53\times 10^{-4}$ & 5.74 & 2.96 & -- \\

%% file: blueprint_table.tex
Ref.~\cite{nguyen2022} ($T_1=700\,\mu$s, reproduction) & unrot.\ XZZX & 1\% & 9.06 & $4.0\times 10^{-7}$ & $2.3\times 10^{-8}$ \\
Ref.~\cite{nguyen2022} ($T_1=700\,\mu$s, rotated) & rot.\ XZZX & 1\% & 5.73 & $1.9\times 10^{-6}$ & $1.1\times 10^{-7}$ \\
This work, Ref.~\cite{nguyen2022} model ($T_{1,f\to g}=5$~ms, no leak) & unrot.\ XZZX & 1\% & 9.21 & $2.9\times 10^{-7}$ & $1.7\times 10^{-8}$ \\
This work, Ref.~\cite{nguyen2022} model ($T_{1,f\to g}=5$~ms, no leak) & rot.\ XZZX & 1\% & 5.93 & $1.3\times 10^{-6}$ & $7.9\times 10^{-8}$ \\
This work, Ref.~\cite{nguyen2022} model (with $f\to e$ and LRU) & rot.\ XZZX & 0 & 9.82 & $7.1\times 10^{-7}$ & $4.1\times 10^{-8}$ \\
\hline
Ref.~\cite{nguyen2022} ($300\,\mu$s) in this work's model ($p_c=0$) & rot.\ XZZX & 0 & 6.58 & $6.0\times 10^{-6}$ & $3.6\times 10^{-7}$ \\
Ref.~\cite{nguyen2022} ($700\,\mu$s) in this work's model ($p_c=0$) & rot.\ XZZX & 0 & 7.96 & $1.6\times 10^{-6}$ & $9.3\times 10^{-8}$ \\
Ref.~\cite{nguyen2022} ($700\,\mu$s) in this work's model ($p_c=4.1\times10^{-4}$)$^{a}$ & rot.\ XZZX & 0 & 5.46 & $9.8\times 10^{-6}$ & $6.0\times 10^{-7}$ \\
Ref.~\cite{nguyen2022} ($700\,\mu$s) in this work's model ($p_c=0$) & rot.\ XZZX & 1\% & 4.11 & $1.7\times 10^{-5}$ & $1.0\times 10^{-6}$ \\
\hline
This work, 20~mK baseline ($p_c=0$) & rot.\ XZZX & 0 & 6.84 & $2.8\times 10^{-6}$ & $2.6\times 10^{-7}$ \\
This work, 20~mK baseline ($p_c=0$) & rot.\ CSS & 0 & 5.26 & $1.0\times 10^{-5}$ & $9.1\times 10^{-7}$ \\
This work, 20~mK sim.\ reset ($p_c=\pcReset$) & rot.\ XZZX & 0 & 5.08 & $1.6\times 10^{-5}$ & $1.5\times 10^{-6}$ \\
This work, 20~mK sim.\ reset (corr.\ MWPM) & rot.\ XZZX & 0 & 5.76 & $9.0\times 10^{-6}$ & $8.2\times 10^{-7}$ \\
This work, 20~mK baseline ($p_c=0$) & rot.\ XZZX & 1\% & 3.81 & $2.8\times 10^{-5}$ & $1.7\times 10^{-6}$ \\